\documentclass[12pt]{amsart}
\ifdefined\pdfminorversion\pdfminorversion=4\relax\fi
\usepackage[T1]{fontenc}
\usepackage[utf8]{inputenc}
\usepackage{palatino,mathpazo}
\usepackage[mathscr]{eucal}
\usepackage{amsfonts,amssymb,mathtools,booktabs,array,microtype}
\usepackage{geometry}
\usepackage[normalem]{ulem}
\usepackage[colorlinks=true,linkcolor=blue,citecolor=blue,urlcolor=blue]{hyperref}
\hypersetup{pdftitle={Total action integral, Landen isogeny and the Widom corner},pdfauthor={Ivan Dornic}}
\numberwithin{equation}{section}
\newtheoremstyle{plainbreak}{\topsep}{\topsep}{\itshape}{}{\scshape}{.}{\newline}{}
\newtheoremstyle{remarkbreak}{\topsep}{\topsep}{\normalfont}{}{\itshape}{.}{\newline}{}
\theoremstyle{plainbreak}
\newtheorem*{theoremA}{Theorem A}
\newtheorem*{theoremB}{Theorem B}
\newtheorem*{theoremC}{Theorem C}
\newtheorem{proposition}{Proposition}[section]
\newtheorem{corollary}[proposition]{Corollary}
\newtheorem{lemma}[proposition]{Lemma}
\theoremstyle{remarkbreak}
\newtheorem{remark}[proposition]{Remark}
\newcommand{\lp}{\left(}
\newcommand{\rp}{\right)}

\newcommand{\be}{\begin{equation}}
\newcommand{\ee}{\end{equation}}
\newcommand{\ce}{\coloneqq}
\newcommand{\mn}{{\mu,\nu}}
\newcommand{\dd}{\mathrm d}
\newcommand{\ii}{\mathrm i}
\newcommand{\Id}{\mathrm{Id}}
\newcommand{\Tr}{\operatorname{Tr}}
\newcommand{\sech}{\operatorname{sech}}
\newcommand{\csch}{\operatorname{csch}}

\newcommand{\calH}{{\mathcal{H}}}

\newcommand{\DM}{D_{\mathrm{Mik}}}
\newcommand{\opnorm}[1]{\|#1\|}
\makeatletter
\renewcommand\subsection{\@startsection{subsection}{2}{\z@}{.7\linespacing\@plus\linespacing}{.4\linespacing}{\normalfont\bfseries}}
\makeatother

\allowdisplaybreaks[1]
\title[Action integral, isogeny, and the Widom corner]{Total action integral, Landen isogeny and the Widom corner
for a family of elliptic Painlev\'e VI solutions}
\author{Ivan Dornic}
\date{December 21, 2026}
\address{Service de physique de l'\'etat condens\'e (UMR 3680), Universit\'e Paris-Saclay, CEA, CNRS, 91191 Gif-sur-Yvette, France}
\address{Laboratoire de physique th\'eorique de la mati\`ere condens\'ee (UMR 7600), Sorbonne Universit\'e, CNRS, 4 place Jussieu, 75252 Paris Cedex 05, France}
\email{Ivan.Dornic@cea.fr}
\urladdr{https://orcid.org/0000-0001-9036-8893}
\begin{document}
\begin{abstract}
Fredholm determinants of truncated Wiener--Hopf operators with hyperbolic symbols form a two-parameter family of tau functions of Painlev\'e~VI. We show that their large-length connection data determine the finite part of the classical action along the entire Painlev\'e trajectory. The parameter variations of the action localize at the endpoints, up to a single potential integral, which we evaluate in closed form as a product of Gamma functions. On the full line, two members of the family are linked by a quadratic identity: the squared Fourier transform of one kernel is the dilate of the other. Truncation breaks this identity for operators but preserves it for determinants, provided the length is changed according to the degree-two Landen isogeny $\tau(\log\cosh\frac L2)=\frac12\tau(L)$; the remaining compression factor is the integral of an explicit, modular-covariant elliptic action density. As the symbol acquires a double zero, the trajectory collides with a half-period. In this double scaling limit, which we call the Widom corner, the dynamics becomes autonomous, yet the connection constants persist and fix the origin of the autonomous quadrature. The determinants converge to the gap probabilities of a renewal process.
\end{abstract}
\maketitle
\begingroup
\fontsize{10}{10.5}\selectfont
\tableofcontents
\endgroup

\section{Introduction}

\subsection{Truncating symmetries}\label{sec:intro-questions}

For real $\mu,\nu$, consider the Wiener--Hopf symbol
\begin{equation}\label{eq:symbol}
 \sigma_{\mu,\nu}(k)
 =\frac{\cos(\pi\nu)+\cosh(\pi k)}{\cos(\pi\mu)+\cosh(\pi k)},
 \qquad k\in\mathbb R.
\end{equation}
It is highly symmetric: even in the Fourier variable $k$, even and $2$-periodic in each of the real parameters $\mu$ and $\nu$, and the exchange of the monodromy exponent $\mu$ with the connection parameter $\nu$ maps it to its reciprocal. By parity and periodicity, we restrict once and for all to $0\le\mu<\nu<1$, where the symbol is real-valued, bounded and positive. Its truncation to an interval of length $L$ yields a Fredholm determinant $D_{\mu,\nu}(L)$, which for every $\mu,\nu$ is a Painlev\'e~VI tau function \cite{DC}. The question pursued in this paper is what persists after truncation of the full-line structure and of its symmetries.

\emph{The action.} The logarithmic derivative of a tau function is a Hamiltonian; the action, as the integral of the Lagrangian $p\,q'-H$, also involves the term $\int p\,\dd q$. Nevertheless, the large-length connection data of $D_{\mu,\nu}$ determine the finite part of the action along the entire Painlev\'e trajectory (Theorem~A).

\emph{The isogeny.} A quadratic identity between the two distinguished members $\mu=0$ and $\mu=\tfrac12$ of this family is broken by truncation at the level of operators, yet preserved at the level of determinants, provided the length is changed according to the degree-two Landen isogeny of the elliptic moduli (Theorem~B).

\emph{The corner.} On the boundary $\nu=1$ of the parameter domain, where the symbol acquires a double zero, the Painlev\'e dynamics becomes autonomous; the constant of its quadrature, however, remains a datum of the connection problem (Theorem~C).

Along a Painlev\'e trajectory, solution of Hamilton's equations $q'=\partial_pH$, $p'=-\partial_qH$, the logarithmic derivative of the tau function is the Hamiltonian $H(p,q,t)$ evaluated on the solution. The action
\begin{equation}\label{eq:intro-action}
 S(t_0,t_1)=\int_{t_0}^{t_1}\bigl(p(t)\,q'(t)-H\bigl(p(t),q(t),t\bigr)\bigr)\,\dd t,
\end{equation}
is the integral of the Lagrangian $p\,q'-H$ along the trajectory, that is, of the action form $p\,\dd q-H\,\dd t$. That such integrals look ``almost like an action'' was already observed by Tracy \cite[Section~6.1]{Tracy78} for the Ising scaling functions, and the action was used by Bothner \cite{BothnerIsing} to settle the corresponding constant problem. The Jimbo--Miwa--Ueno differential describes the variation of the tau function at fixed monodromy; once the monodromy data are allowed to vary, as in the work of Bertola \cite{Bertola}, of Its, Lisovyy and Prokhorov \cite{ILP}, and of Its and Prokhorov \cite{IP}, the parameter derivatives of the action enter the picture.

\subsection{The family and the main results}\label{sec:intro-results}

\subsubsection*{The Wiener--Hopf family}
The symbol \eqref{eq:symbol} is the Fourier transform of $\Id-\xi K_\mu$, where
\begin{equation}\label{eq:stationary-kernel}
 K_\mu(x-y)=\frac{\cot(\tfrac{\pi\mu}{2})}\pi\,
          \frac{\sinh(\mu(x-y))}{\sinh(x-y)},\qquad x,y\in\mathbb R,
\end{equation}
is a normalized probability convolution kernel on the real line, and
\begin{equation}\label{eq:thinning-symbol}
 1-\xi=\frac{\cos^2(\pi\nu/2)}{\cos^2(\pi\mu/2)}.
\end{equation}
At $\mu=0$, \eqref{eq:stationary-kernel} is understood by continuity. The restriction to $0\le\mu<\nu<1$ removes absolute values throughout and simplifies the Borodin--Okounkov analysis of Section~\ref{sec:BO}. At fixed $\mu$, \eqref{eq:thinning-symbol} is a bijection between $\nu\in(\mu,1)$ and $\xi\in(0,1)$; the parameter $\xi$ depends continuously on $(\mu,\nu)$ and vanishes on the diagonal $\nu=\mu$. The determinantal point process with correlation kernel $K_\mu$ was introduced in \cite{DC} in a statistical-mechanical context; $\xi$ is the retention probability of an independent thinning of this process. Let $W_L[\sigma]$ denote the truncated Wiener--Hopf operator, namely the compression to $\mathrm L^2([0,L],\dd x)$ of the convolution operator with symbol $\sigma$. The gap probability of the thinned process on an interval of length $L$ is
\begin{equation}\label{eq:normalizations}
 D_{\mu,\nu}(L)\ce\det W_L[\sigma_{\mu,\nu}],\qquad
 \mathcal D_\mu(L;\xi)\ce\det\nolimits_{\mathrm L^2(0,L)}(\Id-\xi K_\mu),
\end{equation}
the subscript indicating that the operators are compressed to $\mathrm L^2([0,L],\dd x)$. Since $\sigma_{\mu,\nu}$ is the Fourier transform of $\delta-\xi K_\mu$, the operator $W_L[\sigma_{\mu,\nu}]$ is the compression of $\Id-\xi K_\mu$, and the two determinants coincide: $D_{\mu,\nu}(L)=\mathcal D_\mu(L;\xi)$. It is normalized by
\begin{equation}\label{eq:intro-normalization}
 D_{\mu,\nu}(0)=1,\qquad D_{\mu,\mu}(L)=1,
\end{equation}
the second identity because $\xi$ vanishes on the diagonal. In \cite{DC}, $D_{\mu,\nu}$ was identified with a tau function of a Painlev\'e VI family that also describes Bonnet surfaces \cite{BE}. In rational coordinates, the associated solution $q=q(t)$ has coefficients
\begin{equation}\label{eq:original-PVI-parameters}
 [\alpha,\beta,\gamma,\delta]=[0,-\mu^2/2,\mu^2/2,0].
\end{equation}
The parameter $\mu$, the sole monodromy exponent of this family, enters the Painlev\'e VI equation through the coefficients $-\beta=\gamma=\mu^2/2$, hence evenly; $\nu$, equivalently $\xi$, enters only its initial conditions. For fixed parameters, the determinant has the Borodin--Okounkov asymptotics \cite{BO,DC}
\begin{equation}\label{eq:BO-intro}
 \log D_{\mu,\nu}(L)
 =A_{\mu,\nu}L+B_{\mu,\nu}
 +\log\!\left(1-C_{\mu,\nu}e^{-2(1-\nu)L}\right)
 +O(e^{-2L}),\qquad L\to\infty,
\end{equation}
where $A_{\mu,\nu}=\tfrac12(\mu^2-\nu^2)$, and where the amplitude $B_{\mu,\nu}$ and the coefficient $C_{\mu,\nu}$ of the leading exponential correction, which comes from a rank-one term of the Borodin--Okounkov operator, are explicit products of Barnes $G$-functions and of Gamma functions, respectively; see \eqref{eq:Barnes}--\eqref{eq:BO-C-explicit}.

\subsubsection*{Two distinguished members}
Two members of the family play a distinguished role. Their importance was first motivated by the persistence problem of statistical mechanics \cite{PoplavskyiSchehr,DC}, to which the Markovian limit of Theorem~C returns. They are singled out by an identity that holds only on the full line. The exponents $\mu=\tfrac12$ and $\mu=0$, the latter as a limit, give the kernels
\begin{equation}\label{eq:B-kernels-intro}
 K_{\sech}(x)\ce K_{\frac12}(x)=\frac1{2\pi\cosh(\tfrac x2)},\qquad
 K_0(x)\ce\lim_{\mu\to0}K_\mu(x)=\frac{2x}{\pi^2\sinh x},
\end{equation}
whose Fourier transforms satisfy
\begin{equation}\label{eq:intro-quadratic-symbol}
 \bigl(\widehat K_{\sech}(k)\bigr)^2=\widehat K_0(2k),
\end{equation}
as also follows from $\widehat K_\mu=1-\sigma_{\mu,1}$ and a trigonometric duplication formula.
At the level of operators, truncation breaks this identity: on a finite interval, the square of the compressed operator differs from the compression of the full-line square by a term that runs through the complement of the interval. Theorem~B shows that the determinants retain it, up to a change of length. The factorization of $\mathcal D_+\mathcal D_-$ into a single determinant with kernel $\xi^2K_{\sech}^2$ is immediate; the content of Theorem~B lies in the length $\log\cosh\frac L2$ and in the Landen lift of Proposition~\ref{prop:B-Landen-lift}. Even--odd factorizations of gap probabilities go back to Gaudin \cite{Gaudin}. To our knowledge, the identity $\tau_+\tau_-=\tau_0$ at the level of tau functions appears neither in \cite{Kitaev} nor in \cite{Manin}, whereas the folding transformations of \cite{TOS} act on logarithmic derivatives through quadratic transformations. A Nyström discretization \cite{Bornemann} reproduces \eqref{eq:theorem-B-product} to fifteen digits. The sech kernel was studied in detail in \cite{DC}. The kernel $K_0$ selects a Painlev\'e VI solution with rational coefficients $[0,0,0,0]$, that is, with signed exponents $(0,0,0,1)$ in the convention \eqref{eq:general-signed-exponents}; its elliptic form carries a single force $\tfrac12\wp'(z+\omega_2;\tau)$, attached to the half-period $\omega_2=\tfrac{1+\tau}2$. This Painlev\'e VI equation, with a single nonzero monodromy exponent, was encountered and studied by Manin \cite{Manin} in a completely different, algebro-geometric context, and we refer to $\mu=0$ as the \emph{Manin case}. It should not be confused with the Picard case, in which all monodromy exponents vanish, with coefficients $[0,0,0,\tfrac12]$, so that no force remains and $z$ is affine in $\tau$. Throughout, we label Painlev\'e VI by signed exponents rather than by the convention $\alpha=(\theta_\infty-1)^2/2$ of Jimbo and Miwa \cite{JMII}, so as to keep the permutation symmetry of the elliptic form among the four half-periods (Section~\ref{sec:hamiltonian}).

\subsubsection*{Independent variables and the elliptic position}
Three independent variables describe the deformation: the interval length $L>0$, the rational Painlev\'e VI time $t\in(1,+\infty)$, and the purely imaginary modulus $\tau$; on their respective domains, they are in bijective correspondence. With the half-periods $\omega_1=\tfrac12$, $\omega_3=\tfrac\tau2$, $\omega_2=\omega_1+\omega_3$ and $e_j=\wp(\omega_j;\tau)$, they are related by
\begin{equation}\label{eq:intro-modulus-chain}
 e^{-2L}=1-\frac1t
 =\frac{e_2-e_3}{e_1-e_3}
 =\left(\frac{\vartheta_2(0;\tau)}{\vartheta_3(0;\tau)}\right)^4,
\end{equation}
the last expression in terms of Jacobi's Thetanullwerte \cite[(23.15.2)]{DLMF}, so that $e^{-L}$ is Jacobi's modulus $\mathrm k$. Theta functions have spatial period $1$; the conventions are collected in Appendix~\ref{app:elliptic}, and the rational--elliptic dictionary is recalled in Section~\ref{sec:elliptic-action}.

The modular structure of the elliptic form of Painlev\'e VI was made explicit by Manin \cite[Sections~1.3.2 and 1.6]{Manin}; here it also organizes the analysis of our family. The two ends of the deformation, $L\to0$ and $L\to\infty$, are the two cusps $\tau\to\ii0^+$ and $\tau\to\ii\infty$. The modular inversion $\tau\mapsto-1/\tau$ exchanges them. The uniformization is a Galois covering with group $\Gamma(2)\ltimes\mathbb Z^2$, and the full modular group acts on the elliptic equation by permuting its couplings \cite[Section~1.3.2]{Manin}; the inversion thus maps our family to a covariant partner rather than to itself. It transfers the Fredholm data at $L=0$ to a regime where the theta series have a single dominant term (Section~\ref{sec:short-end}), and it fixes the local branches in Theorem~B (Section~\ref{sec:B}). At large modulus, no inversion is needed: the direct image expansion brings the collision of the solution with the half-period $\omega_2$ to the origin (Section~\ref{sec:C}). Landen's isogeny $\tau\mapsto\tau/2$ is its companion for $\Gamma_0(2)$.

The gap probability decreases strictly with $L$, and the positions $q=q(t;\mu,\nu)$ and $z=z(\tau;\mu,\nu)$, in rational and elliptic coordinates respectively, are read off from its logarithmic derivative, which is negative:
\begin{equation}\label{eq:intro-reconstruction}
 \frac12\,\partial_L\log\bigl(-\partial_L\log D_{\mu,\nu}(L)\bigr)
 =\frac{t(t-1)}{q-t}
 =\frac{e_3-\wp(z-\omega_2;\tau)}{e_1-e_2},
\end{equation}
and the elliptic position is selected by the Fredholm expansion as $L\to0$. The probabilistic nature of the underlying Fredholm determinant, through its positivity and log-concavity, confines this position to the open vertical segment joining $\omega_1$ to $\omega_2$. It obeys
\begin{equation}\label{eq:elliptic-equation}
 (2\ii\pi)^2\ddot z
 =\tfrac{\mu^2}2\wp'(z;\tfrac\tau2)
 +\tfrac12\wp'(z+\omega_2;\tau),
\end{equation}
where the prime denotes differentiation in the first argument and the dot differentiation in $\tau$ at fixed $\mu,\nu$; the half modulus $\tfrac\tau2$ comes from Landen's identity. As $\tau\to+\ii\infty$, the Borodin--Okounkov coefficients also determine the elliptic connection data (Proposition~\ref{prop:BO-connection}):
\begin{equation}\label{eq:BC-intro}
 z(\tau;\mu,\nu)=\frac{1+\nu\tau}{2}+b_{\mu,\nu}+o(1),
 \qquad
 e^{2\ii\pi b_{\mu,\nu}}
 =\frac{-2A_{\mu,\nu}}{16^{1-\nu}(1-\nu)^2C_{\mu,\nu}}.
\end{equation}
The right-hand side is positive, so that the phase $b_{\mu,\nu}$ is purely imaginary; it is thus fixed by Gamma-function data. As $\nu\to1$, the drift $\nu\tau/2$ in \eqref{eq:BC-intro} brings the solution towards the half-period $\omega_2$, where the force attached to $\omega_2$ is singular: the Widom corner below is the resolution of this half-period collision.

\subsubsection*{The total action integral}
Along the selected solution, set
\begin{equation}\label{eq:A-integral-forms}
 I_{\mu,\nu}
 \ce \frac12\int_1^\infty
 \left(1-\frac{q-t}{q(q-1)}\right)\frac{\dd t}{t(t-1)}
 =\int_0^{\ii\infty}
 \left(\wp(z;\tfrac\tau2)+e_3-2e_2\right)\frac{\dd\tau}{2\ii\pi},
\end{equation}
and let
\begin{equation}\label{eq:intro-action-L}
 S_{\mu,\nu}(L)\ce\int_{+\infty}^{t(L)}\bigl(p\,q'-H\bigr)\,\dd t
\end{equation}
be the action \eqref{eq:intro-action} of the Hamiltonian \eqref{eq:H} along this solution. Since $H$ is quadratic in $p$, its integrand coincides on solutions with the Lagrangian obtained by Legendre transform. Its lower limit $t=+\infty$ corresponds to $L=0$ and to $\tau\to\ii0^+$; it is a nontrivial fact, proved in Section~\ref{sec:short-end}, that the integrals converge at this lower limit.

\begin{theoremA}[Total action integral]
For $0<\mu<\nu<1$,
\begin{equation}\label{eq:theorem-A}
 \exp(\mu I_{\mu,\nu})
 =\sqrt{\frac{\nu+\mu}{\nu-\mu}}\,
 \frac{\Gamma(1+\mu)}{\Gamma(1-\mu)}
 \frac{\Gamma\!\left(1-\frac{\nu+\mu}{2}\right)}
      {\Gamma\!\left(1+\frac{\nu+\mu}{2}\right)}
 \frac{\Gamma\!\left(1+\frac{\nu-\mu}{2}\right)}
      {\Gamma\!\left(1-\frac{\nu-\mu}{2}\right)}.
\end{equation}
Consequently, the connection data determine the finite part of the action along the entire trajectory:
\begin{equation}\label{eq:theorem-A-action}
 \lim_{L\to\infty}
 \left(S_{\mu,\nu}(L)+\tfrac12(\mu^2+\nu^2)L\right)
 =\mu^2 I_{\mu,\nu}+B_{\mu,\nu}.
\end{equation}
\end{theoremA}

The total integral and the elliptic phase are linked by
\begin{equation}\label{eq:A-connection-variation}
 \mu\,\partial_\nu I_{\mu,\nu}
 +\ii\pi\,\partial_\mu b_{\mu,\nu}=0.
\end{equation}
The limit $\mu\to0$ is regular, since both the symbol and the Hamiltonian depend analytically on $\mu^2$. In the Manin case, the integral $I_{0,\nu}$ remains finite and nonzero, but its contribution to the parameter variations of the action vanishes: these variations localize at the endpoints. This localization is what allows us to implement the isogeny at the level of the two solutions attached to the sech kernel, and not only of their determinants.

The closed form \eqref{eq:theorem-A} is intrinsic: $I_{\mu,\nu}$ involves only the position $q$, which is read off from the determinant by \eqref{eq:intro-reconstruction}. The action in \eqref{eq:theorem-A-action}, by contrast, depends on the Hamiltonian through the boundary values of a generating function. For every Hamiltonian canonically equivalent to \eqref{eq:H} and normalized by $\dd\log D_{\mu,\nu}=H\,\dd t$, these boundary values are explicit functions of the determinant (Section~\ref{sec:hamiltonian}), so that \eqref{eq:theorem-A-action} holds once they are included.

\subsubsection*{Isogeny and compression factor}
For $L>0$ and $-1<\xi<1$, define
\begin{equation}\label{eq:B-definitions}
 \mathcal D_\pm(L;\xi)\ce\det\nolimits_{\mathrm L^2(0,L)}(\Id\mp\xi K_{\sech}),\qquad
 \mathcal D_0(L;\xi^2)\ce\det\nolimits_{\mathrm L^2(0,L)}(\Id-\xi^2K_0).
\end{equation}
The two sech determinants are the members $\mu=\tfrac12$ of the family \eqref{eq:normalizations}: solving \eqref{eq:thinning-symbol} at $\mu=\tfrac12$ gives $\xi=-\cos(\pi\nu)$, hence $\mathcal D_\pm(L;\xi)=D_{\frac12,\nu(\pm\xi)}(L)$ with
\begin{equation}\label{eq:B-nu-xi}
 \nu(\xi)=\frac12+\frac1\pi\arcsin\xi,\qquad
 \nu(-\xi)=1-\nu(\xi),
\end{equation}
the second relation being the exchange symmetry of \eqref{eq:symbol} at work. For $\xi<0$, $\nu(\xi)<\tfrac12$ lies outside the thinning range, where the symbol nevertheless remains meaningful: for $\nu^2<1$, $\sigma_{\mu,\nu}$ is positive and $\sigma_{\mu,\nu}-1$ decays exponentially, hence is integrable. We abbreviate the large-length expansions of the three determinants $\mathcal D_j$ as
\begin{equation}\label{eq:B-coefficient-definitions}
 \log\mathcal D_j=\mathcal A_jL+\mathcal B_j+o(1),\qquad j\in\{+,-,0\},
\end{equation}
with in particular $\mathcal A_0(\xi^2)=-\tfrac{2}{\pi^2}(\arcsin\xi)^2$. In the Manin case, let $Z=Z(\tau;\xi^2)$ be the elliptic position encoded by $\mathcal D_0$ through \eqref{eq:intro-reconstruction}. It solves the single-force equation, and its small-length behaviour, read off from the Neumann series of $\mathcal D_0$, selects it:
\begin{equation}\label{eq:B-Manin-data}
 \left\{
 \begin{aligned}
 &(2\ii\pi)^2\frac{\dd^2Z}{\dd\tau^2}
 =\frac12\wp'(Z+\omega_2;\tau),\\
 &\frac{Z(\tau(L);\xi^2)-\omega_1}{\tau(L)}
 =\frac{|\xi|}{\pi^2}\sqrt{2L}+O(L^{3/2}),
 \quad L\downarrow0.
 \end{aligned}
 \right.
\end{equation}
Finally, define the compression factor
\begin{equation}\label{eq:B-C-definition}
 \mathcal C(L;\xi)\ce
 \frac{\mathcal D_0(\frac L2;\xi^2)}{\mathcal D_0(\log\cosh\frac L2;\xi^2)}.
\end{equation}

\begin{theoremB}[Isogeny and compression factor]
For every $L>0$ and $-1<\xi<1$,
\begin{equation}\label{eq:theorem-B-product}
 \mathcal D_+(L;\xi)\mathcal D_-(L;\xi)
 =\mathcal D_0\!\left(\log\cosh\frac L2;\xi^2\right),
\end{equation}
and the change of length is the degree-two Landen isogeny of the elliptic moduli,
\begin{equation}\label{eq:B-length-modulus-intro}
 \tau\!\left(\log\cosh\frac L2\right)=\frac12\,\tau(L).
\end{equation}
The compression factor admits the elliptic representation
\begin{equation}\label{eq:theorem-B-action}
 \log\mathcal C(L;\xi)
 =\int_{\tau(L)/2}^{\tau(\frac L2)}
 \frac12\left(
 \frac{\dd Z(\tau;\xi^2)}{\dd\tau}
 +\frac{\partial_Z\log\vartheta_3(Z(\tau;\xi^2);\tau)}
       {2\ii\pi}\right)^2
 \dd(2\ii\pi\tau),
\end{equation}
and determines the difference of amplitudes:
\begin{equation}\label{eq:B-connection-intro}
 \lim_{L\to\infty}\log\mathcal C(L;\xi)
 =\mathcal A_0(\xi^2)\log2
 =\mathcal B_0(\xi^2)-\mathcal B_+(\xi)-\mathcal B_-(\xi).
\end{equation}
\end{theoremB}

Without truncation effects, one would naively expect the product to equal $\mathcal D_0(\tfrac L2;\xi^2)$; the factor $\mathcal C$ measures exactly the failure of this naive guess. Since
\begin{equation}\label{eq:intro-logcosh}
 \log\cosh\frac L2=\frac L2-\log2+o(1),\qquad L\to\infty,
\end{equation}
the length shift persists and accounts for the difference of amplitudes. The integrand in \eqref{eq:theorem-B-action} is invariant under lattice translations of $Z$ and transforms covariantly under modular changes of basis. The proof follows the two Fredholm-selected solutions individually through Okamoto's transformation and the isogeny.

\subsubsection*{The Widom corner}
At fixed $0\le\mu<1$, including the limiting case $\mu=0$, the boundary $\nu=1$ corresponds to $\xi=1$, and the symbol acquires a double zero at the origin:
\begin{equation}\label{eq:Widom-double-zero}
 \sigma_{\mu,1}(k)\sim\frac{\pi^2k^2}{2[1+\cos(\pi\mu)]},\qquad k\to0.
\end{equation}
The collision of $z$ with $\omega_2$, cf.~\eqref{eq:BC-intro}, is disentangled by real variables measured from $\omega_2$,
\begin{equation}\label{eq:intro-hyperbolic-variables}
 T\ce-\frac{\ii\pi\tau}{2},\qquad Y\ce\ii\pi(z-\omega_2),
\end{equation}
the confinement of $z$ to the segment $(\omega_1,\omega_2)$, proved in Lemma~\ref{lem:signs-hqz}, reads
\begin{equation}\label{eq:intro-hyperbolic-range}
 T>0,\qquad 0<Y<T.
\end{equation}
By \eqref{eq:BC-intro}, $Y=(1-\nu)T+\ii\pi b_{\mu,\nu}+o(1)$ as $T\to\infty$: the drift $(1-\nu)T$ vanishes as $\nu\to1$, which is the half-period collision in these variables. The equation of motion \eqref{eq:elliptic-equation} reads
\begin{equation}\label{eq:intro-hyperbolic-PVI}
 \frac{\dd^2Y}{\dd T^2}=-V'(Y,T),
\end{equation}
where the prime denotes again the derivative with respect to the first variable, in the time-dependent potential
\begin{equation}\label{eq:intro-hyperbolic-V}
 V(Y,T)\ce\frac{\mu^2}{2}\sum_{n\in\mathbb Z}\frac{1}{\cosh^2(Y-nT)}
 -\frac12\sum_{n\in\mathbb Z}\frac{1}{\sinh^2(Y-2nT)}.
\end{equation}
Both sums are periodized Pöschl--Teller potentials: summing the Weierstrass functions over the imaginary period adds to each term its images. In these variables, Landen's reduction of three forces to two, which mixes the moduli $\tau$ and $\tfrac\tau2$, becomes transparent: the two forces of strength $\mu^2$, attached to the half-periods $0$ and $\tfrac\tau2$, merge into a single sum of images with spacing $T$, while the force attached to $\omega_2$ has images with spacing $2T$. Both are naturally adapted to the bounds \eqref{eq:intro-hyperbolic-range}. The terms $n=0$ form the time-independent Pöschl--Teller potential
\begin{equation}\label{eq:intro-PT}
 V_0(Y)\ce\frac{\mu^2}{2\cosh^2Y}-\frac{1}{2\sinh^2Y},
\end{equation}
integrable by quadrature. As $\nu\to1$, the trajectory approaches the half-period $\omega_2$, where $\vartheta_3(\cdot;\tau)$ vanishes. We call the \emph{Widom corner} the simultaneous limit $\mu,\nu\to1$, $L\to\infty$, in the scaling
\begin{equation}\label{eq:C-scale}
 \rho\ce\frac{1-\nu}{1-\mu}\in(0,1),\qquad
 \ell\ce(1-\mu)L>0
 \quad\text{fixed},
\end{equation}
and we measure the position by the positive quantity
\begin{equation}\label{eq:C-Xdef}
 X_{\mu,\nu}(L)
 \ce \frac{1-\mu}{4}\,e^{2Y_{\mu,\nu}(L)},
\end{equation}
where $Y_{\mu,\nu}(L)$ is the variable $Y$ of \eqref{eq:intro-hyperbolic-variables} evaluated on the solution, at $z=z(\tau(L);\mu,\nu)$, so that $\log\sqrt{X_{\mu,\nu}}$ equals $Y_{\mu,\nu}$ up to a constant.

Let $\DM(\ell;\rho)$ denote the Fredholm determinant on $\mathrm L^2(0,\ell)$ for the Markovian exponential kernel
\begin{equation}\label{eq:intro-Mik-kernel}
 K_{\mathrm{Mik}}(x,y)\ce\frac{1-\rho^2}{2}\,e^{-|x-y|}.
\end{equation}
At $\rho=0$, its symbol is the pure Fisher--Hartwig symbol $k^2/(k^2+1)$; for it, Widom's double-zero formula localizes exactly, with a vanishing error term, and the truncated determinant $e^{-\ell}(1+\ell/2)$ is elementary, since the limiting symbol is rational \cite{Mikaelyan,GinovyanMikaelyan}.

\begin{theoremC}[The Widom corner]
In the double scaling limit \eqref{eq:C-scale}, uniformly for $\rho$ in compact subsets of $[0,1)$:
\begin{enumerate}
\item[(i)] \emph{Connection.} The time offset between the elliptic trajectory and its autonomous limit, fixed at $L=\infty$ by the Gamma-function connection constants of the Borodin--Okounkov formula, converges after rescaling by $1-\mu$ to
\begin{equation}\label{eq:intro-offset}
 \Omega_\rho=\frac{\operatorname{arctanh}\rho}{\rho},\qquad \Omega_0=1.
\end{equation}
The value $\Omega_0=1$ is not only the continuous extension of $\Omega_\rho$: it is obtained independently on the segment $\nu=1$, from Widom's constant $c_\mu$.
\item[(ii)] \emph{Position.} $X_{\mu,\nu}(L)$ converges, locally uniformly in $\ell>0$, to the unique positive increasing solution $X_\rho$ of
\begin{equation}\label{eq:C-limitode}
 \left(\frac{\dd}{\dd\ell}\log\sqrt{X}\right)^2
 -\frac{2}{X}-\frac{1}{X^2}=\rho^2,
 \qquad X(0^+)=\frac{4}{1-\rho^2},
\end{equation}
whose time origin is the one fixed by (i).
\item[(iii)] \emph{Determinant.} $D_{\mu,\nu}(L)$ converges to $\DM(\ell;\rho)$, locally uniformly in $\ell\ge0$, with
\begin{equation}\label{eq:C-Dexplicit}
 \DM(\ell;\rho)=e^{-\ell}\left(
   \cosh(\rho\ell)+\frac{1+\rho^2}{2}\,\frac{\sinh(\rho\ell)}{\rho}\right).
\end{equation}
\end{enumerate}
\end{theoremC}

The limit \eqref{eq:C-Dexplicit}, extended continuously to $\rho=0$, is read off from the limiting trajectory through the quadrature
\begin{equation}\label{eq:C-Dquad}
 \DM(\ell;\rho)
 =\sqrt{\frac{X_\rho(\ell)}{X_\rho(0^+)}}\,
   \exp\!\left(-\ell-\int_0^\ell\frac{\dd l}{X_\rho(l)}\right).
\end{equation}
The determinant $\DM$ is also a relative spectral determinant: with the Robin conditions $f'(0)=f(0)$ and $f'(\ell)=-f(\ell)$, it is the ratio of the determinants of $-\partial_x^2+\rho^2$ and $-\partial_x^2+1$, and the formula of Gel'fand and Yaglom \cite{GelfandYaglom,Forman} gives \eqref{eq:C-Dexplicit} directly (Section~\ref{sec:C-Robin}).

At fixed $\ell$, the convergence of the determinant is elementary (Section~\ref{sec:C-operator}), and the closed form \eqref{eq:C-Dexplicit} also follows directly from the rational limiting symbol (Section~\ref{sec:C-Robin}). The content of Theorem~C is (i), which asserts that the large-length limit and the corner limit commute for the connection data: the transcendental connection data persist in the autonomous limit and select the limiting trajectory. The convergence in (iii) is not uniform on $(0,\infty)$: the exact rate $A_{\mu,\nu}L$ exceeds the slope $-(1-\rho)\ell$ of $\log\DM$ by $\tfrac12(1-\rho^2)(1-\mu)\ell$, which vanishes at fixed $\ell$ but is unbounded in $\ell$ at fixed $\mu$.

Equation \eqref{eq:C-limitode} is the energy equation of the Pöschl--Teller motion in corner variables: in the corner, the image forces become uniformly negligible. The energy is fixed by the asymptotic velocity, but the time origin of the quadrature is not fixed by the autonomous dynamics. It is inherited from the Gamma-function connection constants through $\tfrac{1}{\rho}\operatorname{arctanh}\rho$, and it determines the initial value $X_\rho(0^+)$. At fixed $\mu$, the same uniform estimate gives the passage from the Borodin--Okounkov regime to the double-zero asymptotics of Widom on $\nu=1$ (Section~\ref{sec:C}).

\subsection{Comparison with the existing literature}\label{sec:intro-literature}
\emph{Contributions.} The results of this paper are the identification of the elliptic connection data of the Fredholm solution by the Borodin--Okounkov coefficients, \eqref{eq:BC-intro} and Proposition~\ref{prop:BO-connection}; the total action integral in closed form (Theorem~A); for the two sech determinants, the exact length $\log\cosh\frac L2$, which realizes Landen's isogeny on finite intervals, the identification of the two individual solutions with the fibre of that isogeny (Proposition~\ref{prop:B-Landen-lift}), and the compression factor $\mathcal C$ as an explicit elliptic integral (Theorem~B); in the Widom corner, the persistence of the Gamma-function connection constants through the autonomous limit, which fixes the limiting trajectory (Theorem~C). The identification of $D_{\mu,\nu}$ with a Painlev\'e VI tau function, its Borodin--Okounkov asymptotics and Widom's double-zero asymptotics on $\nu=1$ are taken from \cite{DC}, where the folding of the sech determinants onto Manin's equation, through the quadratic transformation of Painlev\'e~VI, was observed at the level of the monodromy exponents only.

\emph{Total integrals.} Total-integral identities for distinguished Painlev\'e solutions were studied by Baik, Buckingham, DiFranco and Its \cite{BBDI}, by Riemann--Hilbert methods. No Riemann--Hilbert analysis is used in this paper: the only inputs are the Fredholm series at $L=0$ and the Borodin--Okounkov formula at $L=\infty$, transported along the trajectory by the Painlev\'e dynamics. A key feature of the method is that it enforces the modular properties of the solution, and not only of its tau function; this is what makes the corner of Theorem~C accessible.

In Bothner's treatment of the Ising constant problem \cite{BothnerIsing}, the relevant variation of the action localizes at the endpoints. For the Painlev\'e VI family considered here, the variation in $\mu$ also produces a potential integral along the full trajectory, which we evaluate from the Wiener--Hopf connection data. The variational mechanism belongs to the theory of extended isomonodromic differentials \cite{ILP,IP,Bertola}. The connection formulae conjectured by Iorgov, Lisovyy and Tykhyy \cite{ILT} and proved by Its, Lisovyy and Prokhorov \cite{ILP} determine the constant of a tau function from its monodromy data, and the same extended differential fixes the constants of thinned gap probabilities in the work of Bothner, Its and Prokhorov \cite{BIP}. The total action, which also involves the term $p\,q'$, requires in addition the selected solution and its Fredholm normalization at $L=0$.

Its and Prokhorov \cite{IP} show that, up to total differentials, the logarithmic derivative of a Painlev\'e tau function coincides with the classical action differential. For Painlev\'e VI, these total differentials are sums of local monodromy exponents multiplied by logarithms of gauge parameters of the Lax pair \cite[Section~3.6, (116)]{IP}. Such logarithms are non-local functions of the trajectory, to be recovered from the Riemann--Hilbert problem \cite[Section~3.1, footnote~f]{IP}, and they depend on the chosen Lax pair \cite[Remark~7]{IP}. For the present exponents, $\theta_0^2=\theta_1^2=\mu^2$ in the notation of \cite{IP}, their system \cite[(111)]{IP} gives along the solution
\begin{equation}\label{eq:IP-gauge}
 \frac{\dd}{\dd t}\bigl(\theta_0\log a+\theta_1\log b\bigr)
 =\frac{2\mu^2(q-t)}{q(q-1)\,t(t-1)},
\end{equation}
where $a,b$ are their gauge parameters at $0$ and $1$. Comparing with \eqref{eq:A-integral-forms}, the potential integral $\mu^2I_{\mu,\nu}$ of Theorem~A is, up to the elementary term $\frac{\mu^2}2\int\dd t/(t(t-1))$, the non-local gauge term $-\frac14(\theta_0\log a+\theta_1\log b)$ of \cite{IP}, which Theorem~A thereby evaluates in closed form.

Avoiding the Riemann--Hilbert analysis thus has a concrete advantage. Proposition~\ref{lem:action-variation} reduces all boundary terms to canonical fluxes $p\,\partial q$. The canonical transformations of Section~\ref{sec:hamiltonian} and the reconstruction of $(p,q)$ from the Fredholm series at $L=0$ and from the Borodin--Okounkov asymptotics at $L=\infty$ (Proposition~\ref{prop:upper-flux}) evaluate these fluxes without reference to a Lax pair. With the normalization $D_{\mu,\nu}(0)=1$, no indeterminate boundary term remains.

\emph{Torus Painlev\'e--Calogero.} Through the Painlev\'e--Calogero correspondence on the torus, Desiraju, Ghosal and Prokhorov \cite[Appendix~B]{DGP} study the two-body, rank-one reduction of the non-autonomous Calogero--Moser model, an elliptic Painlev\'e VI family parametrized by a single coupling $m$. Our family depends instead on the Bonnet parameter $\mu$, and the two families intersect only for $\mu=0$ and $(2m)^2=1$. Their solution $u=u(\tau;a,b)$ and the specialization $z=z(\tau;0,\nu)$ of our Fredholm solution are related by $u=\tfrac12z+\tfrac14(\tau-1)$, with $a=\tfrac14(1+\nu)$ and $b=\tfrac12b_{0,\nu}$. At this intersection, \eqref{eq:BC-intro} reduces to
\begin{equation}\label{eq:Manin-connection-comparison}
 \left.e^{2\ii\pi b_{\mu,\nu}}\right|_{\mu=0}
 =\left(
 \frac{\Gamma(\nu/2)\Gamma((1-\nu)/2)}
      {\Gamma(-\nu/2)\Gamma((1+\nu)/2)}
 \right)^2,
\end{equation}
in agreement with \cite[(B.5)]{DGP} at $m=\tfrac12$, the B-cycle phase being fixed to $-1$ by the Fredholm data: the Gamma quotient in \eqref{eq:Manin-connection-comparison} is negative for $0<\nu<1$, whereas the Fredholm branch has $e^{\ii\pi b_{0,\nu}}>0$. The agreement connects two different constructions, namely their reconstruction from Nekrasov--Okounkov partition functions and our derivation from the Borodin--Okounkov asymptotics of a scalar Wiener--Hopf determinant.

The torus Painlev\'e--Calogero framework is developed by Bonelli, Del Monte, Gavrylenko and Tanzini \cite{BDMGT}, by Desiraju \cite{DesirajuTorus}, and by Del Monte, Desiraju and Gavrylenko \cite{DDGdet,DDGsymp,DDGmod}, who provide Fredholm and partition-function representations, monodromy differentials and modular connection formulas. Bershtein, Gavrylenko and Grassi \cite{BGG} develop the action formalism and its relation to spectral quantization. In the present paper, $\nu$ specifies the Fredholm solution, which is then followed at fixed parameters as $L$, or equivalently $\tau$, varies. The common connection coefficient above compares the selected solutions; it does not assert an equality between the torus and the scalar Wiener--Hopf Fredholm determinants.

\emph{Monodromy data.} The signed exponents $(a,b,c,d)=(0,\mu,-\mu,1)$ of the Bonnet chart (Section~\ref{sec:hamiltonian}) have sum $a+b+c+d=1$. The parameters are therefore resonant: they lie on a reflection wall in parameter space, fixed by the reflection attached to the central node of the affine Weyl group $D_4^{(1)}$ \cite{Okamoto}, on which the line $p=0$ is invariant under the Hamiltonian flow. In this situation, the generic connection formulae, from Jimbo's asymptotics \cite{Jimbo82} to their conformal-block form \cite{GIL,ILT} and the constant problem \cite{ILP}, do not apply as they stand: several Gamma and Barnes factors of the connection coefficients acquire poles, and the limit onto the wall is not straightforward. The Borodin--Okounkov asymptotics of the Fredholm determinant supply the connection data directly, and this is the route followed here. At the critical point $t=1$, the solution has the form $q-1\sim c\,(t-1)^\nu$ of Jimbo \cite{Jimbo82}, and its elliptic form $z\sim\nu_1+\nu_2\tau$ is that of Guzzetti \cite{GuzzettiCPAM}; what the Fredholm representation adds is the identification of $(\nu,b_{\mu,\nu})$ for this solution, through the Borodin--Okounkov coefficients.

\emph{Fredholm representations.} General Painlev\'e VI tau functions admit conformal-block and Fredholm representations \cite{GIL,GL}, and they are Widom constants \cite{CGL}. Our scalar Wiener--Hopf family is a case in which the Fredholm determinant fixes both the trajectory and the absolute normalization. In Fourier space, $D_{\mu,\nu}$ is a weighted sine-kernel determinant with a hyperbolic weight \cite{CT}. Bothner, Deift, Its and Krasovsky \cite{BDIK} treat constant thinning on a finite sine-kernel interval, where elliptic functions enter the asymptotics rather than the dynamics. Tau-function methods for gap probabilities of Painlev\'e VI type go back to Forrester and Witte \cite{ForresterWitte}.

\emph{Individual branches.} For Theorem~B, equality of the determinant products does not by itself identify the individual Painlev\'e solutions: distinct rational realizations may share the same reduced Hamiltonian, and the corresponding elliptic positions and branches must still be determined. When the two exponents differ, the same length map meets an obstruction at short length (Remark~\ref{rem:B-complementary}).

\emph{Widom's theorem.} For Wiener--Hopf symbols vanishing quadratically at the origin, Widom \cite[Theorem~4]{Widom} proved that the determinant acquires an affine factor in the length, through estimates that are not explicit; a closed-form evaluation of the determinant for the most elementary rational symbol with a double zero had been obtained earlier by Mikaelyan \cite{Mikaelyan}, in connection with prediction theory \cite{GinovyanMikaelyan}. Widom's result assumes real zeros, whereas the interior symbols considered here vanish at $k=\pm\ii(1-\nu)$, close to the origin. Theorem~C carries the analysis of our family to its end: the transition is controlled by a uniform elliptic estimate and by the connection at infinity of an autonomous Pöschl--Teller dynamics, and it yields the scaled position of the Painlev\'e solution in addition to the scalar operator limit. In this corner, the gap probability becomes that of a Markovian process, namely a renewal process (Section~\ref{sec:C-Robin}). For Toeplitz determinants, the emergence of a Fisher--Hartwig singularity, as zeros of the symbol approach the contour, was analysed by Claeys, Its and Krasovsky \cite{CIK}, with a transition described by Painlev\'e~V. Here the transition is elementary: the singularity that emerges is a double zero, that is, a Fisher--Hartwig singularity of integer exponent, and in the corner the limiting symbol is the simplest rational one.

\subsection{Idea of the proofs and organization of the paper}\label{sec:intro-organization}

To compute the finite part of the action \eqref{eq:intro-action}, we vary it with respect to a parameter of the family at fixed integration limits. Since the trajectory satisfies Hamilton's equations, the variation of the trajectory contributes only at the endpoints, and the explicit variation of the Hamiltonian remains under the integral:
\begin{equation}\label{eq:intro-action-variation}
 \partial_\mu S(t_0,t_1)
 =\bigl[p\,\partial_\mu q\bigr]_{t_0}^{t_1}
 -\int_{t_0}^{t_1}
   \left.\partial_\mu H\right|_{p,q,t}\,\dd t.
\end{equation}
This holds at finite limits; the passage to $t_0=+\infty$ and $t_1\to1$ requires estimates locally uniform in the parameters, which are supplied by the small-length expansion and by Lemma~\ref{lem:differentiated-BO}. In our family, $\mu$ enters the potential, so that the remaining integral samples the entire trajectory. The small-length Fredholm expansion and the large-length connection formula supply the boundary data; comparison of the parameter variations yields differential identities for the convergent integral $I_{\mu,\nu}$, and regularity at $\mu=0$ fixes the integration constant of $\mu I_{\mu,\nu}$. In elliptic coordinates, the outcome is the following identity, proved in Section~\ref{sec:connection}, which underlies Theorem~A and the elliptic proof of Theorem~B.

\begin{lemma}[Normalized total logarithmic differential]\label{cor:total-differential}
Let $0<\mu<\nu<1$, $\tau_L=\tau(L)$, and let $z=z(\tau;\mu,\nu)$ be the selected solution. Then
\begin{equation}\label{eq:total-differential}
 \dd_{\rm tot}\log D_{\mu,\nu}(L)
 =\mathrm I\,\dd(2\ii\pi\tau)+\mathrm{II}\,\dd\mu+\mathrm{III}\,\dd\nu,
\end{equation}
where
\begin{equation}\label{eq:total-time-component}
 \mathrm I=\left.\left\{\frac12\left(\dot z+
 \frac{\partial_z\log\vartheta_3(z;\tau)}{2\ii\pi}\right)^2
 -\frac{\mu^2}{2(2\ii\pi)^2}\left(\wp(z;\tfrac\tau2)+2e_3(\tau)\right)\right\}\right|_{\tau=\tau_L},
\end{equation}
and
\begin{align}
 \mathrm{II}={}&\left.\left((2\ii\pi\dot z+\partial_z\log\vartheta_3(z;\tau))\partial_\mu z\right)\right|_{\tau=\tau_L}+\mu L\nonumber\\
 &-\mu\partial_\mu\left\{\mu\int_0^{\tau_L}
 [\wp(z(\tau);\tfrac\tau2)+e_3(\tau)-2e_2(\tau)]\frac{\dd\tau}{2\ii\pi}\right\},\label{eq:total-mu-component}\\
 \mathrm{III}={}&\left.\left((2\ii\pi\dot z+\partial_z\log\vartheta_3(z;\tau))\partial_\nu z\right)\right|_{\tau=\tau_L}\nonumber\\
 &-\mu^2\partial_\nu\left\{\int_0^{\tau_L}
 [\wp(z(\tau);\tfrac\tau2)+e_3(\tau)-2e_2(\tau)]\frac{\dd\tau}{2\ii\pi}\right\}.\label{eq:total-nu-component}
\end{align}
\end{lemma}
Here $\dd_{\rm tot}$ differentiates in the deformation variable and in both parameters; the parameter derivatives act on the solution at fixed $\tau$, the integration limits are independent of $\mu,\nu$, and the integrals are understood as limits from $\tau_0\to\ii0^+$. For $\mu\ne0$, an integral along the elliptic solution remains, as expected from the general theory in the rational representation \cite{ILP,IP}; for $\mu=0$, the variations localize at the endpoints.

Section~\ref{sec:A} starts from the rational Painlev\'e VI identification and the Borodin--Okounkov data of \cite{DC}. The Fredholm trace at $L=0$ fixes the normalization of the action, and comparison with the connection data at $L=\infty$ evaluates the integral. Section~\ref{sec:B} first squares the compressed sech operator, unitarily equivalent to a Carleman operator, then applies Okamoto's transformation and the isogeny to match the individual elliptic branches with their Fredholm initial data. Section~\ref{sec:C} uses modular inversion to separate the hyperbolic forces from their lattice images; a uniform bound on the time of travel transports the phase at fixed parameters down to the scaling regime, including $\nu=1$, and the reconstruction yields both the Markovian limit and the Widom asymptotics at fixed $\mu$. The appendices collect the elliptic conventions and the complementary computations.

\section{The total action integral}\label{sec:A}
This section proves Theorem~A. Section~\ref{sec:operator} defines the operator $W_L[\sigma]$ and gives the Fourier form of the determinant. Section~\ref{sec:hamiltonian} recalls the sixth Painlev\'e equation with Okamoto's Hamiltonian and specializes it to the Bonnet family. There, Okamoto's Hamiltonian is quadratic in the momentum; completing the square is a time-independent canonical transformation, which moreover exposes the even dependence on the single monodromy exponent $\mu$ parametrizing the family. The explicit $\mu$-derivative of the resulting Hamiltonian then governs the parameter variations of the action. Section~\ref{sec:elliptic-action} transfers these identities to elliptic coordinates by means of Landen's isogeny. Sections~\ref{sec:short-end} and~\ref{sec:BO} reconstruct the canonical variables from the determinant as $L\to0$ and as $L\to\infty$, respectively. Section~\ref{sec:connection} compares both limits, and a final Barnes--Gamma computation evaluates the integral.

The independent variables and positions used throughout are collected in Table~\ref{tab:variables}.

\begin{table}[ht]
\centering\small
\renewcommand{\arraystretch}{1.15}
\begin{tabular}{@{}lll@{}}
\toprule
Variable & Meaning & Defined in\\
\midrule
$L$ & length of the interval & \eqref{eq:intro-modulus-chain}\\
$t=\tfrac12(1+\coth L)$ & rational independent variable & \eqref{eq:coordinates}\\
$s=\coth^2\frac L2$ & isogenous rational variable & Remark~\ref{rem:isogeny}\\
$\tau$ & elliptic modulus & \eqref{eq:intro-modulus-chain}\\
$q$, $z$ & rational and elliptic positions of the solution & \eqref{eq:coordinates}\\
$T$, $Y$ & hyperbolic time and position, measured from $\omega_2$ & \eqref{eq:intro-hyperbolic-variables}\\
$\ell$, $\rho$ & corner length and corner parameter & \eqref{eq:C-scale}\\
$X$ & corner position & \eqref{eq:C-Xdef}\\
$Z$ & elliptic position of the Manin solution ($\mu=0$) & \eqref{eq:B-Manin-data}\\
$z_\pm$ & the two lifts of $Z$ for the sech determinants & \eqref{eq:B-lifts}\\
\bottomrule
\end{tabular}
\caption{Independent variables and positions used in the paper.}\label{tab:variables}
\end{table}

\subsection{The Wiener--Hopf operator and its Fourier realization}\label{sec:operator}
Our Fourier conventions are adapted to the probability convolution kernel $K_\mu$, normalized on the whole line:
\begin{equation}\label{eq:Fourier-convention}
 \widehat f(k)=\int_{\mathbb R}e^{-\ii kx}f(x)\,\dd x,\qquad
 f(x)=\int_{\mathbb R}e^{\ii kx}\widehat f(k)\frac{\dd k}{2\pi},
\end{equation}
for which
\begin{equation}\label{eq:sine-weight}
 \widehat K_\mu(k)=\frac{1+\cos(\pi\mu)}{\cos(\pi\mu)+\cosh(\pi k)},\qquad \widehat K_\mu(0)=1.
\end{equation}
The normalization $\widehat K_\mu(0)=1$ is the Fourier translation of $\int_{\mathbb R}K_\mu=1$: the nonnegative kernel $K_\mu$ is a probability density on the real line. Its Fourier transform \eqref{eq:sine-weight} is also real, even and strictly positive for real $k$, so that $\sqrt{\widehat K_\mu}$ below is a real, even function. For real $k$, $0\le\sigma_{\mu,\nu}(k)=1-\xi\widehat K_\mu(k)\le1$; hence the stationary determinantal point process with kernel $\xi K_\mu$, thinned or not, is well defined by Soshnikov's criterion.
Let $P_L$ be multiplication by the indicator of $[0,L]$, and let a function of $k$ act on Fourier transforms by multiplication. With $\sigma_{\mu,\nu}$ the symbol \eqref{eq:symbol}, the truncated Wiener--Hopf operator of \eqref{eq:normalizations} is
\begin{equation}\label{eq:original-operator}
 W_L[\sigma]=P_L\mathcal F^{-1}\sigma\,\mathcal F P_L,
 \qquad
 D_{\mu,\nu}(L)=\det W_L[\sigma_{\mu,\nu}]=\mathcal D_\mu(L;\xi),
\end{equation}
regarded as an operator on $\mathrm L^2([0,L],\dd x)$.
The transform \eqref{eq:Fourier-convention} is unitary onto $\mathrm L^2(\mathbb R,\dd k/(2\pi))$. After centering the interval by translation, the compressed operator $\xi K_\mu$ factors through $\sqrt{\widehat K_\mu}\,\mathcal F P_L$, which is Hilbert--Schmidt since $\widehat K_\mu$ is integrable and the interval finite. Interchanging the two factors by the usual identity $\det(\Id-AB)=\det(\Id-BA)$ gives the kernel, with respect to $\dd k$,
\begin{equation}\label{eq:Fourier-unscaled}
 \sqrt{\widehat K_\mu(k_1)}\,
 \frac{\sin\bigl(L(k_1-k_2)/2\bigr)}{\pi(k_1-k_2)}\,
 \sqrt{\widehat K_\mu(k_2)}.
\end{equation}
Rescaling $k$ by $L$ yields
\begin{equation}\label{eq:Fourier-kernel}
 \widehat{\mathcal K}(k_1,k_2) \ce
 \sqrt{\widehat K_\mu(k_1/L)}\,
 \frac{\sin\bigl((k_1-k_2)/2\bigr)}{\pi(k_1-k_2)}\,
 \sqrt{\widehat K_\mu(k_2/L)},
\end{equation}
diagonal values being defined by continuity. Hence $\mathcal D_\mu(L;\xi)=\det(\Id-\xi\widehat{\mathcal K})$ on $\mathrm L^2(\mathbb R,\dd k)$.

\subsection{Hamiltonian structure and parameter variations}\label{sec:hamiltonian}
The variational formula for the action is Proposition~\ref{lem:action-variation}; Lemma~\ref{lem:signs-hqz} fixes the signs of the canonical variables on which it rests.

\subsubsection{The sixth Painlev\'e equation}
The rational sixth Painlev\'e equation reads
\begin{equation}\label{eq:general-PVI}
\begin{aligned}
 q''={}&\frac12\left(\frac1q+\frac1{q-1}+\frac1{q-t}\right)q'^2
 -\left(\frac1t+\frac1{t-1}+\frac1{q-t}\right)q'\\
 &+\frac{q(q-1)(q-t)}{t^2(t-1)^2}
 \left(\alpha+\beta\frac{t}{q^2}+\gamma\frac{t-1}{(q-1)^2}
 +\delta\frac{t(t-1)}{(q-t)^2}\right).
\end{aligned}
\end{equation}
Primes denote differentiation with respect to the natural independent variable of each function, at fixed parameters; in \eqref{eq:general-PVI} this variable is $t$.
In terms of signed monodromy exponents $a,b,c,d$,
\begin{equation}\label{eq:general-signed-exponents}
 [\alpha,\beta,\gamma,\delta]=[a^2/2,-b^2/2,c^2/2,(1-d^2)/2].
\end{equation}
In the chart used here, the Bonnet family corresponds to $[\alpha,\beta,\gamma,\delta]=[0,-\mu^2/2,\mu^2/2,0]$, see \eqref{eq:original-PVI-parameters}, that is, to squared exponents $(a^2,b^2,c^2,d^2)=(0,\mu^2,\mu^2,1)$.

Equation \eqref{eq:general-PVI} is equivalent to Hamilton's equations
\begin{equation}\label{eq:general-Hamilton-equations}
 q'=\frac{\partial H}{\partial p},\qquad p'=-\frac{\partial H}{\partial q},
\end{equation}
for Okamoto's Hamiltonian, polynomial in the canonical variables \cite{Okamoto},
\begin{equation}\label{eq:general-Okamoto}
 H_1(p,q,t)\ce\frac{q(q-1)(q-t)}{t(t-1)} \left( p^2 -p \left( \frac{b}{q}+ \frac{c}{q-1}+\frac{d-1}{q-t}\right)-
 \frac{a^2-(b+c+d-1)^2}{4 q(q-1)} \right).
\end{equation}
Elimination of the momentum yields \eqref{eq:general-PVI} with the coefficients \eqref{eq:general-signed-exponents}, which are even in each exponent, whereas $H_1$ is not. The Hamiltonian $H_2$ of Tsegel'nik \cite{Tsegelnik}, in the normalization of Conte \cite[(70)]{Conte2017}, is even in the four exponents. The two Hamiltonians are related by a time-dependent shift of the momentum, so that their momenta $p_1,p_2$ differ along a solution, whereas the position $q$ is the same.

The elliptic form of \eqref{eq:general-PVI} was first written by R.~Fuchs \cite{Fuchs}, simplified by Painlev\'e \cite[p.~1117]{Painleve1906}, and much later rediscovered by Manin \cite{Manin} and by Babich and Bordag \cite{BabichBordag}; see \cite{Conte2017} and \cite[Appendix~B.1]{ConteMusette} for this history. We use the conventions of \cite[Section~8 and Appendix~B]{ZZ}. For a modulus $\tau$ in the upper half-plane, let
\begin{equation}\label{eq:periods}
 \omega_0=0,\quad\omega_1=\tfrac12,\quad\omega_2=\tfrac{1+\tau}2,\quad\omega_3=\tfrac\tau2,
 \qquad e_j=\wp(\omega_j;\tau),
\end{equation}
with $\wp(z;\tau)\ce\wp(z\mid1,\tau)$. The change of variables
\begin{equation}\label{eq:coordinates}
 t=\frac{e_1-e_3}{e_1-e_2},\qquad
 q=\frac{e_1-e_3}{e_1-\wp(z;\tau)}
\end{equation}
transforms \eqref{eq:general-PVI} into
\begin{equation}\label{eq:general-elliptic-PVI}
 (2\ii\pi)^2\ddot z=\frac12\left(
 b^2\wp'(z;\tau)+a^2\wp'(z+\omega_1;\tau)
 +d^2\wp'(z+\omega_2;\tau)+c^2\wp'(z+\omega_3;\tau)\right),
\end{equation}
with the correspondence
\begin{equation}\label{eq:singularity-table}
 \begin{array}{c|cccc}
 z & \omega_0 & \omega_1 & \omega_2 & \omega_3\\ \hline
 q & 0 & \infty & t & 1\\
 \text{squared exponent} & b^2 & a^2 & d^2 & c^2
 \end{array}
\end{equation}
With the convention \eqref{eq:general-signed-exponents}, the symmetry of the force coefficients under permutation of the half-periods is therefore preserved.

We also use the hyperbolic variables \eqref{eq:intro-hyperbolic-variables},
\[
 T=-\frac{\ii\pi\tau}{2},\qquad Y=\ii\pi(z-\omega_2).
\]
They give the natural form of Landen's isogeny: the half-modulus $\tau/2$ of the elliptic equation becomes the spacing $T$ of the images, whereas the full lattice has spacing $2T$, see \eqref{eq:intro-hyperbolic-PVI}. They are also the variables of the proof of Theorem~C (Section~\ref{sec:C}).

\subsubsection{The Bonnet specialization}
The Bonnet family has squared exponents $(b^2,a^2,d^2,c^2)=(\mu^2,0,1,\mu^2)$. Since $H_1$ depends on the signs, we fix the representative $b=\mu$, $c=-\mu$, $a=0$, $d=1$; the Painlev\'e VI coefficients, being even, do not depend on this choice. These parameters lie on a reflection wall of the extended affine Weyl group of type $D_4^{(1)}$ \cite{Okamoto}; the trivial solution $\xi=0$, for which $D_{\mu,\nu}\equiv1$, lies on the corresponding invariant line. Lying on such a wall is necessary, but not sufficient, for the existence of classical solutions. Two features of this choice are used throughout. First, $H_1$ is quadratic in the momentum with a single term linear in $\mu$:
\begin{equation}\label{eq:Okamoto-specialized}
 H_1(p_1,q,t)=\frac{q(q-1)(q-t)}{t(t-1)}
 \left(p_1^2+\frac{\mu\,p_1}{q(q-1)}\right).
\end{equation}
Second, since $d=1$, the term $(d-1)p/(q-t)$ of \eqref{eq:general-Okamoto} is absent; this makes the birational reconstruction of $q$ from the reduced Hamiltonian linear, see \eqref{eq:short-reconstruction}, and underlies the sign properties of Lemma~\ref{lem:signs-hqz}.

The odd dependence on $\mu$ is removed by completing the square,
\begin{equation}\label{eq:complete-square}
 q(q-1)p_1^2+\mu p_1
 =q(q-1)\left(p_1+\frac{\mu}{2q(q-1)}\right)^2
  -\frac{\mu^2}{4q(q-1)}.
\end{equation}
The map $(p_1,q)\mapsto(p,q)$, $p\ce p_1+\mu/\bigl(2q(q-1)\bigr)$, is canonical, with generating function $g(q)=-\frac\mu2\log\frac{q}{q-1}$ and $p=p_1-\partial_qg$. Since $g$ does not depend on $t$, the transformed Hamiltonian is
\begin{equation}\label{eq:H}
 H(p,q,t)
 \ce H_1\!\left(p-\frac{\mu}{2q(q-1)},q,t\right)
 =\frac{q-t}{t(t-1)}
   \left(q(q-1)p^2-\frac{\mu^2}{4q(q-1)}\right),
\end{equation}
which depends on the parameters only through $\mu^2$. From now on, $p$ denotes this momentum.

On the Bonnet side, the independent variable is $t=\tfrac12(1+\coth L)\in(1,\infty)$. Hence the modulus $1/t$ lies in $(0,1)$, so that $\tau\in\ii\mathbb R_+$ and $e_1>e_2>e_3$ are real; this is a consequence of the probabilistic identification, not a convention. The Jacobians are
\begin{equation}\label{eq:Jacobians}
 \dd L=-2\sinh^2 L\,\dd t=-\frac{\dd t}{2t(t-1)},\qquad
 \dd t=-\frac{(e_1-e_2)t(t-1)}{\ii\pi}\,\dd\tau,
\end{equation}
and \eqref{eq:general-elliptic-PVI} reduces to \eqref{eq:elliptic-equation} by Landen's identity \eqref{eq:landen-differentiated}. In particular $T>0$ is real.

Along the Fredholm solution $(p(t),q(t))$, let
\begin{equation}\label{eq:H-along}
 H(t)\ce H\bigl(p(t),q(t),t\bigr)=H_1\bigl(p_1(t),q(t),t\bigr).
\end{equation}
The identification of \cite{DC} reads
\begin{equation}\label{eq:Hsign}
 \partial_t\log D_{\mu,\nu}(L(t))=H(t),
\end{equation}
the normalization of the tau function being fixed by $D_{\mu,\nu}(0)=1$. The reduced Hamiltonian is
\begin{equation}\label{eq:h-def}
 h(t)\ce t(t-1)H(t),
 \qquad
 h(t(L))=-\tfrac12\,\partial_L\log D_{\mu,\nu}(L).
\end{equation}
Since $H=h/\bigl(t(t-1)\bigr)$ with a factor depending on $t$ alone, the Poisson bracket of $h$ with $H$ vanishes. Along any solution, the total derivative of $h$ therefore equals its explicit one:
\begin{equation}\label{eq:h-prime}
 h'(t)=\left.\partial_th\right|_{p,q}=-\left(q(q-1)p^2-\frac{\mu^2}{4q(q-1)}\right)=-\frac{h}{q-t}.
\end{equation}
As first observed by Okamoto \cite{Okamoto}, the canonical variables are birational functions of the reduced Hamiltonian and its derivatives. For $d=1$, the value of the last monodromy exponent, this reconstruction is particularly simple. By \eqref{eq:Jacobians}, \eqref{eq:h-def}, \eqref{eq:h-prime} and the first Hamilton equation,
\begin{equation}\label{eq:short-reconstruction}
\begin{gathered}
 t(t-1)\,h'(t)=\tfrac14\,\partial_L^2\log D_{\mu,\nu}(L)\big|_{L=L(t)},\\
 q(t)=t-\frac{h(t)}{h'(t)},\qquad
 p(t)=\frac{t(t-1)\,q'(t)}{2q(t)\,(q(t)-1)\,(q(t)-t)}.
\end{gathered}
\end{equation}
The Fredholm series thus determines both canonical variables, and not only their Hamiltonian. Differentiating \eqref{eq:h-prime} once more and eliminating $p,q$ yields the Jimbo--Miwa--Okamoto sigma-form \cite[(C3)]{DC}
\begin{equation}\label{eq:h-sigma-check}
 [t(t-1)h'']^2+4t(t-1)h'^3
 -4(2t-1)hh'^2+4h^2h'-\mu^2h'^2=0.
\end{equation}

\begin{lemma}[Signs of the reduced Hamiltonian and localization of the solution]\label{lem:signs-hqz}
For $0\le\mu<\nu<1$ and $L>0$, with $t=t(L)$, the Fredholm solution satisfies
\begin{equation}\label{eq:global-q-domain}
 h(t)>0,\qquad h'(t)<0,\qquad q(t)>t>1.
\end{equation}
On the elliptic branch selected as $L\downarrow0$, with $\tau=\tau(L)\in\ii\mathbb R_+$,
\begin{equation}\label{eq:z-segment}
 \Re z(\tau)=\frac12,\qquad
 0<\Im z(\tau)<\frac12\Im\tau.
\end{equation}
\end{lemma}
\begin{proof}
For $0\le\mu<\nu<1$, one has $0<\xi<1$, and $K_\mu$ is an even, strictly positive probability density. Since, in the operator norm \eqref{eq:operator-and-trace-norms}, $\opnorm{\xi K_\mu}\le\xi\sup\widehat K_\mu=\xi<1$, the resolvent $R=\xi K_\mu(\Id-\xi K_\mu)^{-1}$ on $\mathrm L^2(0,L)$ is given by a convergent Neumann series and has a strictly positive kernel $R_L(x,y)$. Let $R(L)\ce R_L(L,L)$ and $\widetilde R(L)\ce R_L(0,L)$ denote the resolvent kernel at coincident and at opposite endpoints, as functions of the length of the interval. Then $\partial_L\log D_{\mu,\nu}(L)=-R(L)$, and Gaudin's relation for even-difference kernels \cite{DC}, $R'(L)=\widetilde R(L)^2$, gives
\begin{equation}\label{eq:Fredholm-log-concavity}
 \partial_L\log D_{\mu,\nu}(L)=-R(L)<0,\qquad
 \partial_L^2\log D_{\mu,\nu}(L)=-\widetilde R(L)^2<0.
\end{equation}
By \eqref{eq:h-def} and \eqref{eq:short-reconstruction}, the first inequality gives $h>0$ and the second $h'<0$, since $t(t-1)>0$. Hence $q=t-h/h'>t>1$.

By \eqref{eq:coordinates}, $e_1-\wp(z)=(e_1-e_3)/q$, and $q>t$ is equivalent to $\wp(z)\in(e_2,e_1)$. For $\tau\in\ii\mathbb R_+$, $\wp$ maps the boundary of the rectangle with vertices $\omega_0,\omega_1,\omega_2,\omega_3$ bijectively onto $\mathbb R\cup\{\infty\}$ \cite[\S23.5]{DLMF}, and the values in $(e_2,e_1)$ are attained on the open segment $(\omega_1,\omega_2)$. Since $\wp$ is even and of order two, each value of $q$ has exactly two preimages $\pm z$ in a period parallelogram, distinct away from the half-periods; the map $z\mapsto q$ is two-to-one. Every preimage of a value $q>t$ is therefore congruent to a point of the segment \eqref{eq:z-segment} or to its opposite. Since $q$ never meets $0,1,t,\infty$, the trajectory meets no half-period, and the branch fixed by \eqref{eq:short-z} as $L\downarrow0$ is continued to all $L>0$ on this segment. Moreover, although the $\mu^2$-term of \eqref{eq:elliptic-equation} is singular on the lattice generated by $1$ and $\tau/2$, the solution never reaches its points, all of which have integer real part; in particular it does not meet the half-period $\omega_3=\tau/2$, where $q=1$. In the hyperbolic variables, \eqref{eq:z-segment} reads $0<Y<T$, in agreement with \eqref{eq:intro-hyperbolic-range}, and this force is a sum of inverse squared hyperbolic cosines, regular for real $Y$.
\end{proof}

\subsubsection{Parameter variations of the action}
The exponent $\mu$ enters both the equation, through $\mu^2$ in \eqref{eq:H}, and the initial conditions, whereas $\nu$ enters only the initial conditions. A function evaluated along the Fredholm solution thus depends on $\mu$ explicitly and implicitly, through $q=q(t;\mu,\nu)$ and $p=p(t;\mu,\nu)$. At fixed canonical variables,
\begin{equation}\label{eq:dmuH}
 \left.\partial_\mu H\right|_{p,q,t}=-\frac{\mu\,(q-t)}{2t(t-1)q(q-1)},
\end{equation}
and the first Hamilton equation gives $pq'=2H+\mu^2(q-t)/\bigl(2t(t-1)q(q-1)\bigr)$. With $t_0\ce t(L_0)$ and $t_L\ce t(L)$, we write the potential term through the truncated integral
\begin{equation}\label{eq:I-truncated}
\begin{gathered}
 I_{\mu,\nu}(L_0,L)\ce\frac12\int_{t_L}^{t_0}\left(1-\frac{q-t}{q(q-1)}\right)\frac{\dd t}{t(t-1)},
 \\
 \int_{t_0}^{t_L}\frac{q-t}{t(t-1)q(q-1)}\,\dd t=2I_{\mu,\nu}(L_0,L)-2(L-L_0),
\end{gathered}
\end{equation}
the second identity because $(t-1)/t=e^{-2L}$. The constant $1$ cannot be taken out of the integrand of $I_{\mu,\nu}(L_0,L)$ when $L\to\infty$: separately, both terms diverge logarithmically at $t=1$, and only their combination converges, with extensive part exactly $-2(L-L_0)$. The parameters enter $I_{\mu,\nu}(L_0,L)$ only implicitly. Its limit as $L_0\to0$ and $L\to\infty$ is the total integral $I_{\mu,\nu}$ of Theorem~A; its convergence is proved in Section~\ref{sec:connection}.

The natural endpoints are $L=0$, where $D_{\mu,\nu}(0)=1$, and $L=\infty$, where the connection data are read. Neither can be used directly. As $L\to\infty$, $\log D_{\mu,\nu}$ grows linearly in $L$ by \eqref{eq:BO-intro}, and so does the potential term, through $-2L$ in \eqref{eq:I-truncated}; as $L\to0$, the canonical variables are singular, $q\propto L^{-2}$ by \eqref{eq:short-flux}. Interchanging parameter derivatives with either limit therefore requires estimates locally uniform in $(\mu,\nu)$. We regularize by fixing $0<L_0<L$ independently of $\mu,\nu$; the cutoffs are removed in Section~\ref{sec:connection}, after the divergent terms have cancelled.

\begin{proposition}[Parameter variations of the action]\label{lem:action-variation}
Fix $0<L_0<L$ independently of $\mu,\nu$. Let
\begin{equation}\label{eq:action}
 S(t_0,t_L;\mu,\nu)\ce\int_{t_0}^{t_L}(pq'-H)\,\dd t
\end{equation}
along the Fredholm solution. Then
\begin{align}
 \partial_\mu S&=[p\,\partial_\mu q]_{t_0}^{t_L}
 +\mu I_{\mu,\nu}(L_0,L)-\mu(L-L_0),\label{eq:variation-rational}\\
 \partial_\nu S&=[p\,\partial_\nu q]_{t_0}^{t_L},\label{eq:variation-nu}\\
 \log\frac{D_{\mu,\nu}(L)}{D_{\mu,\nu}(L_0)}&=S-\mu^2I_{\mu,\nu}(L_0,L)+\mu^2(L-L_0).\label{eq:action-logD}
\end{align}
Consequently,
\begin{align}
 \partial_\mu\log\frac{D_{\mu,\nu}(L)}{D_{\mu,\nu}(L_0)}
 &=[p\,\partial_\mu q]_{t_0}^{t_L}-\mu\,\partial_\mu\bigl(\mu I_{\mu,\nu}(L_0,L)\bigr)+\mu(L-L_0),\label{eq:combined-variation}\\
 \partial_\nu\log\frac{D_{\mu,\nu}(L)}{D_{\mu,\nu}(L_0)}
 &=[p\,\partial_\nu q]_{t_0}^{t_L}-\mu^2\,\partial_\nu I_{\mu,\nu}(L_0,L).\label{eq:combined-variation-nu}
\end{align}
\end{proposition}
\begin{proof}
This is the mechanism of \cite{ILP}, already used for the Ising tau function of Painlev\'e III in \cite{BothnerIsing}. The limits $t_0,t_L$ do not depend on $\mu,\nu$. Differentiating under the integral sign and integrating by parts,
\begin{equation}\label{eq:IPP}
 \partial_\mu(pq'-H)=\partial_t(p\,\partial_\mu q)
 +(q'-\partial_pH)\,\partial_\mu p-(p'+\partial_qH)\,\partial_\mu q
 -\left.\partial_\mu H\right|_{p,q,t}.
\end{equation}
Hamilton's equations \eqref{eq:general-Hamilton-equations} cancel the two middle terms, and \eqref{eq:dmuH} with \eqref{eq:I-truncated} gives \eqref{eq:variation-rational}. The same computation with $\nu$ gives \eqref{eq:variation-nu}, since $H$ has no explicit dependence on $\nu$. By \eqref{eq:Hsign}, $\log\bigl(D(L)/D(L_0)\bigr)=\int_{t_0}^{t_L}H\,\dd t$, and $pq'-H=H+\mu^2(q-t)/\bigl(2t(t-1)q(q-1)\bigr)$ gives \eqref{eq:action-logD} by \eqref{eq:I-truncated}. Differentiating \eqref{eq:action-logD} and inserting \eqref{eq:variation-rational} and \eqref{eq:variation-nu} gives the last two identities.
\end{proof}
The quantities $p\,\partial_\mu q$ and $p\,\partial_\nu q$ are the canonical boundary terms, also called boundary fluxes below. They are the coefficients of $p\,\dd q$ under parameter variation at fixed $t$; no conservation law is implied by this terminology. The term $\mu(L-L_0)$ in \eqref{eq:combined-variation} reproduces the $\mu$-derivative of the linear growth $A_{\mu,\nu}L$, and \eqref{eq:combined-variation} is the rational form of the $\mu$-component \eqref{eq:total-mu-component}.

\subsection{Landen's isogeny and the elliptic action}\label{sec:elliptic-action}
The elliptic action rests on two scalar identities: Landen's identity (Lemma~\ref{lem:isogeny-scalar}) and the completion of the kinetic square (Lemma~\ref{lem:heat-square}).
In the coordinates \eqref{eq:coordinates}, the half-period formulas give
\begin{equation}\label{eq:halfperiod}
 \wp(z;\tau)=e_1-(e_1-e_2)\frac{t}{q},\qquad
 \wp(z+\omega_3;\tau)=e_2+(e_1-e_2)\frac{t-1}{q-1}.
\end{equation}
Consequently,
\begin{equation}\label{eq:observable-transform}
 \frac{q-t}{t(t-1)q(q-1)}\,\dd t
 =\bigl(\wp(z;\tau)+\wp(z+\omega_3;\tau)+e_3\bigr)\frac{\dd\tau}{\ii\pi}.
\end{equation}
By Landen's identity (Lemma~\ref{lem:isogeny-scalar} below), the two position-dependent terms in \eqref{eq:observable-transform} combine into a single Weierstrass function of half modulus. The lattice $\Lambda_\tau=\mathbb Z+\tau\mathbb Z$ is a sublattice of index two of $\Lambda_{\tau/2}$, and the projection $\mathbb C/\Lambda_\tau\to\mathbb C/\Lambda_{\tau/2}$, which identifies $z$ with $z+\omega_3$, is two-to-one: this is the isogeny of degree two. That this identity simplifies the elliptic form of Painlev\'e VI when two of its coefficients are equal, as here $b^2=c^2=\mu^2$, was observed by Manin \cite[Section~1.6(b)]{Manin}.
\begin{lemma}[Landen's identity]\label{lem:isogeny-scalar}
For $z\notin\Lambda_{\tau/2}$,
\begin{equation}\label{eq:landen}
 \wp(z;\tau)+\wp(z+\omega_3;\tau)=\wp(z;\tau/2)+e_3(\tau).
\end{equation}
\end{lemma}
\begin{proof}
Both sides are elliptic with respect to $\Lambda_{\tau/2}$, and their derivatives agree \cite[Section~1.6(b)]{Manin}:
\begin{equation}\label{eq:landen-differentiated}
 \wp'(z;\tau/2)=\wp'(z;\tau)+\wp'(z+\omega_3;\tau).
\end{equation}
The additive constant follows from the Laurent expansions at $z=0$: the principal parts $z^{-2}$ cancel, the Weierstrass functions have no constant term, and $\wp(z+\omega_3;\tau)\to e_3(\tau)$.
\end{proof}
Here $\eta$ denotes Dedekind's eta function \cite[(27.14.12)]{DLMF},
\begin{equation}\label{eq:eta-definition}
 \eta(\tau)=e^{\ii\pi\tau/12}\prod_{n=1}^{\infty}(1-e^{2\ii\pi n\tau}),
 \qquad \Delta(\tau)=(2\pi)^{12}\eta(\tau)^{24},
\end{equation}
$\Delta$ being the discriminant of the lattice $\Lambda_\tau$: with $\wp'^2=4\wp^3-g_2\wp-g_3$, one has $\Delta=g_2^3-27g_3^2=16\prod_{i<j}(e_i-e_j)^2$, in agreement with \eqref{eq:root-theta} and \eqref{eq:Jacobi-derivative-eta}. The discriminant is a modular form of weight $12$, but the quotient $\Delta(\tau)/\Delta(\tau/2)$ has weight zero and is invariant under the congruence subgroup that preserves the pair $(\tau,\tau/2)$; the boundary terms in $\mu^2$ below are therefore attached to the isogeny itself, and not to a choice of lattice basis.
\begin{remark}[The isogeny in the other coordinates]\label{rem:isogeny}
The same isogeny acts on the independent variable. With $s\ce t(\tau/2)$ the rational variable attached to the half modulus,
\begin{equation}\label{eq:rational-time-isogeny}
\begin{gathered}
 s=\left(2t-1+2\sqrt{t(t-1)}\right)^2=\coth^2\frac L2,\\
 t=\frac12+\frac14\left(\sqrt s+\frac1{\sqrt s}\right),
 \qquad
 t(t-1)=\frac{(s-1)^2}{16s}.
\end{gathered}
\end{equation}
In terms of lengths, $s=t(\log\cosh\tfrac L2)$, which is the time change of Theorem~B. The scalar term of \eqref{eq:observable-transform} has the primitives
\begin{equation}\label{eq:discriminant}
 \frac{e_3(\tau)}{2\ii\pi}\,\dd\tau
 =\frac16\,\dd\log\frac{t(t-1)}{16}
 =\frac16\,\dd\log\frac{(s-1)^2}{256s}
 =\frac16\,\dd\log\frac{\Delta(\tau)}{\Delta(\tau/2)}.
\end{equation}
The first form is used for the rational comparison, the second for the compression factor of Theorem~B, and the third for the modular boundary terms below. Indeed, $e_1+e_2+e_3=0$ gives $e_3=\tfrac13(1-2t)(e_1-e_2)$, and the first equality follows from \eqref{eq:Jacobians}. The last one follows from $\vartheta_4(0;\tau)=\eta(\tau/2)^2/\eta(\tau)$ and $2\eta(\tau)^3=\vartheta_2(0;\tau)\vartheta_3(0;\tau)\vartheta_4(0;\tau)$, which give $\Delta(\tau)/\Delta(\tau/2)=t(t-1)/16$. Here $s,t,\tau,\tau/2$ are alternative parametrizations of the independent variable, independent of $\mu,\nu$. The rational quadratic transformation of \cite[Appendix~C, (C22)--(C24)]{DC} realizes the same isogeny and doubles the canonical one-form.
\end{remark}

The rational coordinate depends on the modulus even at fixed elliptic position. Its partial derivatives satisfy the identity of Takasaki \cite{Takasaki}, reproved by Zabrodin and Zotov \cite[Proposition~2, (B38)]{ZZ}, which in our uniformization reads
\begin{equation}\label{eq:ZZ-partial}
 2\ii\pi\,\frac{\partial q(z,\tau)}{\partial\tau}=\frac{\partial q(z,\tau)}{\partial z}\,\frac{\partial\log\vartheta_3(z;\tau)}{\partial z}.
\end{equation}
Along the trajectory, the chain rule and the first Hamilton equation then give
\begin{equation}\label{eq:ZZ}
 \frac{\dd q}{\dd\tau}
 =\partial_zq\left(\dot z+(2\ii\pi)^{-1}\partial_z\log\vartheta_3\right),\qquad
 p\,\partial_zq=2\ii\pi\dot z+\partial_z\log\vartheta_3.
\end{equation}
For the second identity, we insert $p=t(t-1)q'/\bigl(2q(q-1)(q-t)\bigr)$, the first identity, the Jacobian \eqref{eq:Jacobians}, and $(\partial_zq)^2=-4(e_1-e_2)\,q(q-1)(q-t)$, which follows from \eqref{eq:coordinates} and the Weierstrass cubic. Thus the elliptic momentum $2\ii\pi\dot z$ is the rational momentum shifted by $\partial_z\log\vartheta_3$: this is a canonical transformation with generating function $\log\vartheta_3(z;\tau)$, parallel to the rational shift \eqref{eq:H}. The shifted momentum is the vertical coordinate of Manin's construction \cite[Section~2.8.1]{Manin}, and its identification with Okamoto's momentum is \cite[(2.21), (3.1)]{Manin}.

The next lemma completes the kinetic square: the explicit modular dependence of the uniformization becomes a Weierstrass potential plus a total derivative. This is the step that transports the rational action, with its normalization, to the elliptic action.
\begin{lemma}[Heat equation and completion of the kinetic square]\label{lem:heat-square}
Reading half-period and theta-function indices modulo four, with $\vartheta_0\equiv\vartheta_4$,
\begin{equation}\label{eq:all-theta-potentials}
\begin{aligned}
 \frac12\wp(z+\omega_{j-1};\tau)
 &=-\frac12\partial_z^2\log\vartheta_j(z;\tau)
   +2\ii\pi\partial_\tau\log\eta(\tau)\\
 &=\frac12(\partial_z\log\vartheta_j)^2
   -2\ii\pi\partial_\tau\log\frac{\vartheta_j(z;\tau)}{\eta(\tau)},\qquad j=0,1,2,3,
\end{aligned}
\end{equation}
the partial derivatives in $\tau$ being taken at fixed $z$. Along any differentiable trajectory, the identity for $j=3$ gives
\begin{equation}\label{eq:heat-square}
 \frac12\left(\dot z+\frac{\partial_z\log\vartheta_3(z;\tau)}{2\ii\pi}\right)^2\dd\tau
 =\left(\frac12\dot z^2+\frac{\wp(z+\omega_2;\tau)}{2(2\ii\pi)^2}\right)\dd\tau
 +\frac1{2\ii\pi}\,\dd\log\frac{\vartheta_3(z;\tau)}{\eta(\tau)},
\end{equation}
where $\dd$ is the total differential in $\tau$ along the trajectory $z=z(\tau)$.
\end{lemma}
\begin{proof}
The first equality in \eqref{eq:all-theta-potentials} is the Laurent normalization of $\wp$, with $\vartheta_1'(0;\tau)=2\pi\eta(\tau)^3$ \cite[Appendix~B, (B12), (B30)]{ZZ}; the second follows from the heat equation $\partial_{2\ii\pi\tau}\vartheta_j=\frac12\partial_z^2\vartheta_j$. For \eqref{eq:heat-square}, we expand the square and use the total derivative
\begin{equation}\label{eq:convective}
 2\ii\pi\frac{\dd}{\dd\tau}\log\vartheta_3(z(\tau);\tau)
 =2\ii\pi\dot z\,\partial_z\log\vartheta_3
 +\tfrac12\bigl(\partial_z^2\log\vartheta_3+(\partial_z\log\vartheta_3)^2\bigr).
\end{equation}
\end{proof}
The coefficient $\tfrac12$ plays two roles at once. It is the diffusion coefficient of the heat equation in the time $2\ii\pi\tau$, and it is the coupling $d^2/2=\tfrac12$ of the force attached to $\omega_2$ in \eqref{eq:elliptic-equation}. This coincidence is what allows the Cole--Hopf completion of the square in \eqref{eq:heat-square}, in which $\partial_z\log\vartheta_3$ solves Burgers' equation.

We keep finite integration limits $\tau_0=\tau(L_0)$ and $\tau_L=\tau(L)$, with $\tau$ reserved for integration. The identities below express the rational action and the logarithm of the determinant in elliptic coordinates, including their exact boundary terms. We will combine the integral and boundary contributions before taking $L_0\to0$.
The action and the determinant are
\begin{align}
 S={}&\int_{\tau_0}^{\tau_L}\left\{\tfrac12\dot z^2+
 \frac{\wp(z+\omega_2;\tau)+\mu^2\wp(z;\tfrac\tau2)}{2(2\ii\pi)^2}\right\}2\ii\pi\,\dd\tau\nonumber\\
 &+\left[\log\frac{\vartheta_3(z;\tau)}{\eta(\tau)}
 +\frac{\mu^2}{6}\log\frac{\Delta(\tau)}{\Delta(\tau/2)}\right]_{\tau_0}^{\tau_L},\label{eq:elliptic-action}\\
 \log\frac{D(L)}{D(L_0)}={}&\int_{\tau_0}^{\tau_L}\left\{\tfrac12\dot z^2+
 \frac{\wp(z+\omega_2;\tau)-\mu^2\wp(z;\tfrac\tau2)}{2(2\ii\pi)^2}\right\}2\ii\pi\,\dd\tau\nonumber\\
 &+\left[\log\frac{\vartheta_3(z;\tau)}{\eta(\tau)}
 -\frac{\mu^2}{6}\log\frac{\Delta(\tau)}{\Delta(\tau/2)}\right]_{\tau_0}^{\tau_L}.\label{eq:elliptic-logD}
\end{align}
The total derivatives in \eqref{eq:elliptic-action} do not change the Euler--Lagrange equation, which is \eqref{eq:elliptic-equation}. They are nonetheless indispensable. The passage from $(q,p;t)$ to $(z,2\ii\pi\dot z;\tau)$ is a time-dependent canonical transformation, and its generating function
\[
 F(z,\tau)=\log\frac{\vartheta_3(z;\tau)}{\eta(\tau)}
 +\frac{\mu^2}{6}\log\frac{\Delta(\tau)}{\Delta(\tau/2)}
\]
is fixed by \eqref{eq:ZZ}, \eqref{eq:heat-square} and \eqref{eq:landen}, normalization included. The action is not invariant under this transformation: it changes by the boundary values of $F$. Since $S$ and $\log D$ differ only by $\mu^2 I_{\mu,\nu}(L_0,L)$ in \eqref{eq:action-logD}, the evaluation of $I_{\mu,\nu}$ requires the gauge $F$ exactly, and not merely up to a total derivative.

Since the integration limits $\tau_0,\tau_L$ are independent of $\mu,\nu$, we differentiate under the integral sign. Integrating the kinetic variation by parts and using \eqref{eq:elliptic-equation} gives, for either parameter $\lambda\in\{\mu,\nu\}$,
\begin{equation}\label{eq:kinetic-variation-calculation}
 \partial_\lambda\!\left\{\frac12\dot z^2+
 \frac{\wp(z+\omega_2;\tau)}{2(2\ii\pi)^2}\right\}
 =\frac{\dd}{\dd\tau}(\dot z\,\partial_\lambda z)
 -\frac{\mu^2}{2(2\ii\pi)^2}\,\partial_\lambda\wp(z;\tau/2),
\end{equation}
The braced expression on the left contains no explicit parameter, so that $\partial_\lambda$ acts on it only through $z$, for $\lambda=\mu$ as well as for $\lambda=\nu$; the explicit factor $\mu^2$ enters only through the equation of motion. The last term is the bracket $[-\ddot z+\wp'(z+\omega_2;\tau)/(2(2\ii\pi)^2)]\,\partial_\lambda z$ evaluated by the equation of motion.
The last contribution adds to the parameter variation of the negative potential in \eqref{eq:elliptic-logD}. Their sum has coefficient $-\mu^2$ in front of $\partial_\lambda\wp$. Differentiating the explicit factor $\mu^2$ gives the additional term in the $\mu$ variation. Thus
\begin{align}
 \partial_\mu\log\frac{D(L)}{D(L_0)}={}&
 \left[(2\ii\pi\dot z+\partial_z\log\vartheta_3)\partial_\mu z
 -\frac\mu3\log\frac{\Delta(\tau)}{\Delta(\tau/2)}\right]_{\tau_0}^{\tau_L}\nonumber\\
 &-\int_{\tau_0}^{\tau_L}\left(\mu\wp(z;\tfrac\tau2)
 +\mu^2\partial_\mu\wp(z;\tfrac\tau2)\right)\frac{\dd\tau}{2\ii\pi},\label{eq:elliptic-mu}\\
 \partial_\nu\log\frac{D(L)}{D(L_0)}={}&
 \left[(2\ii\pi\dot z+\partial_z\log\vartheta_3)\partial_\nu z\right]_{\tau_0}^{\tau_L}
 -\mu^2\int_{\tau_0}^{\tau_L}\partial_\nu\wp(z;\tfrac\tau2)\frac{\dd\tau}{2\ii\pi}.\label{eq:elliptic-nu}
\end{align}
The parameter derivatives under the integral include the dependence of $z(\tau;\mu,\nu)$, with $\tau$ held fixed.

\subsection{Reconstruction and normalization as \texorpdfstring{$L\to0$}{L tends to zero}}\label{sec:short-end}

We reconstruct the position and momentum from the determinant as $L\to0$, first in rational and then in elliptic coordinates. These expansions supply the initial values of the action, of its boundary fluxes, and of the elliptic branch.
The first Fredholm trace gives
\begin{equation}\label{eq:short-Fourier}
 \left.\partial_L\log D_{\mu,\nu}(L)\right|_{L=0}
 =-\xi\int_{\mathbb R}\widehat K_\mu(k)\frac{\dd k}{2\pi}
 =-\varrho_{\mu,\nu},
\end{equation}
where
\begin{equation}\label{eq:varrho}
 \varrho_{\mu,\nu}\ce\xi K_\mu(0)=\frac{\mu[\cos(\pi\mu)-\cos(\pi\nu)]}{\pi\sin(\pi\mu)}
\end{equation}
is the density of the thinned determinantal process, and depends on $\nu$ through $\xi$ by \eqref{eq:thinning-symbol}.

Since $0<\xi<1$ for $\mu<\nu$, the operator $K=\xi K_\mu\!\upharpoonright_L$ has norm less than one (see the proof of Lemma~\ref{lem:signs-hqz}), and
\begin{equation}\label{eq:trace-log-unexpanded}
 \log\det(\Id-K)=-\sum_{n\geq1}\frac{\Tr(K^n)}n
 =-\Tr K-\frac12\Tr(K^2)-\frac13\Tr(K^3)-\cdots.
\end{equation}
Evenness and smoothness of $K_\mu$ give
\begin{equation}\label{eq:short-traces}
\begin{aligned}
 \Tr K&=\varrho_{\mu,\nu}L,\\
 \Tr(K^2)&=\varrho_{\mu,\nu}^2L^2+O(L^4),\\
 \Tr(K^3)&=\varrho_{\mu,\nu}^3L^3+O(L^5).
\end{aligned}
\end{equation}
Hence
\begin{equation}\label{eq:trace-log}
\begin{split}
 \log D={}&-\varrho_{\mu,\nu}L-\tfrac12\varrho_{\mu,\nu}^2L^2
 -\tfrac13\varrho_{\mu,\nu}^3L^3+O(L^4),.
\end{split}
\end{equation}

The reconstruction \eqref{eq:short-reconstruction} then recovers the position and momentum. By \eqref{eq:trace-log}, $h=\tfrac12\varrho_{\mu,\nu}+\tfrac12\varrho_{\mu,\nu}^2L+O(L^2)$ and $t(t-1)h'=-\tfrac14\varrho_{\mu,\nu}^2-\tfrac12\varrho_{\mu,\nu}^3L+O(L^2)$, while $t=1/(2L)+O(1)$; hence
\begin{equation}\label{eq:short-flux}
 q=\frac{1+O(L)}{2\varrho_{\mu,\nu}L^2},\qquad
 p=2\varrho_{\mu,\nu}^2L^3(1+O(L)).
\end{equation}
In particular, the two boundary terms vanish as $L\to0$:
\begin{equation}\label{eq:short-parameter-fluxes}
 p\partial_\mu q=-L\partial_\mu\varrho_{\mu,\nu}+O(L^2),\qquad
 p\partial_\nu q=-L\partial_\nu\varrho_{\mu,\nu}+O(L^2),
\end{equation}
with $\partial_\nu\varrho_{\mu,\nu}=\mu\sin(\pi\nu)/\sin(\pi\mu)$ by \eqref{eq:varrho}.
The truncated integral \eqref{eq:I-truncated}, taken from $L_0=0$, satisfies
\begin{equation}\label{eq:short-volume}
 I_{\mu,\nu}(0,L)=L-\tfrac23\,\varrho_{\mu,\nu}L^3+O(L^4),
\end{equation}
so that its potential part $2I_{\mu,\nu}(0,L)-2L$ vanishes as $L\to0$.
The corresponding elliptic position satisfies
\begin{equation}\label{eq:short-z}
 L=8e^{-\ii\pi/\tau}(1+o(1)),\qquad
 z-\tfrac12=\frac\tau\pi\sqrt{\varrho_{\mu,\nu}L}\,(1+o(1)),\quad\tau\to\ii0^+.
\end{equation}
The first relation does not depend on the solution: it follows from \eqref{eq:intro-modulus-chain} by modular inversion of the Thetanullwerte. Here $\tfrac12$ is the half-period $\omega_1=\tfrac12$. For $0<\mu<\nu<1$, the positive square root fixes the branch: $\Re z=\tfrac12$ and $\Im(z-\tfrac12)>0$, which is the initial condition of Lemma~\ref{lem:signs-hqz}. The trajectory thus starts at the half-period $\omega_1$, the pole of $q$, and runs along the segment $(\omega_1,\omega_2)$; as $\nu\to1$ and $L\to\infty$ it approaches the other end $\omega_2$. Signed analytic continuation is handled separately for the two factors in Section~\ref{sec:B}.
\begin{proof}[Proof of \eqref{eq:short-z}]
This is the first place where the modular properties of the solution play a role. As $\tau\to\ii0^+$, equivalently $L\to0$, modular inversion of $t=\vartheta_3^4/\vartheta_4^4$ and of $e_1-e_2=\pi^2\vartheta_4^4$ gives
\begin{equation}\label{eq:short-modular-reconstruction}
 t\sim\frac1{16}e^{\ii\pi/\tau},\qquad
 e_1-e_2\sim-\frac{16\pi^2}{\tau^2}e^{-\ii\pi/\tau},
\end{equation}
and $L\sim8e^{-\ii\pi/\tau}$ by \eqref{eq:short-z}.
The half-period addition formula rewrites \eqref{eq:coordinates} as
\begin{equation}\label{eq:short-pole-chart}
 q=\frac{e_1-\wp(z-\tfrac12;\tau)}{e_1-e_2}.
\end{equation}
Its pole expansion and \eqref{eq:short-flux} then yield
\begin{equation}\label{eq:short-z-reconstruction}
 q\sim\frac{\tau^2}{2\pi^2L(z-\tfrac12)^2}
 \sim\frac1{2\varrho_{\mu,\nu}L^2},\qquad
 (z-\tfrac12)^2\sim\frac{\tau^2}{\pi^2}\,\varrho_{\mu,\nu}L.
\end{equation}
The continuous branch with $\operatorname{Im}(z-1/2)>0$ gives \eqref{eq:short-z}; in particular $(z-1/2)/\tau\to0$, consistently with the pole expansion. This reconstructs the branch directly from the Fredholm expansion as $L\to0$.
\end{proof}

We now evaluate the boundary term in \eqref{eq:elliptic-logD} on this reconstructed solution, and show that modular inversion of the theta functions \cite[(20.7.30)--(20.7.33)]{DLMF} and of Dedekind's eta function gives
\begin{equation}\label{eq:short-modular}
 \begin{split}
 \log\frac{\vartheta_3(z;\tau)}{\eta(\tau)}
 -\frac{\mu^2}{6}\log\frac{\Delta(\tau)}{\Delta(\tau/2)}
 =-\frac{\ii\pi(1+2\mu^2)}{6\tau}
 +(1+2\mu^2)\log2-\tfrac12\varrho_{\mu,\nu}L+o(L).
 \end{split}
\end{equation}
Indeed, one has
\begin{equation}\label{eq:modular-short}
\begin{aligned}
 \frac{\vartheta_3(z;\tau)}{\eta(\tau)}
 &\sim2e^{-\ii\pi/(6\tau)-\ii\pi(z-\tfrac12)^2/\tau}\cos\bigl(\pi(z-\tfrac12)/\tau\bigr),\\
 \log\frac{\Delta(\tau)}{\Delta(\tau/2)}
 &=\frac{2\ii\pi}{\tau}-12\log2+o(1).
\end{aligned}
\end{equation}
By \eqref{eq:short-z}, $\pi(z-\tfrac12)/\tau=\sqrt{\varrho_{\mu,\nu}L}\,(1+o(1))$ is real, so that the logarithm of the cosine is $-\tfrac12\varrho_{\mu,\nu}L+o(L)$, whereas $\ii\pi(z-\tfrac12)^2/\tau=O(\tau L)=o(L)$. In particular, the finite constant depends on $\mu$ and must be retained when the parameters are varied.

To pass from the finite-interval identity to the normalization at $L=0$, we must first combine its divergent terms. The boundary evaluated at $\tau_0$ is subtracted in \eqref{eq:elliptic-logD}; by \eqref{eq:short-modular} its contribution is
\begin{equation}\label{eq:lower-boundary-subtracted}
 \frac{\ii\pi(1+2\mu^2)}{6\tau_0}-(1+2\mu^2)\log2+o(1).
\end{equation}
Its $1/\tau_0$ term cannot be sent to its limit separately from the integral. The exact identity
\begin{equation}\label{eq:lower-singular-integral}
 \frac{\ii\pi(1+2\mu^2)}{6\tau_0}
 =\int_{\tau_0}^{\tau_L}\frac{1+2\mu^2}{12\tau^2}\,2\ii\pi\,\dd\tau
 +\frac{\ii\pi(1+2\mu^2)}{6\tau_L}
\end{equation}
puts the compensating term inside the integral, with an explicit correction at $\tau_L$. This counterterm is not arbitrary: its coefficient is the modular weight of $\vartheta_3/\eta$ and of $\Delta(\tau)/\Delta(\tau/2)$ in \eqref{eq:modular-short}. The finite contribution $-(1+2\mu^2)\log2$ from \eqref{eq:lower-boundary-subtracted} remains unchanged.
The resulting expression has a convergent integral as $\tau_0\to0$, so that $D(L_0)\to1$ gives
\begin{align}
 \log D(L)={}&\int_0^{\tau_L}\left\{\tfrac12\dot z^2+
 \frac{\wp(z+\omega_2)-\mu^2\wp(z;\tfrac\tau2)}{2(2\ii\pi)^2}
 +\frac{1+2\mu^2}{12\tau^2}\right\}2\ii\pi\,\dd\tau\nonumber\\
 &+\log\frac{\vartheta_3(z;\tau_L)}{\eta(\tau_L)}
 -\frac{\mu^2}{6}\log\frac{\Delta(\tau_L)}{\Delta(\tau_L/2)}
 +\frac{\ii\pi(1+2\mu^2)}{6\tau_L}-(1+2\mu^2)\log2.\label{eq:normalized-logD}
\end{align}
To check convergence explicitly, the expansions \eqref{eq:short-z} and \eqref{eq:modular-short}, differentiated at fixed parameters, show that the corrected density inside braces in \eqref{eq:normalized-logD} is
\begin{equation}\label{eq:corrected-density-bound}
 O\!\left(|\tau|^{-4}e^{-\pi/(2|\tau|)}\right),\qquad \tau\to\ii0^+,
\end{equation}
since $\sqrt{L(\tau)}\propto e^{-\pi/(2|\tau|)}$ on $\ii\mathbb R_+$; it is therefore integrable. These short-length estimates are locally uniform in the parameters, which is what allows parameter differentiation under the integral and in the boundary fluxes in Section~\ref{sec:connection}. Equation \eqref{eq:short-modular} also shows that the terms outside the integral in \eqref{eq:normalized-logD} tend together to zero. Thus the whole expression tends to $\log D(0)=0$. The subtraction has only rewritten the finite-limit identity; it has neither changed the determinant nor introduced a free normalization constant.

\subsection{Borodin--Okounkov asymptotics and elliptic connection data}\label{sec:BO}
We now reconstruct the canonical variables as $L\to\infty$ from the known determinant asymptotics. We first recall the data from \cite[Appendix D]{DC}, then derive the rational and elliptic connection coefficients (Propositions~\ref{prop:BO-connection} and~\ref{prop:upper-flux}), on the basis of the differentiated remainder estimate of Lemma~\ref{lem:differentiated-BO}.
At the other end, the Kac--Akhiezer formula gives the linear growth,
\begin{equation}\label{eq:long-Fourier}
 \lim_{L\to\infty}\frac{\log D_{\mu,\nu}(L)}L
 =\int_{\mathbb R}\log\sigma_{\mu,\nu}(k)\frac{\dd k}{2\pi}
 =\frac{\mu^2-\nu^2}{2}.
\end{equation}
For $0\le\mu<\nu<1$, with $A_{\mu,\nu}=\tfrac12(\mu^2-\nu^2)$, the Borodin--Okounkov expansion is the following; keeping the logarithm unexpanded gives a remainder $O(e^{-2L})$ for all $\nu$, including $\nu>\tfrac12$ \cite[(D31), (D46)]{DC}:
\begin{equation}\label{eq:BO}
 \log D_{\mu,\nu}(L)=A_{\mu,\nu}L+B_{\mu,\nu}
 +\log(1-C_{\mu,\nu}e^{-2(1-\nu)L})+O(e^{-2L}),
\end{equation}
where
\begin{equation}\label{eq:Barnes}
 e^{B_{\mu,\nu}}=
 \frac{G^2(1+\frac{\nu+\mu}2)G^2(1-\frac{\nu+\mu}2)
       G^2(1+\frac{\nu-\mu}2)G^2(1-\frac{\nu-\mu}2)}
      {G(1+\mu)G(1-\mu)G(1+\nu)G(1-\nu)}
\end{equation}
and
\begin{equation}\label{eq:BO-C-explicit}
 C_{\mu,\nu}=\frac{(\nu^2-\mu^2)^2}{16\nu^2(1-\nu)^2}
 \frac{\Gamma^2(\nu)}{\Gamma^2(-\nu)}
 \frac{\Gamma^2(-\frac{\nu+\mu}2)}{\Gamma^2(\frac{\nu+\mu}2)}
 \frac{\Gamma^2(-\frac{\nu-\mu}2)}{\Gamma^2(\frac{\nu-\mu}2)}.
\end{equation}
\begin{proposition}[Rational and elliptic connection data]\label{prop:BO-connection}
The rational and elliptic connection constants satisfy
\begin{equation}\label{eq:CqBO}
 q(t)-1\sim c_{\mu,\nu}(t-1)^\nu,\qquad t\downarrow1,
\end{equation}
with the explicit expression
\begin{equation}\label{eq:CqGamma}
 c_{\mu,\nu}=-\frac{A_{\mu,\nu}}{2(1-\nu)^2C_{\mu,\nu}}=\frac{4\nu^2}{\nu^2-\mu^2}
 \frac{\Gamma^2(-\nu)}{\Gamma^2(\nu)}
 \frac{\Gamma^2(\frac{\nu+\mu}2)}{\Gamma^2(-\frac{\nu+\mu}2)}
 \frac{\Gamma^2(\frac{\nu-\mu}2)}{\Gamma^2(-\frac{\nu-\mu}2)}.
\end{equation}
In the fixed elliptic representative,
\begin{equation}\label{eq:cusp}
\begin{gathered}
 z(\tau;\mu,\nu)=\tfrac{1+\nu\tau}{2}+b_{\mu,\nu}+o(1),\qquad \tau\to+\ii\infty,\\
 e^{2\ii\pi b_{\mu,\nu}}=2^{4\nu-2}c_{\mu,\nu},\qquad
 \ii\pi\tau(L)=-2L-\log16+o(1),\quad t(L)=1+e^{-2L}+O(e^{-4L}).
\end{gathered}
\end{equation}
The expansions hold locally in the range $0\le\mu<\nu<1$. Their differentiated versions are understood locally uniformly on compact subsets, with the polynomial factors in $L$ produced by parameter differentiation; no estimate uniform up to $\nu=1$ is asserted.
\end{proposition}
The proof is given after Lemma~\ref{lem:differentiated-BO}, because the cusp expansion of $z$ requires the differentiated remainder estimates of that lemma.

\subsubsection{The analytic correction from the Bonnet equation}
The sigma-form \eqref{eq:h-sigma-check} provides an independent differential-equation check of the Borodin--Okounkov asymptotics. Let
\[
 \calH(L)\ce\partial_L\log\mathcal D_\mu(L;\xi)=-2h(t(L)),
\]
viewed as a function of the length. By \eqref{eq:h-sigma-check} and \eqref{eq:Jacobians}, it satisfies for $L>0$, as follows from the substitutions $h=-\calH/2$ and $\dd t/\dd L=-2t(t-1)$, the second-order, second-degree equation
\begin{equation}\label{eq:Bonnet-L}
 \left(\frac{\calH''}{2\calH'}+\coth L\right)^2 +\frac{1}{\sinh^2L}\frac{\calH^2}{ \calH'}
 +\calH'+2 \calH \coth L =\mu^2.
\end{equation}
with the initial conditions $\calH(0^+)=-\varrho_{\mu,\nu}$ and $\calH'(0^+)=-\varrho_{\mu,\nu}^2$, by \eqref{eq:trace-log}. For $\mu=\tfrac12$, this is \cite[(1.9)]{DC}; for general $\mu$, it is \cite[(D1)]{DC}, our $\mu^2$ being the $\theta^2$ there.
The constant limit is $A_{\mu,\nu}$. Borodin--Okounkov fixes the first decaying amplitude; substitution of \eqref{eq:BO-intro} in \eqref{eq:Bonnet-L} determines the following coefficients, and no $Le^{-2L}$ term is needed. Keeping the leading logarithm unexpanded gives
\begin{equation}\label{eq:BO-derivative-resummed}
 \partial_L\log D=A_{\mu,\nu}
 +\frac{2(1-\nu)C_{\mu,\nu}e^{-2(1-\nu)L}}{1-C_{\mu,\nu}e^{-2(1-\nu)L}}
 -\frac{A_{\mu,\nu}^2}{\nu^2}e^{-2L}+o(e^{-2L}).
\end{equation}
The corresponding determinant and logarithm are
\begin{align}
 e^{-A_{\mu,\nu}L-B_{\mu,\nu}}D_{\mu,\nu}(L)
 &=1-C_{\mu,\nu}e^{-2(1-\nu)L}
 +\frac{A_{\mu,\nu}^2}{2\nu^2}e^{-2L}+o(e^{-2L}),\label{eq:BO-residual}\\
 \log D_{\mu,\nu}(L)
 &=A_{\mu,\nu}L+B_{\mu,\nu}+\log(1-C_{\mu,\nu}e^{-2(1-\nu)L})+\tfrac{A_{\mu,\nu}^2}{2\nu^2}e^{-2L}+o(e^{-2L}).\label{eq:BO-log-resummed}
\end{align}
In particular, the quadratic term in the expansion of the logarithm $e^{-4(1-\nu)L}$ precedes $e^{-2L}$ when $\nu>1/2$. This is why the single correction $-Ce^{-2(1-\nu)L}$ cannot have an $O(e^{-2L})$ remainder throughout $0<\mu<\nu<1$, as in \cite[(D31), (D46)]{DC}. At $\nu=1/2$ the two contributions have the same order and add:
\begin{equation}\label{eq:BO-half-threshold}
 \partial_L\log D=A_{\mu,1/2}+C_{\mu,1/2}e^{-L}
 +(C_{\mu,1/2}^2-4A_{\mu,1/2}^2)e^{-2L}+o(e^{-2L}).
\end{equation}
These are changes of asymptotic ordering, not singularities of the finite-length determinant. The ODE checks the coefficients; the convergent Borodin--Okounkov representation supplies the differentiated remainder.
The continuous Borodin--Okounkov representation used to justify these estimates is taken from \cite[Appendix~D]{DC}:
\begin{equation}\label{eq:BO-Hankel-determinant}
 D_{\mu,\nu}(L)=e^{A_{\mu,\nu}L+B_{\mu,\nu}}\det(\Id-F_L),
 \qquad F_L:=F\!\upharpoonright_{(L,\infty)},
\end{equation}
where the operator $F_L$ acts on $\mathrm L^2((L,\infty),\mathrm dx)$ and is the square of a  Hankel operator on $\mathbb{R}_+$. In translated coordinates, its kernel is 
\begin{equation}\label{eq:BO-F-kernel}
 F_L(x,y)=\int_0^\infty f_{\mu,\nu}(L+x+r)f_{\mu,\nu}(L+y+r)\,\dd r, \quad x,y>0.
\end{equation}
The function $f_\mn$ is determined by the ratio of the Wiener-Hopf factors
 for  the symbol $\sigma_\mn$ through the following  Fourier integral (taken in the oscillatory sense on a vertical contour running upward):
\begin{equation}\label{eq:BO-Mellin-Barnes}
f_{\mu,\nu}(x) \ce 2\int_{-\ii\infty}^{+\ii\infty}\frac{\dd w}{2\ii\pi}\,e^{-2xw}
 \lp \frac{\Gamma(w+\frac{1+\mu}2)\Gamma(w+\frac{1-\mu}2)}
              {\Gamma(w+\frac{1+\nu}2)\Gamma(w+\frac{1-\nu}2)}\frac{\Gamma(-w+\frac{1+\nu}2)\Gamma(-w+\frac{1-\nu}2)}
              {\Gamma(-w+\frac{1+\mu}2)\Gamma(-w+\frac{1-\mu}2)}-1\rp.
\end{equation}
Similar Mellin--Barnes integrals appear in \cite[(2.25)--(2.26)]{BC}. Closing the contour to the right, clockwise, gives minus twice the sum of the residues.
The two pole families, located at $w=n +\tfrac{1 \pm \nu}{2}$, $n \in \mathbb N$, provide an expression for   $f_\mn$ as the sum of two  generalized hypergeometric series
${}_4F_3$ with argument $e^{-2x}<1$:
\begin{equation}\label{eq:BO-two-tail-branches}
\begin{aligned}
 f_{\mu,\nu}(x)
 &=a_+e^{-(1-\nu)x}\,
 {}_4F_3\!\left(
 \begin{matrix}
  1-\frac{\nu+\mu}{2},\,1-\frac{\nu+\mu}{2},\,
  1-\frac{\nu-\mu}{2},\,1-\frac{\nu-\mu}{2}\\
  1-\nu,\,1-\nu,\,1
 \end{matrix}
 \,;\,e^{-2x}\right)\\
 &\mathrel{+}a_-e^{-(1+\nu)x}\, {}_4F_3 \!\lp \text{same parameters with $\nu$ replaced by $-\nu$}; e^{-2x}\rp.
\end{aligned}
\end{equation}
The coefficient $a_+$ is determined by the  residue at the first pole $w=\tfrac{1-\nu}{2}$ encountered on the positive real axis,  
\begin{equation}\label{eq:BO-tail-coefficients}
 a_+=\frac{A_{\mu,\nu}}{\nu}
 \frac{\Gamma(\nu)}{\Gamma(-\nu)}
 \frac{\Gamma(-\frac{\nu+\mu}{2})}{\Gamma(\frac{\nu+\mu}{2})}
 \frac{\Gamma(-\frac{\nu-\mu}{2})}{\Gamma(\frac{\nu-\mu}{2})},
\end{equation}
while the expression for the coefficient $a_-$ can be obtained by replacing $\nu$ with $-\nu$.
The Gamma-function expressions for the two amplitudes give
\begin{equation}\label{eq:BO-tail-product}
 \frac{a_+^2}{4(1-\nu)^2}=C_{\mu,\nu},
 \qquad
 \frac{a_-^2}{4(1+\nu)^2}=C_{\mu,-\nu},
 \qquad
 a_+a_-=-\frac{A_{\mu,\nu}^2}{\nu^2}.
\end{equation}
Here $C_{\mu,-\nu}$ denotes the Gamma-function formula for
$C_{\mu,\nu}$ evaluated at $-\nu$. In particular,
\begin{equation}
 C_{\mu,\nu}C_{\mu,-\nu}
 =\left(\frac{A_{\mu,\nu}^2}{4\nu^2(1-\nu^2)}\right)^2.
\end{equation}
Each \({}_4F_3\) extends holomorphically in both parameters \((\mu,\nu)\) to a complex neighbourhood of \(0<\mu<\nu<1\) (and even down to $\mu=0$). As \(x\to+\infty\), each series is \(1+O(e^{-2x})\), uniformly for \((\mu,\nu)\) in a sufficiently small complex neighbourhood of any real point with \(0\le\mu<\nu<1\).
The same exponential bound holds after any finite number of $\nu$-differentiation.

Since by \eqref{eq:BO-F-kernel} one has
\be
\operatorname{Tr}F_L = \int_0^\infty \! \dd x \int_0^\infty  \!   \dd y \, f^2_\mn(x+y+L),
\ee
to compute the  first two contributions to this trace as $L \gg 1$, it suffices to retain the constant term coming from each \({}_4F_3\):
\begin{equation}
 f_{\mu,\nu}(x)
 =a_+e^{-(1-\nu)x}+a_-e^{-(1+\nu)x}
  +O(e^{-(3-\nu)x}), \quad x \gg 1.
\end{equation}
This gives
\begin{equation}
 \Tr F_L
 =C_{\mu,\nu}e^{-2(1-\nu)L}
  -\frac{A^2_\mn}{2 \nu^2}e^{-2L}
  +e^{-2L} \, O\!\lp e^{-2 \min(\nu,1-\nu) L}\rp.
\end{equation}
The first term comes from the square of the leading exponential,
and the second from its product with the other branch.

Substituting \eqref{eq:BO-tail-product} gives the determinant expansion \eqref{eq:BO-residual}. The differentiated remainder estimate below then shows that the Fredholm solution realizes the expansion for \(\calH\) obtained formally from \eqref{eq:Bonnet-L}.

The same estimates apply after differentiation on the fixed
half-line obtained by translating by $L$. The derivative of
the leading rank-one term remains proportional to the same
rank-one operator, while parameter derivatives cost at most
one factor $1+L$ each. This gives the differentiated determinant
estimate stated below.

Following Simon \cite{Simon}, for a trace-class operator $A$ with singular values $s_j(A)$, we write
\begin{equation}\label{eq:operator-and-trace-norms}
 \opnorm{A}=\sup_j s_j(A),
 \qquad
 \|A\|_1=\sum_j s_j(A).
\end{equation}
\begin{lemma}[Differentiated Borodin--Okounkov remainder]\label{lem:differentiated-BO}
On every compact subset of $0\le\mu<\nu<1$, and for every fixed choice of
nonnegative integers $j,m,n$,
\begin{equation}\label{eq:BO-differentiated-bound}
 \partial_L^j\partial_\mu^m\partial_\nu^n
 \left(e^{-A_{\mu,\nu}L-B_{\mu,\nu}}D_{\mu,\nu}(L)
 -1+C_{\mu,\nu}e^{-2(1-\nu)L}\right)
 =O\bigl((1+L)^{m+n}e^{-2L}\bigr).
\end{equation}
For the elliptic lift fixed by Fredholm normalization,
\begin{equation}\label{eq:z-differentiated-bound}
 \partial_\tau^j\partial_\mu^m\partial_\nu^n
 \left(z(\tau;\mu,\nu)-\tfrac{1+\nu\tau}{2}-b_{\mu,\nu}\right)
 =O(e^{-\kappa L}),\qquad L\to\infty,
\end{equation}
where $\kappa>0$ may be chosen strictly below the minimum of
$2\nu$ and $2(1-\nu)$ on the compact.
\end{lemma}

\begin{proof}
We translate the Hankel factor to $(0,\infty)$, where its kernel is
$f_{\mu,\nu}(L+x+y)$. Its leading term
$a_+e^{-(1-\nu)(L+x+y)}$ has rank one and Hilbert--Schmidt norm
$O(e^{-(1-\nu)L})$. The remaining factor has Hilbert--Schmidt norm
$O(e^{-(1+\nu)L})$. Both estimates follow by integrating the square of
the kernel. A derivative in $\mu$ or $\nu$ either falls on a coefficient of the Mellin--Barnes expansion, which is analytic and bounded on the compact, or on an exponential $e^{-(1\pm\nu)(L+x+y)}$, which it multiplies by $L+x+y$; the remaining exponential decay in $x+y$ keeps the square integrals finite, uniformly on the compact. Hence the differentiated estimates acquire at most
$(1+L)^{m+n}$. We write $F_L^{(0)}$ for the square of the leading factor,
transported back to $(L,\infty)$. By the trace-norm bound for products
of Hilbert--Schmidt operators and the Leibniz rule,
\begin{equation}
 \bigl\|\partial_L^j\partial_\mu^m\partial_\nu^n
       (F_L-F_L^{(0)})\bigr\|_1
 =O\bigl((1+L)^{m+n}e^{-2L}\bigr),
\end{equation}
where the derivatives are taken after translation to the fixed space.
The rank-one determinant is
$\det(\Id-F_L^{(0)})=1-C_{\mu,\nu}e^{-2(1-\nu)L}$.
The Fredholm determinant is analytic in the trace-class operator.
Integrating its first differential along the segment from $F_L^{(0)}$
to $F_L$ and differentiating, every term retains a factor
$F_L-F_L^{(0)}$ or one of its derivatives. This proves
\eqref{eq:BO-differentiated-bound}.

The same argument gives the coefficient at order $e^{-2L}$. The first
differential of $\det(\Id-F)$ at $F=0$ is $-\Tr$, so
\begin{equation}
\begin{split}
 \det(\Id-F_L)-\det(\Id-F_L^{(0)})
 &=-\Tr(F_L-F_L^{(0)})\\
 &\quad+O\!\left(
  (\|F_L^{(0)}\|_1+\|F_L-F_L^{(0)}\|_1)\|F_L-F_L^{(0)}\|_1\right).
\end{split}
\end{equation}
The cross term of the two leading exponentials contributes
$(a_+a_-/2)e^{-2L}$ to $\Tr(F_L-F_L^{(0)})$. The square of the
second exponential and the cross term with the omitted tail are
$O(e^{-2(1+\nu)L})$ and $O(e^{-(4-2\nu)L})$, respectively.
These exponents and the extra factor in the determinant error give
a strictly faster decay than $e^{-2L}$ on the compact. This remains
true after any fixed number of derivatives, since their polynomial
factors are absorbed by the exponential gap. Equations
\eqref{eq:BO-residual} and \eqref{eq:BO-derivative-resummed} follow
by \eqref{eq:BO-tail-product} and logarithmic differentiation.

For the elliptic estimate, the first two length derivatives of
$\log D_{\mu,\nu}$ have leading terms $A_{\mu,\nu}$ and
$-4(1-\nu)^2 C_{\mu,\nu}e^{-2(1-\nu)L}$, respectively.
By \eqref{eq:BO-differentiated-bound} and \eqref{eq:short-reconstruction},
\begin{equation}
 \frac{q(t(L))-1}{c_{\mu,\nu}(t(L)-1)^\nu}
 =1+O\!\left(e^{-2\nu L}+e^{-2(1-\nu)L}\right).
\end{equation}
Here the first error comes from the determinant remainder divided by the
leading decaying term, and the second includes the contribution of $t-1$
to $q-1=(q-t)+(t-1)$.

The cusp expansion of \eqref{eq:coordinates} gives
\begin{equation}
 q-1=-4e^{2\ii\pi z}
 \left(1+O\!\left(e^{-2\nu L}+e^{-2(1-\nu)L}\right)\right)
\end{equation}
for $z-(1+\nu\tau)/2-b_{\mu,\nu}$ in a fixed small neighbourhood of
zero. Indeed, the first term in the cosecant expansion of $\wp(z;\tau)$
is $-4\pi^2e^{2\ii\pi z}$ after subtraction of its constant. The next
power of $e^{2\ii\pi z}$ and the $O(e^{\ii\pi\tau})$ correction to $e_3$
give the two relative errors displayed above. With \eqref{eq:cusp}, the
normalized equation for the displacement thus has limiting derivative
$2\ii\pi$ at zero. Analytic inversion gives the same estimate for the
displacement.

The determinant extends analytically to complex lengths:
after rescaling to $[0,1]$, the kernel $LK_\mu(L(x-y))$ is analytic in
$L$ as long as $|\Im(L(x-y))|<\pi$, since $\sinh(\mu x)/\sinh x$ has its
poles at $x\in\ii\pi\mathbb Z\setminus\{0\}$; since $|x-y|\le1$, this holds in the strip
$|\Im L|<\pi$, hence on complex neighbourhoods of real $L$ of fixed radius less than $\pi$.
On such a neighbourhood, since the derivative of the normalized equation at the origin tends to $2\ii\pi\ne0$, the analytic implicit-function theorem gives a unique zero in the fixed neighbourhood of the origin, analytic in $L$. Since this zero coincides with the Fredholm branch for real $L$, continuity and uniqueness show that the selected branch does not leave the neighbourhood during the inversion.

All these expansions hold on small complex neighbourhoods
of the parameter compact and on bounded complex neighbourhoods of
large real $L$, with $\nu$ replaced by $\Re\nu$ in the decay rates.
Cauchy estimates give \eqref{eq:z-differentiated-bound} for every
$\kappa$ specified in the statement, using the analytic change from $L$
to $\tau$. The residue coefficients and the symbol are analytic and even
in $\mu$, so the argument also applies on small complex neighbourhoods
of $\mu=0$ at fixed $0<\nu<1$.
\end{proof}

\begin{proof}[Proof of Proposition~\ref{prop:BO-connection}]
Gamma recurrence removes all shifts by $1$ in \eqref{eq:BO-C-explicit} and \eqref{eq:CqGamma}. By \eqref{eq:BO} and \eqref{eq:BO-differentiated-bound}, $h=-\tfrac12A_{\mu,\nu}-(1-\nu)C_{\mu,\nu}e^{-2(1-\nu)L}+\cdots$ and $t(t-1)h'=-(1-\nu)^2C_{\mu,\nu}e^{-2(1-\nu)L}+\cdots$, while $t-1=e^{-2L}+O(e^{-4L})$. The reconstruction \eqref{eq:short-reconstruction} then gives $q-t=c_{\mu,\nu}(t-1)^\nu(1+o(1))$, hence \eqref{eq:CqBO}. The cusp expansion in the proof of Lemma~\ref{lem:differentiated-BO} gives \eqref{eq:cusp}.
\end{proof}

\begin{proposition}[Upper-end canonical fluxes]\label{prop:upper-flux}
For the Fredholm solution in the range $0<\mu<\nu<1$,
\begin{align}
 p\partial_\mu q&=\frac\nu2\partial_\mu\log c_{\mu,\nu}+o(1),\label{eq:long-flux}\\
 p\partial_\nu q&=-\nu L+\frac\nu2\partial_\nu\log c_{\mu,\nu}+o(1),\qquad L\to\infty.\label{eq:long-flux-nu}
\end{align}
The remainders are locally uniform in the parameters.
\end{proposition}
\begin{proof}
We apply parameter differentiation to the differentiated expansion \eqref{eq:CqBO}, before taking the limit. Since $p(q-1)\to\nu/2$, the $\mu$ derivative gives the first formula, whereas the $\nu$ derivative adds $(\nu/2)\log(t-1)=-\nu L+o(1)$. A pointwise $o(1)$ alone would not justify this step. In terms of $b$, the finite parameter one-form is $\ii\pi\nu\,\dd b-(\nu/2)\log16\,\dd\nu$.
\end{proof}

\subsection{A convergent observable and the connection identity}\label{sec:connection}

We now combine the variational identity at finite integration limits with the expansions as $L\to0$ and $L\to\infty$. We first isolate a convergent integral, then compare its parameter variations with the determinant connection data; the outcome is Proposition~\ref{prop:connection-identities}. The scalar elliptic terms have explicit primitives, which are combined with the canonical boundary terms before taking either limit. The normalization as $L\to0$ from Section~\ref{sec:short-end} fixes the finite constant, and Proposition~\ref{prop:upper-flux} supplies the remaining boundary terms as $L\to\infty$. This is the step that turns the nonlocalized integral into a quantity determined by connection data.

At finite integration limits one has
\begin{align}
 \int_{\tau_0}^{\tau_L}\wp(z;\tfrac\tau2)\frac{\dd\tau}{2\ii\pi}
 ={}&\int_{\tau_0}^{\tau_L}
 [\wp(z;\tfrac\tau2)+e_3-2e_2]\frac{\dd\tau}{2\ii\pi}\nonumber\\
 &-\frac13\left[\log\frac{\Delta(\tau)}{\Delta(\tau/2)}\right]_{\tau_0}^{\tau_L}-(L-L_0).
 \label{eq:finite-subtraction}
\end{align}
We substitute this identity into both parameter variations \eqref{eq:elliptic-mu}--\eqref{eq:elliptic-nu}. Because the scalar term is independent of the solution, its explicit $\mu$ variation cancels the logarithmic discriminant boundary in \eqref{eq:elliptic-mu}. At fixed integration limits the remaining extensive contributions are $+\mu(L-L_0)$ in the $\mu$ derivative and zero in the $\nu$ derivative. These match $\partial_\mu[A_{\mu,\nu}(L-L_0)]$; the term $-\nu L$ in the other component is supplied by the boundary term as $L\to\infty$.

\begin{proof}[Proof of Lemma~\ref{cor:total-differential}, stated in the introduction]
The deformation component follows from \eqref{eq:ZZ}, \eqref{eq:H}, and \eqref{eq:landen}. For the parameter components, substitute \eqref{eq:finite-subtraction} into \eqref{eq:elliptic-mu}--\eqref{eq:elliptic-nu}. The discriminant terms cancel at finite integration limits. The limits \eqref{eq:short-parameter-fluxes}, together with the normalized representation \eqref{eq:normalized-logD}, then give \eqref{eq:total-mu-component}--\eqref{eq:total-nu-component} as $L_0\to0$. This fixes the additive constant as well as the derivatives in the parameters.
\end{proof}
For $\mu\ne0$, the parameter variations retain the integral in Lemma~\ref{cor:total-differential}, as expected from the general rational theory \cite{ILP,IP}, here with the boundary terms evaluated as canonical fluxes, without a Lax pair. We now evaluate its total value by comparing the limits $L\to0$ and $L\to\infty$. For $\mu=0$, these nonlocalized terms vanish.

In elliptic form, the total integral defined by \eqref{eq:I-truncated} reads
\begin{equation}\label{eq:integral-rational}
 I_{\mu,\nu}=\int_{\ii 0^+}^{\ii\infty}\bigl(\wp(z;\tfrac\tau2)+e_3-2e_2\bigr)\frac{\dd\tau}{2\ii\pi}
 =\frac12\int_{1^+}^{\infty}
 \left(1-\frac{q-t}{q(q-1)}\right)\frac{\dd t}{t(t-1)}.
\end{equation}
By Lemma~\ref{lem:signs-hqz}, $q(t)>t>1$ for all finite positive lengths, so that the rational integrand is regular throughout $1<t<\infty$, and the elliptic position stays on the segment \eqref{eq:z-segment}. Since $\vartheta_3$ vanishes only at $\omega_2$ modulo the lattice \cite[\S20.2(iv)]{DLMF}, its logarithmic derivative and a continuous logarithm are well defined along the trajectory. The sign of the rational density follows from
\begin{equation}\label{eq:total-integral-sign}
 \frac{q-t}{q(q-1)}-1
 =-\frac{(q-1)^2+t-1}{q(q-1)}<0.
\end{equation}
Hence the integrand of \eqref{eq:integral-rational} is positive, and $I_{\mu,\nu}>0$ once convergence at both limits is established below. Equivalently, the elliptic combination $\wp(z;\tau/2)+e_3-2e_2$ is strictly positive along the selected trajectory on $\ii\mathbb R_+$.

The integrand of \eqref{eq:integral-rational} is $1/(2t^2)+o(t^{-2})$ as $t\to\infty$. As $t\downarrow1$, \eqref{eq:CqBO} gives
\begin{equation}\label{eq:density-end}
 \frac1{2t(t-1)}\left(1-\frac{q-t}{q(q-1)}\right)
 =\frac12\left(c_{\mu,\nu}(t-1)^{\nu-1}
 +\frac{(t-1)^{-\nu}}{c_{\mu,\nu}}\right)(1+o(1)).
\end{equation}
Both powers are integrable for $0<\nu<1$. By Lemma~\ref{lem:differentiated-BO}, parameter differentiation adds only integrable logarithmic factors, locally uniformly in $0\le\mu<\nu<1$. The terms inside the parentheses in \eqref{eq:integral-rational} are kept together when taking the limits.

For fixed $0<\nu<1$, these estimates also justify analytic continuation in $\mu^2$ through zero. The symbol and Hamiltonian are real-analytic in $\mu^2$, and the Fredholm reconstruction gives analytic canonical variables on each compact subinterval of $1<t<\infty$: at $\mu=0$, the strict inequalities in \eqref{eq:global-q-domain} exclude zeros of its denominators. The small-$L$ expansion is locally uniform near $\mu=0$, while $c_{\mu,\nu}$ is analytic and nonzero there. At the two limits the rational density is bounded, uniformly on a sufficiently small complex neighbourhood of $\mu=0$, by a constant times $t^{-2}$ and $(t-1)^{\nu-1}+(t-1)^{-\nu}$, respectively. Both bounds are integrable. Thus $I_{\mu,\nu}$ is analytic in $\mu^2$ near zero; in particular $\mu I_{\mu,\nu}\to0$.

\begin{proposition}[Connection identities]\label{prop:connection-identities}
For $0<\mu<\nu<1$,
\begin{align}
 \partial_\mu B_{\mu,\nu}
 &=\frac\nu2\partial_\mu\log c_{\mu,\nu}
 -\mu\partial_\mu(\mu I_{\mu,\nu}),\label{eq:connection-differential}\\
 \partial_\nu B_{\mu,\nu}
 &=\frac\nu2\partial_\nu\log c_{\mu,\nu}
 -\mu^2\partial_\nu I_{\mu,\nu}.\label{eq:connection-differential-nu}
\end{align}
\end{proposition}
\begin{proof}
We let $L_0\downarrow0$ in the finite-limit identities, using the vanishing boundary terms as $L\to0$. Then we let $L\to\infty$, subtracting $\partial_\mu(A_{\mu,\nu}L)=\mu L$ and $\partial_\nu(A_{\mu,\nu}L)=-\nu L$; the latter cancels the divergent part of \eqref{eq:long-flux-nu}. The estimates above make the integral and its parameter derivatives convergent locally in $0<\mu<\nu<1$, and the finite terms give the two identities. The partial derivatives act on the parameters of the normalized family; the integration variable has already been integrated out.
\end{proof}
Substituting $\log c_{\mu,\nu}=2\ii\pi b_{\mu,\nu}+(2-4\nu)\log2$ and adding $\dd(\mu^2I_{\mu,\nu})$, with $\dd$ acting here on both $\mu$ and $\nu$, yields the generating form \eqref{eq:connection-generator} of Section~\ref{sec:gamma-eval}.

\begin{remark}[Uniqueness]
The pair $(B_{\mu,\nu},I_{\mu,\nu})$ is determined by $C_{\mu,\nu}$ through Proposition~\ref{prop:connection-identities}, the relation \eqref{eq:A-connection-variation}, the diagonal normalization $B_{\mu,\mu}=0$, and regularity at $\mu=0$. Indeed, $C_{\mu,\nu}$ determines $c_{\mu,\nu}$ by \eqref{eq:CqGamma}. For two such pairs, the differences in $I$ and $B$ are independent of $\nu$ by \eqref{eq:A-connection-variation} and \eqref{eq:connection-differential-nu}; the diagonal normalization, which follows from the Barnes quotient \eqref{eq:Barnes}, makes the difference in $B$ vanish. Then \eqref{eq:connection-differential} makes $\mu$ times the difference in $I$ constant, and regularity at $\mu=0$ fixes this constant to zero.
\end{remark}

\begin{proof}[Proof of \eqref{eq:A-connection-variation}]
The relation \eqref{eq:A-connection-variation}, announced in Section~\ref{sec:intro-results}, follows directly from the equation of motion. Differentiating \eqref{eq:elliptic-equation} in the two parameters at fixed $\tau$ gives
\begin{equation}\label{eq:linearized-elliptic-equations}
\begin{aligned}
 (2\ii\pi)^2\partial_\mu\ddot z
 &=\left(\frac{\mu^2}{2}\wp''(z;\tau/2)+\frac12\wp''(z+\omega_2;\tau)\right)\partial_\mu z
 +\mu\wp'(z;\tau/2),\\
 (2\ii\pi)^2\partial_\nu\ddot z
 &=\left(\frac{\mu^2}{2}\wp''(z;\tau/2)+\frac12\wp''(z+\omega_2;\tau)\right)\partial_\nu z.
\end{aligned}
\end{equation}
Multiplying the first by $\partial_\nu z$, the second by $\partial_\mu z$, and subtracting, the common terms in brackets cancel, leaving
\begin{equation}\label{eq:Wronskian}
 \partial_\tau\{2\ii\pi(\partial_\mu\dot z\partial_\nu z-\partial_\nu\dot z\partial_\mu z)\}
 =\frac\mu{2\ii\pi}\partial_\nu\wp(z;\tfrac\tau2).
\end{equation}
We evaluate this boundary expression using the differentiated asymptotics, since a pointwise remainder does not control its parameter derivatives. As $L\to\infty$, Lemma~\ref{lem:differentiated-BO} gives
\begin{equation}\label{eq:Wronskian-endpoint-control}
 \partial_\mu z=\partial_\mu b+O(e^{-\kappa L}),\qquad
 \partial_\nu\dot z=\tfrac12+O(e^{-\kappa L}),\qquad
 (\partial_\mu\dot z)(\partial_\nu z)=O((1+L)e^{-\kappa L}).
\end{equation}
Thus the antisymmetric boundary expression tends to $-\ii\pi\partial_\mu b$. As $L\to0$, \eqref{eq:short-z} and its differentiated expansions give $\partial_\lambda z=O(\tau\sqrt L)$ and $\partial_\lambda\dot z=O(\sqrt L/\tau)$ for $\lambda=\mu,\nu$, locally in the parameter range. The displayed combination therefore tends to zero. Integrating \eqref{eq:Wronskian}, and observing that $e_3-2e_2$ is independent of $\nu$, proves \eqref{eq:A-connection-variation}. Its expression in terms of $c_{\mu,\nu}$ is
\begin{equation}\label{eq:Wronskian-integral}
 \partial_\nu I_{\mu,\nu}=-\frac{\ii\pi}{\mu}\partial_\mu b
 =-\frac1{2\mu}\partial_\mu\log c_{\mu,\nu}.
\end{equation}
\end{proof}
\subsection{Gamma evaluation and completion of the proof}\label{sec:gamma-eval}

Both sides of \eqref{eq:theorem-A} are determined by their parameter derivatives up to a constant, which is fixed by the regular Manin limit. The connection identities fix both derivatives of $\mu I_{\mu,\nu}$; hence its difference from the logarithm of the explicit Gamma quotient is constant, and both weighted expressions tend to zero as $\mu\to0$ at fixed $\nu$. We differentiate the proposed right-hand side of \eqref{eq:theorem-A}. Using $\psi=\Gamma'/\Gamma$, $\psi(1+z)=\psi(z)+1/z$, and
\begin{equation}\label{eq:Barnes-derivative}
 \frac{\dd}{\dd z}\log G(1+z)
 =\tfrac12\log(2\pi)-\tfrac12-z+z\psi(1+z),
\end{equation}
together with the digamma recurrence \cite[(5.17.4), (5.5.2)]{DLMF}, direct differentiation of \eqref{eq:Barnes} gives, after cancellation of the linear terms,
\begin{align}
 \partial_\mu B={}&\frac{\nu+\mu}{2}\left(\psi(1+\tfrac{\nu+\mu}2)+\psi(1-\tfrac{\nu+\mu}2)\right)
 -\frac{\nu-\mu}{2}\left(\psi(1+\tfrac{\nu-\mu}2)+\psi(1-\tfrac{\nu-\mu}2)\right)\nonumber\\
 &-\mu\bigl(\psi(1+\mu)+\psi(1-\mu)\bigr),\label{eq:Bmu}\\
 \partial_\nu B={}&\frac{\nu+\mu}{2}\left(\psi(1+\tfrac{\nu+\mu}2)+\psi(1-\tfrac{\nu+\mu}2)\right)
 +\frac{\nu-\mu}{2}\left(\psi(1+\tfrac{\nu-\mu}2)+\psi(1-\tfrac{\nu-\mu}2)\right)\nonumber\\
 &-\nu\bigl(\psi(1+\nu)+\psi(1-\nu)\bigr).\label{eq:Bnu}
\end{align}
In particular, $\partial_\nu B_{\mu,\nu}=\tfrac12(\mu\partial_\mu+\nu\partial_\nu)\log c_{\mu,\nu}$, and one verifies \eqref{eq:connection-differential} and \eqref{eq:connection-differential-nu}.

The two connection identities show that $\mu$ times the difference between \eqref{eq:integral-rational} and the proposed value is independent of both $\mu$ and $\nu$. The difference is therefore a constant divided by $\mu$. Regular even continuation to $\mu=0$ at fixed $\nu$ excludes a nonzero constant, proving \eqref{eq:theorem-A}. The limit is
\begin{equation}\label{eq:Manin-integral-limit}
 I_{0,\nu}=\lim_{\mu\to0}\frac1\mu\log\bigl(\text{right-hand side of \eqref{eq:theorem-A}}\bigr)
 =-\frac1\nu-\psi(\nu/2)-\psi(1-\nu/2)-2\gamma_{\rm E},
\end{equation}
where $\gamma_{\rm E}$ is Euler's constant.
\begin{remark}[The diagonal $\nu=\mu$]
Evenness in $\mu$ and $\nu$ concerns their signs. The diagonal $\nu=\mu$, where $\xi=0$ and $D_{\mu,\nu}\equiv1$, is of a different nature: it separates the thinning range $\nu>\mu$ from the range $\nu<\mu$ of negative coupling, which no sign change reaches. Theorem~A is stated on the first side. Across the diagonal, the Gamma formula contains the square root of $(\nu+\mu)/(\nu-\mu)$, whose logarithm acquires a branch-dependent imaginary part $\pm\ii\pi/(2\mu)$ for $0<\nu<\mu<1$; no continuation across $\nu=\mu$ is asserted.
\end{remark}

\begin{proof}[Proof of \eqref{eq:theorem-A-action}]
The short-length estimates give convergence of the action at $t_0=+\infty$. By \eqref{eq:action-logD} and \eqref{eq:I-truncated}, the action equals $\log D_{\mu,\nu}(L)-\mu^2L$ plus $\mu^2I_{\mu,\nu}(0,L)$. The integral converges by Section~\ref{sec:connection}, and the extensive coefficient is $A_{\mu,\nu}-\mu^2=-(\mu^2+\nu^2)/2$.
\end{proof}

\begin{remark}[Generating function on the Fredholm family]
Here $\dd$ differentiates only in $(\mu,\nu)$. Adding $\dd(\mu^2 I_{\mu,\nu})$ to the connection identities of Proposition~\ref{prop:connection-identities} and substituting the relation between $c_{\mu,\nu}$ and $b_{\mu,\nu}$ gives
\begin{equation}\label{eq:connection-generator}
 \dd\bigl(B_{\mu,\nu}+\mu^2 I_{\mu,\nu}+\nu^2\log2-\ii\pi\nu b_{\mu,\nu}\bigr)
 =I_{\mu,\nu}\,\dd(\mu^2/2)-\ii\pi b_{\mu,\nu}\,\dd\nu.
\end{equation}
Taking the exterior derivative gives
\begin{equation}\label{eq:connection-two-form}
 \dd(\mu^2/2)\wedge\dd I_{\mu,\nu}
 =\dd\nu\wedge\dd(\ii\pi b_{\mu,\nu}).
\end{equation}
On the two-parameter family, this identity is equivalent to \eqref{eq:A-connection-variation}. In the extended canonical coordinates of \cite[(113)]{IP}, the logarithms of the gauge parameters at $0$ and $1$ are conjugate to the exponents, and $\mu^2I_{\mu,\nu}$ is, up to an elementary term, their non-local gauge term (Section~\ref{sec:intro-literature}). The pair $(\mu^2/2,I_{\mu,\nu})$ thus appears as an exponent and its conjugate, and $(\nu,\ii\pi b_{\mu,\nu})$ as the corresponding connection pair. This suggests, without proving it, that \eqref{eq:connection-two-form} is the equality of the extended symplectic form at the two ends of the trajectory \cite{ILP}.
\end{remark}

\begin{remark}[The Manin case]\label{rem:Manin-localization}
For $\mu=0$ the integral correction in \eqref{eq:action-logD} vanishes. Indeed, the Lagrangian density then coincides with the Hamiltonian, $pq'-H=H$ \cite{DC}, and $H=O(t^{-2})$ as $t\to\infty$ by \eqref{eq:Hsign}. Hence, with $t(L)=\tfrac12(1+\coth L)$,
\[
 \log D_{0,\nu}(L)=\int_{+\infty}^{t(L)}(pq'-H)\,\dd t,\qquad
 \partial_\nu\log D_{0,\nu}(L)=\bigl.p\,\partial_\nu q\bigr|_{t=t(L)},
\]
the flux at $t=\infty$ vanishing by \eqref{eq:short-parameter-fluxes}. The parameter variation thus localizes at the endpoint. The flux behaves as $-L\,\partial_\nu\varrho_{0,\nu}+O(L^2)$ as $L\to0$, with $\varrho_{0,\nu}=(1-\cos\pi\nu)/\pi^2$, and as $-\nu L+\frac\nu2\partial_\nu\log c_{0,\nu}+o(1)$ as $L\to\infty$. Consequently $\partial_\nu B_{0,\nu}=\frac\nu2\partial_\nu\log c_{0,\nu}$, without any integral. As a check, the Barnes constant reduces to
\begin{equation}\label{eq:Manin-B}
 B_{0,\nu}=4\log G(1+\tfrac\nu2)+4\log G(1-\tfrac\nu2)
 -\log G(1+\nu)-\log G(1-\nu),
\end{equation}
and \eqref{eq:Barnes-derivative}, followed by the digamma recurrence, gives directly
\begin{equation}\label{eq:Manin-B-derivative}
 \partial_\nu B_{0,\nu}
 =1+\nu\bigl(\psi(\tfrac\nu2)+\psi(1-\tfrac\nu2)-\psi(\nu)-\psi(1-\nu)\bigr)
 =\frac\nu2\partial_\nu\log c_{0,\nu}
 =\ii\pi\nu\partial_\nu b_{0,\nu}-\frac\nu2\log16.
\end{equation}
\end{remark}

\section{The localized Manin case, isogeny, and the compression defect}\label{sec:B}
This section proves Theorem~B. Its object is the product of the two members $\mu=\tfrac12$ of the family with opposite couplings $\pm\xi$. On the full line, the square of the sech kernel is a dilated Manin kernel, which suggests a Manin determinant with coupling $\xi^2$ on an interval of length $\frac L2$. Squaring and compression to a finite interval do not commute: the exact length is $\log\cosh\frac L2$, and the discrepancy is the compression factor $\mathcal C$. In elliptic terms, the exact length corresponds to the halved modulus.

The operator proof comes first. In Section~\ref{sec:B-operator}, two explicit unitary changes of variables carry the square of the compressed operator onto the Manin kernel, on an explicitly $L$-dependent interval, where the length $\log\cosh\frac L2$ appears. Section~\ref{sec:B-compression} represents $\mathcal C$ as a Fredholm determinant and computes its asymptotic constants. The elliptic description follows. In Section~\ref{sec:B-Okamoto}, Okamoto's reflection and Landen's isogeny construct the two solutions attached to $\mathcal D_\pm$ from the Manin solution (Proposition~\ref{prop:B-Landen-lift}, proved in Appendix~\ref{app:B-lift} together with the matching of the Fredholm branches), and Section~\ref{sec:B-elliptic-defect} expresses $\log\mathcal C$ as an exact elliptic integral.

\subsection{The two determinants and the operator proof}\label{sec:B-operator}
We specialize the compressed operator $\xi K_\mu\!\upharpoonright_L$ of Section~\ref{sec:short-end} to $\mu=\tfrac12$, for which $K_{1/2}=K_{\sech}$ by \eqref{eq:B-kernels-intro}, and denote its compression by
\begin{equation}\label{eq:B-compressed-operator}
 K_L=K_{\sech}\!\upharpoonright_L
 \quad\hbox{on }\mathrm L^2([0,L],\dd x),\qquad
 K_{\sech}(x)=\frac1{2\pi\cosh(x/2)}.
\end{equation}
The coupling is kept separate: the subscripts $\pm$ of $\mathcal D_\pm$ label the couplings $+\xi$ and $-\xi$, and $\mathcal D_0$ refers to the kernel $K_0$ of exponent zero. The product $\mathcal D_+\mathcal D_-$ involves the square $(K_L)^2$ of the compressed operator \eqref{eq:B-product-square}; two changes of variables carry this square onto $K_0$ on an explicitly determined interval \eqref{eq:B-exact-kernel}, and thereby identify the product with a Manin determinant \eqref{eq:B-factorization}. Positivity of the two factors is Lemma~\ref{lem:B-positivity}.

\begin{lemma}[Positivity of the sech factors]\label{lem:B-positivity}
For $L>0$, the spectrum of $K_L$ lies in $(0,1)$, and the determinants $\mathcal D_\pm(L;\xi)$ are positive for real $-1\le\xi\le1$. Their logarithms, which vanish at $\xi=0$, are given for $|\xi|<1$ by Plemelj's trace formula \eqref{eq:B-log-traces}.
\end{lemma}
\begin{proof}
For nonzero $f\in \mathrm L^2([0,L],\dd x)$, extended by zero to the real line,
\begin{equation}\label{eq:B-Rayleigh}
 \langle f,K_Lf\rangle
 =\int_{\mathbb R}\sech(\pi k)|\widehat f(k)|^2\frac{\dd k}{2\pi}
 <\|f\|_2^2.
\end{equation}
The inequality is strict because $1/\cosh(\pi k)<1$ for $k\ne0$ and $\widehat f$ is nonzero in $\mathrm L^2$. The operator is positive, with a continuous kernel, hence trace class by Mercer's theorem. Its operator norm is attained by an eigenfunction, so the Rayleigh principle gives
\begin{equation}\label{eq:B-spectrum}
 0<\lambda_n(K_L)\leq\opnorm{K_L}<1,\qquad
 \mathcal D_+(L;\xi)=\prod_n\bigl(1-\xi\lambda_n(K_L)\bigr).
\end{equation}
Thus the determinants are positive for $-1\leq\xi\leq1$, and, for $|\xi|<1$,
\begin{equation}\label{eq:B-log-traces}
 \log \mathcal D_+(L;\xi)=-\sum_{n\geq1}\frac{\xi^n}{n}\Tr K_L^n,
 \qquad \log\mathcal D_-(L;\xi)=\log\mathcal D_+(L;-\xi).
\end{equation}
All operators and traces here are on $\mathrm L^2([0,L],\dd x)$.
The same argument, with $\sech^2(\pi k)$ in place of $\sech(\pi k)$, gives $\Id-\xi^2P_LK^2P_L>0$ for real $|\xi|\le1$.
\end{proof}
Multiplicativity of the Fredholm determinant gives the exact identity
\begin{equation}\label{eq:B-product-square}
 \mathcal D_+(L;\xi)\mathcal D_-(L;\xi)
 =\det(\Id-\xi^2(K_L)^2).
\end{equation}
Here $(K_L)^2$ is the square of the operator \emph{after} compression: its kernel is $\int_0^L K_{\sech}(x-u)K_{\sech}(u-y)\,\dd u$. On the full line, the identity \eqref{eq:intro-quadratic-symbol} concerns instead the square \emph{before} compression. If these two operations commuted, it would give
\begin{equation}\label{eq:B-naive-factorization}
 \mathcal D_+(L;\xi)\mathcal D_-(L;\xi)
 \overset{?}{=}\mathcal D_0\Bigl(\frac L2;\xi^2\Bigr),
\end{equation}
after taking into account the factor $2$ in the Fourier variable. Squaring and compression do not commute, and their non-commutation is measured by the compression factor.

We now calculate the square taken after compression. The first step is classical. The Carleman operator is the operator on $\mathrm L^2(\mathbb R_+)$ with kernel $1/(\pi(x+y))$, and its logarithmic unitary equivalence with a convolution operator is used, precisely for the sech kernel, by Basor and Ehrhardt \cite[Lemma~3.19 and proof of Theorem~3.27]{BasorEhrhardt}. The unitary map
\begin{equation}\label{eq:B-unitary-exp}
 (Uf)(x)=x^{-1/2}f(\log x),\qquad
 U:\mathrm L^2([0,L],\dd x)\longrightarrow \mathrm L^2([1,e^L],\dd x)
\end{equation}
transforms $K_L$ into the compression of the Carleman operator,
\begin{equation}\label{eq:B-Carleman}
 \frac1{\sqrt{xy}}K_{\sech}(\log x-\log y)=\frac1{\pi(x+y)},
 \qquad 1\leq x,y\leq e^L,
\end{equation}
acting on $\mathrm L^2([1,e^L],\dd x)$. Its square, on the same space, has kernel
\begin{equation}\label{eq:B-Carleman-square}
 \frac1{\pi^2}\int_1^{e^L}\frac{\dd u}{(x+u)(y+u)}
 =\frac{\log\frac{x+1}{x+e^L}-\log\frac{y+1}{y+e^L}}{\pi^2(x-y)}.
\end{equation}
Diagonal values are defined by continuity. 

The crucial step is the following $L$-dependent change of variables. It is not a dilation and has no counterpart on the full line; it maps the square of the compressed Carleman kernel exactly onto the translation-invariant kernel $K_0$. We consider the increasing bijection $x\mapsto r$, its inverse $r\mapsto x(r)$, and its Jacobian,
\begin{equation}\label{eq:B-log-Mobius}
 r(x)=\frac12\log\frac{x+1}{x+e^L},\qquad
 x(r)=\frac{e^Le^{2r}-1}{1-e^{2r}},
\end{equation}
\begin{equation}\label{eq:B-log-Mobius-Jacobian}
 \frac{\dd x}{\dd r}=\frac{2(e^L-1)e^{2r}}{(1-e^{2r})^2}=\frac{e^{L}-1}{2\sinh^2 r}.
\end{equation}
It maps $[1,e^L]$ onto
\begin{equation}\label{eq:B-r-interval}
 \left[-\frac L4-\frac12\log\cosh\frac L2,
       -\frac L4+\frac12\log\cosh\frac L2\right].
\end{equation}
To preserve Fredholm determinants, a change of variables in an operator kernel must be implemented by a unitary map on $\mathrm L^2$. Unlike a substitution in a single integral, it therefore attaches a half-density $\sqrt{\dd x/\dd r}$ to each of the two variables of the kernel. Here the map $g\mapsto\sqrt{\dd x/\dd r}\;g(x(r))$ is unitary from $\mathrm L^2([1,e^L],\dd x)$ to $\mathrm L^2$ of \eqref{eq:B-r-interval} with measure $\dd r$, and the transformed kernel is exactly
\begin{equation}\label{eq:B-exact-kernel}
 \sqrt{\frac{\dd x(r)}{\dd r}\,\frac{\dd x(r')}{\dd r'}}\;
 \frac{2(r-r')}{\pi^2[x(r)-x(r')]}
 =\frac{2(r-r')}{\pi^2\sinh(r-r')}=K_0(r-r').
\end{equation}
Translating the interval \eqref{eq:B-r-interval} to start at zero therefore makes $(K_L)^2$ unitarily equivalent to the compression of $K_0$ to an interval of length $\log\cosh\frac L2$. Finally,
\begin{equation}\label{eq:B-factorization}
 \mathcal D_+(L;\xi)\mathcal D_-(L;\xi)=\det(\Id-\xi^2(K_L)^2)
 =\mathcal D_0\!\left(\log\cosh\frac L2;\xi^2\right)
\end{equation}
proves \eqref{eq:theorem-B-product} and corrects the naive factorization \eqref{eq:B-naive-factorization}. In elliptic terms, the length $\log\cosh\frac L2$ corresponds to the halved modulus $\tau/2$ (Section~\ref{sec:B-isogeny}).

\subsection{The compression factor and its asymptotic constants}\label{sec:B-compression}
We now compare the square after compression with the compression of the full-line square. Their difference is positive and gives a determinantal representation of the compression factor (Lemma~\ref{lem:B-compression}).
Let $K=K_{\sech}$ denote full-line convolution, $P_L$ multiplication by the indicator of $[0,L]$, so that $K_L=P_LKP_L$ is the operator of \eqref{eq:B-compressed-operator}, and $Q_L=\Id-P_L$ the complementary orthogonal projection. On $\mathrm L^2([0,L],\dd x)$, the corresponding defect operator is
\begin{equation}\label{eq:B-defect-operator}
 E_L\ce P_LK^2P_L-(K_L)^2=P_LKQ_LKP_L
 =(Q_LKP_L)^\dagger(Q_LKP_L)\ge0.
\end{equation}
The kernel of $Q_LKP_L$ is $K(u-y)$ with $y\in[0,L]$ and $u\notin[0,L]$; its adjoint ($\dagger$) just exchanges the two arguments, since $K$ is real and even. Thus
\begin{equation}\label{eq:Rkernel-exterior}
 E_L(x,y)=\int_{-\infty}^0 K(x-u)K(y-u)\,\dd u
 +\int_L^\infty K(x-u)K(y-u)\,\dd u.
\end{equation}
The substitutions $u=-r$ and $u=L+r$ then give the contributions of the two boundaries to the kernel of $E_L$:
\begin{equation}\label{eq:Rkernel}
\begin{split}
 E_L(x,y)={}&\int_0^\infty K(x+r)K(y+r)\,\dd r\\
 &+\int_0^\infty K(L-x+r)K(L-y+r)\,\dd r,\qquad x,y\in[0,L].
\end{split}
\end{equation}
In direct space, the full-line identity \eqref{eq:intro-quadratic-symbol} reads
\begin{equation}\label{eq:B-convolution}
 (K_{\sech}*K_{\sech})(x)=\int_{\mathbb R}K_{\sech}(x-u)K_{\sech}(u)\,\dd u=\frac12K_0\Bigl(\frac x2\Bigr).
\end{equation}
Thus $P_LK_{\sech}^{\,2}P_L$ on $\mathrm L^2([0,L],\dd x)$ is unitarily equivalent by dilation to $K_0\!\upharpoonright_{L/2}$ on $\mathrm L^2([0,\frac L2],\dd x)$. \begin{lemma}[Determinantal representation of the compression factor]\label{lem:B-compression}
For real $|\xi|<1$, the compression factor
\begin{equation}\label{eq:theorem-B-defect}
 \mathcal C(L;\xi)=\det\left(\Id-\xi^2(\Id-\xi^2(K_L)^2)^{-1}E_L\right)
\end{equation}
on $\mathrm L^2([0,L],\dd x)$ satisfies
\begin{equation}\label{eq:B-C-ratio}
 \mathcal C(L;\xi)=\frac{\mathcal D_0(\frac L2;\xi^2)}
 {\mathcal D_0(\log\cosh\frac L2;\xi^2)},\qquad 0<\mathcal C(L;\xi)\le1.
\end{equation}
\end{lemma}
\begin{proof}
Factorization of $\Id-\xi^2((K_L)^2+E_L)$, together with \eqref{eq:B-factorization}, gives the quotient in \eqref{eq:B-C-ratio}. Positivity follows from the symmetrized form, which has the same determinant by $\det(\Id-AB)=\det(\Id-BA)$ and is self-adjoint,
\begin{equation}\label{eq:B-C-positive}
 0<\Id-\xi^2(\Id-\xi^2(K_L)^2)^{-1/2}E_L(\Id-\xi^2(K_L)^2)^{-1/2}\leq\Id
\end{equation}
on $\mathrm L^2([0,L],\dd x)$ for real $|\xi|<1$. Strictness of the determinant below one when $\xi\ne0$ follows from $E_L\ne0$. The lower bound amounts to $\Id-\xi^2P_LK^2P_L>0$, which is part of Lemma~\ref{lem:B-positivity}.
\end{proof}

The large-length coefficients $\mathcal A_j$, $\mathcal B_j$ are those of \eqref{eq:B-coefficient-definitions}. The Manin determinant has coupling $\xi^2$, hence, by \eqref{eq:thinning-symbol} at $\mu=0$, an exponent $\nu$ with $\sin^2\frac{\pi\nu}2=\xi^2$. Inversion on the principal branch of $\arcsin$, which is odd, gives $\nu=\frac2\pi\arcsin\sqrt{\xi^2}=\frac2\pi\arcsin|\xi|$. Hence $\mathcal A_0(\xi^2)=A_{0,\nu}=-\frac{\nu^2}2=-\frac2{\pi^2}(\arcsin\xi)^2$, in which the absolute value disappears, whereas it remains in $\mathcal B_0$. For the two sech factors, $\nu(\pm\xi)$ is defined before \eqref{eq:B-coefficient-definitions}, and the sign of $\xi$ exchanges them. The dictionary with the two symbol parameters is therefore
\begin{equation}\label{eq:B-coefficient-dictionary}
\begin{aligned}
 \mathcal A_\pm(\xi)&=\left.A_{1/2,\nu}\right|_{\nu=\nu(\pm\xi)},&
 \mathcal B_\pm(\xi)&=\left.B_{1/2,\nu}\right|_{\nu=\nu(\pm\xi)},\\
 \mathcal A_0(\xi^2)&=\left.A_{0,\nu}\right|_{\nu=\frac2\pi\arcsin|\xi|},&
 \mathcal B_0(\xi^2)&=\left.B_{0,\nu}\right|_{\nu=\frac2\pi\arcsin|\xi|}.
\end{aligned}
\end{equation}
The Borodin--Okounkov representation of the determinant is valid at all lengths; we apply it to $\mathcal D_0$ twice, at the two lengths $\frac L2$ and $\log\cosh\frac L2$. Their exact difference is
\begin{equation}\label{eq:B-length-gap}
 \frac L2-\log\cosh\frac L2=\log2-\log(1+e^{-L});
\end{equation}
it does not vanish as $L\to\infty$, but tends to $\log2$. With $A_{\mu,\nu}=\frac12(\mu^2-\nu^2)$ and $\nu(\pm\xi)=\frac12\pm\frac1\pi\arcsin\xi$ from \eqref{eq:B-nu-xi},
\[
 \mathcal A_+(\xi)+\mathcal A_-(\xi)
 =\frac14-\frac12\Bigl(\Bigl(\frac12+\frac{\arcsin\xi}\pi\Bigr)^2+\Bigl(\frac12-\frac{\arcsin\xi}\pi\Bigr)^2\Bigr)
 =-\frac{(\arcsin\xi)^2}{\pi^2}.
\]
Thus the Kac--Akhiezer rate is unchanged by the finite length shift, whereas the constant term records it:
\begin{align}
 \mathcal A_+(\xi)+\mathcal A_-(\xi)&=\tfrac12\mathcal A_0(\xi^2),\label{eq:B-A-add}\\
 \mathcal B_0(\xi^2)-\mathcal B_+(\xi)-\mathcal B_-(\xi)
 &=\mathcal A_0(\xi^2)\log2=\lim_{L\to\infty}\log\mathcal C(L;\xi).\label{eq:B-B-add}
\end{align}
In particular, the compression factor has the explicit limit
\begin{equation}\label{eq:B-C-limit}
 \lim_{L\to\infty}\mathcal C(L;\xi)=2^{\mathcal A_0(\xi^2)}=2^{-2(\arcsin\xi)^2/\pi^2},
\end{equation}
which is strictly less than one for $\xi\ne0$.

As $L\to0$,
\begin{equation}\label{eq:B-short-check}
 \log \mathcal C(L;\xi)=-\frac{\xi^2}{\pi^2}L+O(L^2),\qquad
 \mathcal C(L;0)=1,\qquad \mathcal C(L;-\xi)=\mathcal C(L;\xi).
\end{equation}
The linear term comes entirely from the numerator of \eqref{eq:B-C-ratio}, since $K_0(0)=2/\pi^2$ and the denominator is $1+O(L^2)$.
\begin{remark}
All error terms in these Borodin--Okounkov expansions and \eqref{eq:B-short-check} hold at fixed coupling; no uniformity as $\xi^2\uparrow1$ is asserted.
\end{remark}

\subsection{Okamoto's reflection and the Landen lift}\label{sec:B-Okamoto}\label{sec:B-isogeny}
Section~\ref{sec:B-operator} proved the product identity \eqref{eq:theorem-B-product} at the level of operators. The present subsection identifies the two elliptic solutions behind $\mathcal D_\pm$: this gives the modulus relation \eqref{eq:B-length-modulus-intro} (Step~(i)) and the density reduction behind \eqref{eq:theorem-B-action} (Proposition~\ref{prop:B-Landen-lift}). All the relations rest on the isogeny of degree two, which acts simultaneously on lengths, moduli, lattices and positions:
\begin{equation}\label{eq:B-isogeny-dictionary}
\left\{\begin{array}{lll}
 \text{length} & L\mapsto\log\cosh\frac L2 & \eqref{eq:B-r-interval},\\[2pt]
 \text{modulus} & \tau\mapsto\tau/2 & \eqref{eq:B-endpoint-map},\\[2pt]
 \text{Jacobi modulus} & \mathrm k\mapsto 2\sqrt{\mathrm k}/(1+\mathrm k)=\sech\frac L2,\quad \mathrm k=e^{-L} & \eqref{eq:B-length-Landen},\\[2pt]
 \text{lattice} & \Lambda_\tau\subset\Lambda_{\tau/2},\ \text{index }2 & \text{Section~\ref{sec:elliptic-action}},\\[2pt]
 \text{positions} & z_\pm=Z(\tau/2)\pm\tau/4 & \eqref{eq:B-lifts}.
\end{array}\right.
\end{equation}

So far we have used a single rational chart for the Painlev\'e VI function $q(t)$, with coefficients $[0,-\mu^2/2,\mu^2/2,0]$. The sigma-form \eqref{eq:h-sigma-check} for $h(t)$ admits a second one, which, at $\mu=\tfrac12$, yields a Painlev\'e VI equation directly reducible by Landen's transformation. The two coefficient choices are
\begin{equation}\label{eq:B-chart-parameters}
 [\alpha,\beta,\gamma,\delta]=
 \begin{cases}
 [\mu^2/2,0,0,\mu(2-\mu)/2],\\
 [0,-\mu^2/2,\mu^2/2,0].
 \end{cases}
\end{equation}
Both choices are Bonnet charts by construction: the mean curvature of a Bonnet surface depends only on $\Re z$, and, up to a change of variables, satisfies a one-parameter sigma-form, whose birational transformation to Painlev\'e~VI \cite[(B27)]{DC} admits these two choices of coefficients. The second, with $\delta=0$, or more precisely with signed exponent $d=+1$, gives the particularly simple birational relation
\begin{equation}\label{eq:B-h-reconstruction}
 h(t)+(q(t)-t)h'(t)=0.
\end{equation}
The two charts share the same function $h(t)$ but carry different positions $q$, related by Okamoto's canonical transformation \eqref{eq:B-momentum-shift}--\eqref{eq:B-Okamoto} below. For the exponents of the second chart, this is the elementary transformation attached to the central node of the affine Weyl group $D_4^{(1)}$, which translates the four signed exponents by $\frac12(a+b+c+d-1)$ \cite{Okamoto}, here equal to $\mu$: up to the sign change $c\mapsto-c$, it maps $(0,\mu,\mu,1)$ to $(-\mu,0,0,1-\mu)$.

The second chart admits no complete Landen reduction on a single lattice, since the latter requires in general two pairwise equal couples of coefficients, such as $\{a,a,d,d\}$, up to signs and permutations. Its three nonzero exponents, of magnitudes $\mu,\mu,1$, produce three elliptic forces; for the two sech determinants, $\mu=\tfrac12$, the equation is
\begin{equation}\label{eq:B-three-forces}
 (2\ii\pi)^2\ddot z=\tfrac18\wp'(z;\tau)
 +\tfrac18\wp'(z+\omega_3;\tau)+\tfrac12\wp'(z+\omega_2;\tau).
\end{equation}
Here and only here, at $\mu=\tfrac12$, the first chart has the required form: its signed exponents $(a,b,c,d)=(\tfrac12,0,0,\tfrac12)$, with coefficients $[\tfrac18,0,0,\tfrac38]$, give two equal forces at $\omega_1$ and $\omega_2$ in the convention \eqref{eq:general-elliptic-PVI}--\eqref{eq:singularity-table}. Landen's identity combines them into a single force on the lattice of modulus $\tau/2$, with one exponent $1$ and three exponents $0$: the Manin equation.

In \cite[(2.66)--(2.67)]{DC}, the same chart $(\tfrac12,0,0,\tfrac12)$ is reached from the quadruple $(\tfrac14,\tfrac14,\tfrac14,\tfrac14)$ by a quadratic transformation of Kitaev \cite{Kitaev}; here it is reached from the determinantal chart by Okamoto's reflection, which preserves the modulus. In both cases the last step, from $(\tfrac12,0,0,\tfrac12)$ to $(0,0,0,1)$, is the quadratic transformation identified by Manin with Landen's transformation of the elliptic or Jacobi modulus, $\tau\mapsto\tau/2$ or $\mathrm k\mapsto2\sqrt{\mathrm k}/(1+\mathrm k)$ respectively \cite[Section~1.6(b)]{Manin}, an instance of the folding transformations of \cite{TOS}.

The identification of the two solutions proceeds at two levels. For the independent variables, theta duplication identifies the length $\log\cosh\frac L2$ with the halved modulus (Steps (o) and (i) below). For the solutions, Okamoto's transformation and the degree-two isogeny produce the two elliptic solutions attached to $\mathcal D_\pm$ from a single Manin solution (Proposition~\ref{prop:B-Landen-lift}). The proof of the proposition, together with the matching of the Fredholm branches, is given in Appendix~\ref{app:B-lift}.

\emph{Step (o): theta constants.} The relation between length and theta constants follows from the uniformization \eqref{eq:coordinates} and $t(L)=\tfrac12(1+\coth L)$:
\begin{equation}\label{eq:B-theta-length-derivation}
 1-\frac1t=\frac{e_2-e_3}{e_1-e_3}
 =\frac{\vartheta_2(0;\tau)^4}{\vartheta_3(0;\tau)^4}=e^{-2L}.
\end{equation}
For $\tau\in\ii\mathbb R_+$, both $\vartheta$-constants are positive; hence the positive square root gives
\begin{equation}\label{eq:B-theta-length}
 \frac{\vartheta_2(0;\tau)^2}{\vartheta_3(0;\tau)^2}=e^{-L}.
\end{equation}
Jacobi's duplication identities at zero argument \cite[(20.7.12), (20.7.14)]{DLMF} give
\begin{equation}\label{eq:B-theta-duplication}
\begin{aligned}
 \vartheta_3(0;\tfrac\tau2)^2&=\vartheta_3(0;\tau)^2+\vartheta_2(0;\tau)^2,\\
 \vartheta_2(0;\tfrac\tau2)^2&=2\vartheta_2(0;\tau)\vartheta_3(0;\tau).
\end{aligned}
\end{equation}
It follows that
\begin{equation}\label{eq:B-length-Landen}
 \frac{\vartheta_2(0;\tau/2)^4}{\vartheta_3(0;\tau/2)^4}
 =\frac{4e^{-L}}{(1+e^{-L})^2}=\sech^2\frac L2.
\end{equation}
\begin{remark}
In \eqref{eq:B-isogeny-dictionary}, the map of Jacobi moduli is one step of the arithmetic--geometric mean: $2\sqrt{\mathrm k}/(1+\mathrm k)$ is the ratio of the geometric to the arithmetic mean of $(1,\mathrm k)$. The same ratio, applied to $(x,y)$, is the normalized Carleman kernel $2\pi\sqrt{xy}/\bigl(\pi(x+y)\bigr)$ of Section~\ref{sec:B-operator}; in particular $\sech\frac L2=2\pi K_{\sech}(L)$. This common origin accounts for the agreement between the operator length $\log\cosh\frac L2$ of Section~\ref{sec:B-operator} and the halved modulus: both are traces of the degree-two isogeny.
\end{remark}

\emph{Step (i): the dictionary.} Throughout, $\tau(L)$ means the modulus attached to the fixed function $t(L)=\tfrac12(1+\coth L)$. Comparing \eqref{eq:B-theta-length-derivation} with \eqref{eq:B-length-Landen} shows that the modulus $\tau/2$ corresponds to the interval length $\log\cosh\frac L2$, whereas $\tau$ corresponds to $L$:
\begin{equation}\label{eq:B-endpoint-map}
 \tau\Bigl(\log\cosh\frac L2\Bigr)=\frac{\tau(L)}2,\qquad
 \tau\Bigl(\frac L2\Bigr)\ne\frac{\tau(L)}2\quad(L>0).
\end{equation}
This is the elliptic face of the compression factor: the naive factorization \eqref{eq:B-naive-factorization} would correspond to the modulus $\tau(L/2)$, the exact factorization \eqref{eq:B-factorization} corresponds to $\tau(L)/2$. These moduli are purely imaginary, with $\operatorname{Im}\tau(L/2)>\operatorname{Im}\tau(L)/2$ for every $L>0$. Since $\operatorname{Im}\tau(L)=\frac2\pi(L+\log4)+o(1)$ as $L\to\infty$ by \eqref{eq:B-theta-length}, their difference tends to $\frac2\pi\log2$, that is, $\frac2\pi$ times the limiting length gap in \eqref{eq:B-length-gap}.

For a determinant $D$ attached to a solution with modulus $\tau$, we call $\partial_\tau\log D\,\dd\tau$ its \emph{elliptic density}.
\begin{proposition}[Landen lift]\label{prop:B-Landen-lift}
Let $\mu=\tfrac12$ and $0<\xi<1$. Let $Z(\widetilde\tau;\xi^2)$ be the Manin solution encoded by $\mathcal D_0(\,\cdot\,;\xi^2)$ through \eqref{eq:intro-reconstruction} and selected by its small-length behaviour \eqref{eq:B-Manin-data}, with $\widetilde\tau=\tau(\log\cosh\frac L2)$. With $\widetilde\omega_2=\tfrac12(1+\widetilde\tau)$ and a dot for $\dd/\dd\widetilde\tau$,
\begin{align}
 (2\ii\pi)^2\ddot Z
 &=\frac12\wp'(Z+\widetilde\omega_2;\widetilde\tau),
\label{eq:B-W-ODE}\\
 \partial_{\widetilde\tau}\log \mathcal D_0
 &=2\ii\pi\cdot\frac12\left(\dot Z+
 \frac{\partial_Z\log\vartheta_3(Z;\widetilde\tau)}{2\ii\pi}\right)^2.
 \label{eq:B-W-density}
\end{align}
For $\varepsilon\in\{-1,+1\}$, the elliptic position of the first chart attached to $\mathcal D_\varepsilon(L;\xi)$ is
\begin{equation}\label{eq:B-lifts}
 z_\varepsilon(\tau)=Z(\tau/2)+\varepsilon\tau/4.
\end{equation}
The difference $z_+-z_-=\tau/2$ is a half-period of $\Lambda_\tau$ and a full period of $\Lambda_{\tau/2}$ (Section~\ref{sec:elliptic-action}): they form the fibre of the degree-two isogeny $\mathbb C/\Lambda_\tau\to\mathbb C/\Lambda_{\tau/2}$ over the Manin position $Z(\tau/2)$. The sum of their elliptic densities is the Manin density
\begin{equation}\label{eq:B-density-reduction}
 \frac12\left(\dot Z(\widetilde\tau;\xi^2)
 +\frac{\partial_Z\log\vartheta_3(Z(\widetilde\tau;\xi^2);\widetilde\tau)}{2\ii\pi}\right)^2
 \,\dd(2\ii\pi\widetilde\tau),\qquad \widetilde\tau=\tau/2.
\end{equation}
\end{proposition}

The proof is not difficult but somewhat lengthy, since it requires the canonical transformation, two theta identities and the matching of the Fredholm branches at $L=0$; it is given in Appendix~\ref{app:B-lift}, and we outline it here. Okamoto's transformation, applied to the solution attached to $\mathcal D_\varepsilon$, yields a solution of the first chart, whose elliptic equation has the single force $\frac18\wp'(z+\frac12;\frac\tau2)$ by Landen's identity. Since this force has period $\tau/2$, both lifts \eqref{eq:B-lifts} solve it. The sum of their densities splits into a common motion and a uniform relative motion; a genus-one theta addition formula shows that the kinetic square of the relative motion cancels the potential exactly, and theta duplication reduces the common square to the Manin density. Finally, matching the convergent Laurent germs of the reconstructed rational solutions with the Fredholm series at $L=0$ identifies the two lifts with $\mathcal D_+$ and $\mathcal D_-$ individually.

\subsection{The exact elliptic integral for the defect}\label{sec:B-elliptic-defect}
We obtain the elliptic representation of the compression factor by integrating the Manin density between the two corresponding moduli. The length-to-modulus relation is the one fixed in \eqref{eq:coordinates}. The exact ratio \eqref{eq:B-C-ratio} first gives
\begin{equation}\label{eq:B-C-log-ratio}
 \log\mathcal C(L;\xi)
 =\log\mathcal D_0\Bigl(\frac L2;\xi^2\Bigr)
 -\log\mathcal D_0\Bigl(\log\cosh\frac L2;\xi^2\Bigr).
\end{equation}
Their moduli are $\tau(L/2)$ and $\tau(L)/2$, respectively, by \eqref{eq:B-endpoint-map}. Integrating \eqref{eq:B-W-density} for the same Manin solution therefore yields \eqref{eq:B-C-elliptic} below. The integration itself is the fundamental theorem of calculus; the content of \eqref{eq:theorem-B-action} lies in its lower limit $\tau(L)/2$, which is the image under the isogeny of the operator length $\log\cosh\frac L2$ produced by the change of variables \eqref{eq:B-log-Mobius}--\eqref{eq:B-r-interval}:
\begin{equation}\label{eq:B-C-elliptic}
 \log \mathcal C(L;\xi)=\int_{\tau(L)/2}^{\tau(L/2)}
 \frac12\left(\dot Z(\tau;\xi^2)+
 \frac{\partial_Z\log\vartheta_3(Z(\tau;\xi^2);\tau)}{2\ii\pi}\right)^2
 \,2\ii\pi\,\dd\tau.
\end{equation}
\begin{remark}[Hyperbolic form]
In the hyperbolic variables $T=-\ii\pi\tau/2$ and $Y=\ii\pi(Z-\omega_2)$, both real along the Manin solution, the integral \eqref{eq:B-C-elliptic} becomes
\begin{equation}\label{eq:B-C-hyperbolic}
 \log\mathcal C(L;\xi)=-\int_{T(L)/2}^{T(L/2)}
 \frac12\bigl(Y'+1-\Psi(Y(T),T)\bigr)^2\,\dd T,
\end{equation}
with
\begin{equation}\label{eq:B-Psi}
 \Psi(Y,T)=\partial_Y\log\vartheta_1\Bigl(\frac{Y}{\ii\pi};\frac{2\ii T}{\pi}\Bigr)=\sum_{n\in\mathbb Z}\coth(Y+2nT),
\end{equation}
where $T(\ell)=-\ii\pi\tau(\ell)/2$, the prime denotes $\dd/\dd T$, and the sum is taken symmetrically. Since $T(L/2)>T(L)/2$ by \eqref{eq:B-endpoint-map}, the sign $\mathcal C\le1$ of Lemma~\ref{lem:B-compression} is manifest. The shift $\Psi(Y+2T,T)=\Psi(Y,T)+2$ shows that the bracket is invariant under a lattice period, which adds $2$ to $Y'$. Since $\tau=2\ii T/\pi$, modular inversion $\tau\mapsto-1/\tau$ reads $T\mapsto\pi^2/(4T)$; it exchanges the sum over images, efficient at large $T$, with its Fourier dual, efficient at small $T$.
\end{remark}

\begin{proof}[Proof of Theorem~B]
The product identity \eqref{eq:theorem-B-product} is \eqref{eq:B-factorization}. Its elliptic counterpart follows from the density reduction \eqref{eq:B-density-reduction} and Proposition~\ref{prop:B-Landen-lift}. The representation of the compression factor is Lemma~\ref{lem:B-compression} together with \eqref{eq:B-C-elliptic}, and its constants are \eqref{eq:B-A-add}--\eqref{eq:B-C-limit}.
\end{proof}

\begin{remark}[Complementary exponents]\label{rem:B-complementary}
For $\mu\ne\tfrac12$ the symbol identity $\sigma_{\mu,\nu}(k)\,\sigma_{1-\mu,1-\nu}(k)=\sigma_{1-2\mu,1-2\nu}(2k)$ persists, the second factor carrying a negative coupling since $1-\nu<1-\mu$. The determinant factorization, however, does not extend with the same length map. Since $\partial_L\log D|_{L=0}$ is minus the kernel at the origin, the two densities $\varrho_{\mu,\nu}=\mu\frac{\cos(\pi\mu)-\cos(\pi\nu)}{\pi\sin(\pi\mu)}$ and $\varrho_{1-\mu,1-\nu}=-\frac{1-\mu}{\mu}\varrho_{\mu,\nu}$, the latter negative, add up to
\begin{equation}\label{eq:B-generic-short-obstruction}
 \left.\partial_L\log\bigl(D_{\mu,\nu}D_{1-\mu,1-\nu}\bigr)\right|_{L=0}
 =-\frac{(2\mu-1)\bigl(\cos(\pi\mu)-\cos(\pi\nu)\bigr)}{\pi\sin(\pi\mu)},
\end{equation}
which is nonzero in general, whereas a determinant evaluated at $\log\cosh(L/2)=O(L^2)$ has zero first derivative. The convolution square \eqref{eq:B-Carleman-square} is specific to $\mu=\tfrac12$.
\end{remark}

\section{The Widom corner and the Markovian limit}\label{sec:C}
We now turn to the proof of Theorem~C. Its difficulty is made visible by the connection formula \eqref{eq:BC-intro}, which, in the hyperbolic variables $T=-\ii\pi\tau/2$ and $Y=\ii\pi(z-\omega_2)$ of \eqref{eq:intro-hyperbolic-variables}, takes the transparent form
\begin{equation}\label{eq:C-connection}
 Y(T)=(1-\nu)T+\ii\pi b_{\mu,\nu}+o(1),\qquad T\to\infty.
\end{equation}
At fixed $\nu<1$, the trajectory is asymptotically linear, with slope $1-\nu$. At $\nu=1$, the slope vanishes and, heuristically, $e^{Y}$ grows linearly in $L$; this is the origin of the factor $L$ in Widom's double-zero formula \eqref{eq:C-Widom}. The limits $\nu\to1$ and $T\to\infty$ therefore do not commute: they must be taken jointly, with $(1-\nu)T$ fixed. In the Widom corner \eqref{eq:C-scale}, $\mu\to1$ as well, with $\rho$ and $\ell$ fixed, so that $(1-\nu)L=\rho\ell$. The hyperbolic variables are designed for this double scaling.

In these variables, the collision of the elliptic trajectory with the half-period $\omega_2$ sits at the origin, and the motion is governed by a single Pöschl--Teller well, up to exponentially small images.

The next difficulty is a time offset. The elliptic trajectory and its autonomous limit both increase, with the same asymptotic velocity $1-\nu$: when do they pass through the same position? At infinity both asymptotes are known, the connection data on one side and the Pöschl--Teller travel time on the other, so that the offset can be computed there.

That the offset can be followed from infinity is not obvious: the transcendental connection data of Borodin--Okounkov must persist in the autonomous limit, and they do, through the explicit Pöschl--Teller travel time. A uniform estimate then transports the offset down to the lengths of the corner. The rescaled kernel converges, and its Fredholm determinant is read off from the limiting trajectory: in the corner, persistence becomes Markovian. At fixed $\mu$, the same estimate yields the passage from Borodin--Okounkov to Widom; in this particular case, the argument recovers, and makes explicit, Widom's asymptotic formula, whose general proof is considerably more involved.

\subsection{The hyperbolic equation}\label{sec:C-hyperbolic}
The hyperbolic variables \eqref{eq:intro-hyperbolic-variables}, already used for the compression factor in \eqref{eq:B-C-hyperbolic}, are now the basic tool. We derive the equation of motion in these variables and bound the contribution of the images (Lemma~\ref{lem:C-hyperbolic}); Proposition~\ref{prop:C-concavity} then gives the concavity of the potential. On the branch fixed in Section~\ref{sec:connection}, \eqref{eq:intro-hyperbolic-range} reads
\begin{equation}\label{eq:C-rY}
 0<Y<T.
\end{equation}
Primes on $Y=Y(T;\mu,\nu)$ denote differentiation in $T$; thus $Y''=-4\ii\ddot z/\pi$. As $L\to\infty$, with $\tau=2\ii T/\pi$, the theta series in \eqref{eq:intro-modulus-chain} admit the equivalents $\vartheta_2(0;\tau)\sim2e^{-T/2}$ and $\vartheta_3(0;\tau)\sim1$. Hence $e^{-2L}=16e^{-2T}\bigl(1+O(e^{-2T})\bigr)$, and inverting \eqref{eq:intro-modulus-chain} asymptotically one obtains
\begin{equation}\label{eq:C-rL}
 T(L)=L+\log4+O(e^{-2L}).
\end{equation}
The potential $V(Y,T)$ of \eqref{eq:intro-hyperbolic-V} contains, as its term $n=0$, the autonomous Pöschl--Teller potential $V_0(Y)$ of \eqref{eq:intro-PT}. Along the solution, we measure the contribution of the remaining images by the deviation from the autonomous force,
\begin{equation}\label{eq:C-deviation}
 \mathcal E(T)\ce Y''(T)+V_0'\bigl(Y(T)\bigr).
\end{equation}

\begin{lemma}[Hyperbolic form]\label{lem:C-hyperbolic}
On the branch $0<Y<T$, the elliptic equation \eqref{eq:elliptic-equation} reads
\begin{equation}\label{eq:C-hyperbolic-equation}
 \begin{gathered}
 Y''=-V'(Y,T),\qquad V'(Y,T)\ce\partial_YV(Y,T),\\
 \text{where}\quad
 V(Y,T)=\frac{\mu^2}{2}\sum_{n\in\mathbb Z}\sech^2(Y-nT)-\frac12\sum_{n\in\mathbb Z}\csch^2(Y-2nT).
 \end{gathered}
\end{equation}
For every $T$ such that $T-Y(T)\ge1$, and uniformly in $0\le\mu\le1$,
\begin{equation}\label{eq:C-force}
 |\mathcal E(T)|\le\frac{4}{1-e^{-2}}\,e^{-2(T-Y(T))}.
\end{equation}
\end{lemma}

\begin{proof}
The lattice series $\wp'(z;\tau)=-2\sum_{m,n\in\mathbb Z}(z-m-n\tau)^{-3}$ converges absolutely. Summation over the real period first, using $\sum_{m}(w-m)^{-3}=\pi^3\cot(\pi w)\csc^2(\pi w)$, gives the cosecant expansion
\begin{equation}\label{eq:C-mod}
 \wp'(z;\tau)=-2\pi^3\sum_{n\in\mathbb Z}\cot\bigl(\pi(z+n\tau)\bigr)\csc^2\bigl(\pi(z+n\tau)\bigr).
\end{equation}
For the first force in \eqref{eq:elliptic-equation}, insert $z=\tfrac12+\ii(T-Y)/\pi$ and use the period $\tau/2$. For the second, periodicity replaces $z+\omega_2$ by $z-\omega_2=-\ii Y/\pi$. With $\cot(\tfrac\pi2+\ii x)=-\ii\tanh x$ and $\cot(\ii x)=-\ii\coth x$, reindexing gives
\begin{equation}\label{eq:C-images}
 \begin{aligned}
 \wp'(z;\tfrac\tau2)
 &=-2\ii\pi^3\sum_{n\in\mathbb Z}\tanh(Y-nT)\sech^2(Y-nT),\\
 \wp'(z+\omega_2;\tau)
 &=2\ii\pi^3\sum_{n\in\mathbb Z}\coth(Y-2nT)\csch^2(Y-2nT),
 \end{aligned}
\end{equation}
and $Y''=-4\ii\ddot z/\pi$ turns \eqref{eq:elliptic-equation} into \eqref{eq:C-hyperbolic-equation}.

For the bound, define momentarily the odd functions $f(x)=\tanh x\sech^2x$ and $g(x)=\coth x\csch^2x$, so that $\mathcal E=V_0'(Y)-V'(Y,T)=\mu^2A-B$ with
\[
 A=\sum_{n\ge1}\bigl(f(nT+Y)-f(nT-Y)\bigr),\qquad
 B=\sum_{n\ge1}\bigl(g(2nT+Y)-g(2nT-Y)\bigr).
\]
The images $n$ and $-n$ have been paired. The pairing is not needed for convergence; it exhibits the sign of each pair, which yields the constant. For $n\ge1$, the distances satisfy $nT+Y>nT-Y\ge T-Y\ge1$. Since $f$ decreases on $[\operatorname{arctanh}(1/\sqrt3),\infty)$, which contains $[1,\infty)$ because $\operatorname{arctanh}(1/\sqrt3)=\frac12\log(2+\sqrt3)\approx0.66$, each bracket in $A$ is negative and bounded in modulus by $f(nT-Y)\le4e^{-2(nT-Y)}$. As $nT-Y=(T-Y)+(n-1)T$ and $T\ge1$, the geometric series gives $-A\le4e^{-2(T-Y)}/(1-e^{-2})$. Likewise, $g$ decreases on $(0,\infty)$, so that $B\le0$, and $g(x)\le9e^{-3x}$ for $x\ge2$ gives a bound for $-B$ smaller by more than an order of magnitude. Since $A$ and $B$ are both nonpositive and $0\le\mu^2\le1$, $|\mu^2A-B|\le\max(-A,-B)$, which proves \eqref{eq:C-force}.
\end{proof}

The expansion \eqref{eq:C-mod} is adapted to large $T$. The concavity of the trajectory, by contrast, holds for every $T>0$ and requires neither the image expansion nor modular inversion: it follows from the sign of the forces on the segment $(\omega_1,\omega_2)$.

\begin{proposition}[Concavity]\label{prop:C-concavity}
Let $0<\mu<\nu<1$, and let $T$ and $Y$ be defined by \eqref{eq:C-rY} on the branch $0<Y(T)<T$. Then, for every $T>0$,
\begin{equation}\label{eq:C-concavity}
 Y''(T)<0,\qquad
 0<1-\nu<Y'(T)<\frac{Y(T)}{T}<1.
\end{equation}
\end{proposition}
\begin{proof}
The bounds $0<1-\nu$ and $Y/T<1$ are given by the range and the branch.
Abbreviate here $P(Y)\ce\wp(z-\omega_2;\tau)=\wp(-\ii Y/\pi;\tau)$. As $Y$ increases from $0$ to $T$, $z-\omega_2$ runs from the pole at $0$ to the half-period $-\tau/2$; along this segment $P$ is real and increases from $-\infty$ to $e_3$, since $\wp'$ has no zero before the half-period. The modulus $\tau/2$ of the first force in \eqref{eq:elliptic-equation} comes from Landen's isogeny; the identity \eqref{eq:landen-differentiated} splits this force into two forces of modulus $\tau$, which are attached, relative to $z-\omega_2$, to the half-periods $\omega_2$ and $\omega_1$ (the latter because $\omega_2+\omega_3\equiv\omega_1$ modulo $\Lambda_\tau$). The potential is therefore a weighted sum of three Weierstrass functions of the same modulus, and the addition formula $\wp(w+\omega_k)=e_k+(e_k-e_i)(e_k-e_j)/(\wp(w)-e_k)$ \cite[(23.10.1)]{DLMF} reduces it to the single real function $P$:
\begin{equation}\label{eq:C-QP}
 2\pi^2\,V(Y,T)=Q\bigl(P(Y)\bigr)+c(T),\qquad
 Q(p)=p+\mu^2(e_1-e_2)\left(\frac{e_1-e_3}{p-e_1}-\frac{e_2-e_3}{p-e_2}\right),
\end{equation}
with $c(T)$ independent of $Y$. Hence $Y''=-Q'(P)\,P'(Y)/(2\pi^2)$.
\par\smallskip\noindent\emph{Proof of $Y''<0$.} We have $P'>0$, and, for $p<e_3$, $e_1-p>e_1-e_3$ gives
$Q'(p)>1-\mu^2(e_1-e_2)(e_1-e_3)/(p-e_1)^2>1-\mu^2(e_1-e_2)/(e_1-e_3)>1-\mu^2>0$.
\par\smallskip\noindent\emph{Proof of $1-\nu<Y'$.} By \eqref{eq:C-connection}, $Y(T)=(1-\nu)T+O(1)$. By concavity, the backward and forward unit secants bound $Y'(T)$ from above and below, and both slopes tend to $1-\nu$; hence $Y'$ decreases strictly to $1-\nu$.
\par\smallskip\noindent\emph{Proof of $Y'<Y/T$.} The range $0<Y<T$ gives $Y(0)=0$ by continuity, and strict concavity puts $Y'(T)$ below the slope $Y(T)/T$ of the secant from the origin.
\end{proof}

\subsection{The limiting trajectory}
The elliptic trajectory is compared with its autonomous limit through the times at which both pass through the same position. The central estimate is Lemma~\ref{lem:C-phase}.

\subsubsection{The autonomous energy and travel time}
The autonomous part of \eqref{eq:C-hyperbolic-equation}, $Y_0''=-V_0'(Y_0)$, is the autonomous case $\gamma=\delta=0$ of the hyperbolic $P_{\mathrm V}$ equation \cite[(7.6)]{ZZ}, with $(\alpha,\beta)=(\tfrac12,-\tfrac{\mu^2}2)$. Its energy is conserved. Evaluated along the elliptic trajectory, the same expression defines the \emph{autonomous energy along the elliptic trajectory},
\begin{equation}\label{eq:C-autenergy}
 E_0(T)\ce\frac12\,Y'(T)^2+V_0(Y(T)),
\end{equation}
with $V_0$ given by \eqref{eq:intro-PT}. By \eqref{eq:C-deviation}, $E_0'(T)=Y'(T)\,\mathcal E(T)$. By Proposition~\ref{prop:C-concavity}, $Y'(T)\to1-\nu$, and $Y(T)\ge(1-\nu)T\to\infty$ gives $V_0(Y(T))\to0$. Hence
\begin{equation}\label{eq:C-Enu}
 E_\nu\ce\lim_{T\to\infty}E_0(T)=\frac{(1-\nu)^2}{2}.
\end{equation}
This is the energy of the autonomous trajectory with which the elliptic one is matched at infinity. The matching fixes this energy, and leaves free only a time origin: the offset $\Omega_{\mu,\nu}$ of \eqref{eq:C-phase-definition} below.
Integrating $E_0'=Y'\mathcal E$ from $T$ to infinity gives $E_0(T)=E_\nu-\int_T^\infty Y'(v)\,\mathcal E(v)\,\dd v$, that is,
\begin{equation}\label{eq:C-energy}
 (Y')^2=(1-\nu)^2+\csch^2Y-\mu^2\sech^2Y
 -2\int_T^\infty Y'(v)\,\mathcal E(v)\,\dd v.
\end{equation}
As for the potential term, the purely algebraic identity $\csch^2Y-\sech^2Y=4\csch^2(2Y)$ splits it as
\begin{equation}\label{eq:C-split}
 \csch^2Y-\mu^2\sech^2Y
 =(1-\mu^2)\sech^2Y+4\csch^2(2Y).
\end{equation}
This elementary rewriting makes the two terms on the right of the same magnitude when $e^{-2Y}$ is of order $1-\mu$; the estimates below establish this scale along the solution.

Let $Y_0$ be the increasing autonomous trajectory of energy $E_\nu$ that starts from the collision at the origin, $Y_0(0)=0$. Energy conservation gives $Y_0'=\sqrt{2(E_\nu-V_0(Y_0))}$, so that $Y_0$ reaches the position $Y$ at the time
\begin{equation}\label{eq:C-T}
 \mathcal T_{\mu,\nu}(Y)\ce
 \int_0^Y\frac{\dd y}{\sqrt{2(E_\nu-V_0(y))}},
\end{equation}
the integral converging at zero since its integrand is asymptotic to $y$ there. Both trajectories increase, so that $Y_0$ reaches the elliptic position $Y(T)$ at the single time $\mathcal T_{\mu,\nu}(Y(T))$. Its delay is the (dimensionless) \emph{time offset}
\begin{equation}\label{eq:C-phase-definition}
 \Omega_{\mu,\nu}(T)\ce\mathcal T_{\mu,\nu}(Y(T))-T,\qquad\text{that is,}\quad
 Y_0\bigl(T+\Omega_{\mu,\nu}(T)\bigr)=Y(T),
\end{equation}
and we set $\Omega_{\mu,\nu}^{\infty}\ce\lim_{T\to\infty}\Omega_{\mu,\nu}(T)$. Since $T=L+\log4+O(e^{-2L})$ by \eqref{eq:C-rL}, the time of the hyperbolic motion is, up to a constant, the length of the interval: the time offset is also a shift in length, and it enters the corner variables in this form.

\subsubsection{The time offset at infinity}
The substitution $x=\sinh^2 y$ turns \eqref{eq:C-T} into
\begin{equation}\label{eq:C-T-algebraic}
 \mathcal T_{\mu,\nu}(Y)=\int_0^{\sinh^2 Y}
 \frac{\dd x}{
  2\sqrt{1+(1-\mu^2+(1-\nu)^2)x+(1-\nu)^2x^2}}.
\end{equation}
This elementary integral is an inverse hyperbolic cosine; in logarithmic form,
\begin{equation}\label{eq:C-Tprimitive}
 \begin{aligned}
 \mathcal T_{\mu,\nu}(Y)
 =\frac{1}{2(1-\nu)}\Bigl[\log\Bigl(&2(1-\nu)\sqrt{1+(1-\mu^2+(1-\nu)^2)x+(1-\nu)^2x^2}\\
 &\qquad+1-\mu^2+(1-\nu)^2+2(1-\nu)^2x\Bigr)\Bigr]_{x=0}^{x=\sinh^2Y}.
 \end{aligned}
\end{equation}
The argument of the logarithm is the derivative of the trinomial under the square root, plus $2(1-\nu)$ times its square root; its value at $x=0$ is $(2-\nu)^2-\mu^2$. As $Y\to\infty$, it is asymptotic to $(1-\nu)^2e^{2Y}$: the exponential gives the term $Y/(1-\nu)$, governed by the asymptotic velocity, and the constant retains only the two ends of the quadrature,
\[
 \mathcal T_{\mu,\nu}(Y)=\frac{Y}{1-\nu}+\frac{1}{2(1-\nu)}\log\frac{(1-\nu)^2}{(2-\nu)^2-\mu^2}+o(1).
\]
Substituting the connection formula \eqref{eq:C-connection} gives
\[
 \Omega_{\mu,\nu}^{\infty}=\frac{\ii\pi b_{\mu,\nu}}{1-\nu}
 +\frac{1}{2(1-\nu)}\log\frac{(1-\nu)^2}{(2-\nu)^2-\mu^2},
\]
and the elimination of $b_{\mu,\nu}$ by \eqref{eq:BC-intro}, with $-2A_{\mu,\nu}=\nu^2-\mu^2$, yields
\begin{equation}\label{eq:C-phase}
 \Omega_{\mu,\nu}^{\infty}+\log 4
 =\frac{1}{2(1-\nu)}
   \log\frac{\nu^2-\mu^2}{((2-\nu)^2-\mu^2)C_{\mu,\nu}}.
\end{equation}
The $\log 4$ on the left accounts for the factor $16^{1-\nu}$
in \eqref{eq:BC-intro}; by \eqref{eq:C-rL}, the left-hand side
is the limiting offset measured relative to $L$.

The Gamma recurrence applied to \cite[(D47)]{DC} gives
\begin{equation}\label{eq:C-gamma}
 \sqrt{C_{\mu,\nu}}=
 \frac{\Gamma(\nu)}{\Gamma(2-\nu)}
 \frac{\Gamma(1-\frac{\nu+\mu}{2})\Gamma(1-\frac{\nu-\mu}{2})}
      {\Gamma(\frac{\nu+\mu}{2})\Gamma(\frac{\nu-\mu}{2})}.
\end{equation}
At fixed $\mu<1$, this is analytic at $\nu=1$ with $C_{\mu,1}=1$,
so that the logarithm in \eqref{eq:C-phase} vanishes there.
Near the corner, only the two Gamma factors with small arguments, $\Gamma(1-\frac{\nu+\mu}2)$ and $\Gamma(\frac{\nu-\mu}2)$, are singular. Extracting their poles gives
\begin{equation}\label{eq:C-Cscale}
 \frac{1+\rho}{1-\rho}\sqrt{C_{\mu,\nu}}=\frac{\Gamma(\nu)}{\Gamma(2-\nu)}
 \frac{\Gamma(2-\frac{\nu+\mu}{2})\Gamma(1-\frac{\nu-\mu}{2})}
      {\Gamma(\frac{\nu+\mu}{2})\Gamma(1+\frac{\nu-\mu}{2})},
\end{equation}
where the right-hand side is analytic near $\mu=\nu=1$ and equals $1$ at $\nu=1$ for every $\mu$. Hence its logarithm is $O(1-\nu)$ uniformly near the corner, and likewise
\[
 \frac{\nu^2-\mu^2}{(2-\nu)^2-\mu^2}
 =\frac{1-\rho}{1+\rho}\,\frac{\mu+\nu}{2+\mu-\nu}
 =\frac{1-\rho}{1+\rho}\bigl(1+O(1-\nu)\bigr).
\]
Putting \eqref{eq:C-phase}, \eqref{eq:C-Cscale} and this ratio together gives
$\Omega_{\mu,\nu}^{\infty}+\log4=\operatorname{arctanh}(\rho)/(1-\nu)+O(1)$. Multiplication by $1-\mu=(1-\nu)/\rho$ yields the limit of the rescaled time offset,
\begin{equation}\label{eq:C-scaled-offset}
 (1-\mu)\Omega_{\mu,\nu}^{\infty}\longrightarrow
 \Omega_\rho=\frac{\operatorname{arctanh}\rho}{\rho},
 \qquad \Omega_0=1,
\end{equation}
uniformly for $\rho$ in compact subsets of $[0,1)$. The value $\Omega_0=1$ is not merely the continuous extension of $\operatorname{arctanh}(\rho)/\rho$: the same chain, run on the segment $\nu=1$ with the travel time \eqref{eq:C-edgeT} and the offset $c_\mu-2/(1-\mu^2)$ relative to $L$, gives $(1-\mu)c_\mu\to2$ and $2(1-\mu)/(1-\mu^2)\to1$, hence $\Omega_0=2-1=1$.

\subsubsection{Uniform control down to the corner scale}
Differentiating $Y_0\bigl(T+\Omega_{\mu,\nu}(T)\bigr)=Y(T)$ by the chain rule gives $Y_0'\bigl(T+\Omega_{\mu,\nu}(T)\bigr)\,\bigl(1+\Omega_{\mu,\nu}'(T)\bigr)=Y'(T)$. At the time $T+\Omega_{\mu,\nu}(T)$, the autonomous trajectory is at the position $Y(T)$, where energy conservation gives its velocity. Hence
\begin{equation}\label{eq:C-phase-drift}
 1+\Omega_{\mu,\nu}'(T)
 =\frac{Y'(T)}{\sqrt{2(E_\nu-V_0(Y(T)))}}:
\end{equation}
the numerator is the elliptic velocity at the time $T$, and the denominator is the autonomous velocity when $Y_0$ passes through the same position. The energy identity \eqref{eq:C-energy} controls the difference of their squares through the work of the deviation $\mathcal E$. The following technical lemma transports the time offset from infinity down to the corner scale, uniformly.

\begin{lemma}[Uniform control of the time offset]\label{lem:C-phase}
Fix $0<\varepsilon<1/3$. For each fixed $0<\mu<1$, there is a
threshold $T_\varepsilon$, independent of $\nu$, such that, for $\nu<1$
sufficiently close to $1$ and $T\ge T_\varepsilon$,
\begin{equation}\label{eq:C-Tbound}
 |\Omega_{\mu,\nu}'(T)|\le C e^{-(2-6\varepsilon)T}.
\end{equation}
In the corner scaling \eqref{eq:C-scale}, the same estimate holds as $\mu\uparrow1$,
uniformly for $(1-\mu)T$ bounded away from zero and $\rho$
bounded away from one. In both regimes, integration gives
\begin{equation}\label{eq:C-phase-transport}
 \Omega_{\mu,\nu}(T)-\Omega_{\mu,\nu}^{\infty}
 =-\int_T^\infty \Omega_{\mu,\nu}'(v)\,\dd v
 =O\bigl(e^{-(2-6\varepsilon)T}\bigr),
\end{equation}
with the same uniformity.
\end{lemma}

The proof is given in Appendix~\ref{app:C-uniform}.

\subsubsection{The limiting trajectory and its initial value}
Lemma~\ref{lem:C-phase} controls the variation of the time offset between
infinity and the corner scale. Since $(1-\mu)T\to\ell$ by \eqref{eq:C-rL},
equations \eqref{eq:C-scaled-offset} and \eqref{eq:C-phase-transport}
give
\begin{equation}\label{eq:C-rescaled-clock}
 (1-\mu)\,\mathcal T_{\mu,\nu}(Y(T))
 =(1-\mu)T+(1-\mu)\Omega_{\mu,\nu}(T)
 \longrightarrow \ell+\Omega_\rho.
\end{equation}

To recover the position from this travel time, multiply
\eqref{eq:C-T-algebraic} by $1-\mu$ and rescale the integration
variable:
\begin{equation}
 (1-\mu)\,\mathcal T_{\mu,\nu}(Y(T))
 =\int_0^{(1-\mu)\sinh^2Y(T)}
 \frac{\dd x}{2\sqrt{1+\bigl(1+\mu+\rho^2(1-\mu)\bigr)x+\rho^2x^2}},
\end{equation}
where the upper limit is $X_{\mu,\nu}(L)+O(1-\mu)$.
The square root is at most $1+x$, so that the integral is at least
half the logarithm of one plus its upper limit. The upper limits
therefore stay bounded wherever the rescaled travel times do.
On bounded $x$ intervals, the integrands converge uniformly and
are bounded below by a positive constant. Inverting the quadratures
gives convergence uniformly for $\ell$ in compact subsets of
$(0,\infty)$ and $0<\rho<1$ bounded away from $1$. The limiting
trajectory is determined by
\begin{equation}\label{eq:C-scaledphase}
 \int_0^{X_\rho(\ell)}
 \frac{\dd x}{2\sqrt{1+2x+\rho^2x^2}}
 =\ell+\Omega_\rho.
\end{equation}

The initial value follows by extending \eqref{eq:C-scaledphase}
continuously to $\ell=0$. For $\rho>0$, the left-hand side of \eqref{eq:C-scaledphase} evaluates to
\[
 \int_0^{X}\frac{\dd x}{2\sqrt{1+2x+\rho^2x^2}}
 =\frac{1}{2\rho}\left(\operatorname{arcosh}\frac{1+\rho^2X}{\sqrt{1-\rho^2}}-\operatorname{arctanh}\rho\right),
\]
since $\operatorname{arcosh}\bigl((1-\rho^2)^{-1/2}\bigr)=\operatorname{arctanh}\rho$. With $\Omega_\rho=\operatorname{arctanh}(\rho)/\rho$, this gives
\begin{equation}\label{eq:C-arcosh}
 \operatorname{arcosh}
 \frac{1+\rho^2X_\rho(\ell)}{\sqrt{1-\rho^2}}
 =2\rho\ell+3\operatorname{arctanh}\rho.
\end{equation}
At $\ell=0$, the identity $e^{\operatorname{arctanh}\rho}=\sqrt{(1+\rho)/(1-\rho)}$ gives
\[
 \cosh(3\operatorname{arctanh}\rho)=\frac{(1+\rho)^3+(1-\rho)^3}{2(1-\rho^2)^{3/2}}=\frac{1+3\rho^2}{(1-\rho^2)^{3/2}},
\]
hence $X_\rho(0)=4/(1-\rho^2)$.
At $\rho=0$, the limiting quadrature with $\Omega_0=1$ gives
$\sqrt{1+2X_0(\ell)}=2\ell+3$, hence
$X_0(\ell)=2(\ell+1)(\ell+2)$.
Differentiating \eqref{eq:C-scaledphase} gives
$X_\rho'=2\sqrt{1+2X_\rho+\rho^2X_\rho^2}$; squaring and dividing by $4X_\rho^2$ yields the energy equation \eqref{eq:C-limitode}.

\subsection{Convergence of the rescaled operator}\label{sec:C-operator}

We first identify the limiting Fredholm problem. Dilation from
$[0,L]$ to $[0,\ell]$ preserves the determinant and allows us to
compare the Fourier multipliers on the same interval. Pointwise, the rescaled multiplier converges trivially to $(1-\rho^2)/(1+k^2)$; what matters is the convergence of the operators in trace norm, which requires a domination in $\mathrm L^1$. In the corner limit \eqref{eq:C-scale}, at fixed $\rho$, the rescaled kernel and its Wiener--Hopf multiplier converge pointwise:
\begin{equation}\label{eq:C-scaledmult}
 \begin{gathered}
 \frac{\xi}{1-\mu}\,K_\mu\!\left(\frac{x-y}{1-\mu}\right)
 \longrightarrow K_{\mathrm{Mik}}(x,y)=\frac{1-\rho^2}{2}\,e^{-|x-y|},\\
 1-\sigma_{\mu,\nu}((1-\mu)k)
 =\frac{\cos(\pi(1-\nu))-\cos(\pi(1-\mu))}
        {\cosh(\pi(1-\mu)k)-\cos(\pi(1-\mu))}
 \longrightarrow\frac{1-\rho^2}{1+k^2}.
 \end{gathered}
\end{equation}
The convergence of the multiplier is uniform in $\rho$ on compact
subsets of $[0,1)$ for each $k$.
The elementary bounds $\cosh x-1\ge x^2/2$ and $2x^2/\pi^2\le1-\cos x\le x^2/2$, for $|x|\le\pi$, bound the numerator above by a constant times
$(1-\mu)^2$ and the denominator below by a constant times
$(1-\mu)^2(1+k^2)$. Dominated convergence therefore gives convergence
in $\mathrm L^1(\mathbb R)$, uniformly in $\rho$ on these compacts.

It remains to prove the convergence of the rescaled operators in trace norm. On \(\mathrm{L}^2([0,\ell],\dd x)\), the kernel \(e^{\mathrm i k(x-y)}\) defines the  rank-one operator $f \mapsto e^{\ii k x} \int_0^\ell e^{- \ii k y}f(y) \dd y$, whose trace norm is therefore \(\|e^{\mathrm i k\cdot}\|^2=\ell\), the norm being that of $\mathrm L^2(0,\ell)$.
By Fourier inversion, the trace norm of the difference between the rescaled operator and its limit is bounded by
\[
\frac{\ell}{2\pi}\int_{\mathbb R}
\left|1-\sigma_{\mu,\nu}((1-\mu)k)
      -\frac{1-\rho^2}{1+k^2}\right|\,\mathrm dk.
\]
This tends to zero uniformly for bounded \(\ell\) and for $\rho$
in compact subsets of $[0,1)$. The same integral without the factor \(\ell\) bounds the uniform difference of the kernels. The limiting kernel in real space is therefore
 \be
 \frac{1}{2\pi}\int_{\mathbb R} e^{\ii k (x-y)} \frac{1-\rho^2}{1+k^2} \dd k=  \frac{1-\rho^2}{2}e^{-|x-y|}.
 \ee
By continuity of the Fredholm determinant in trace norm, \(D_{\mu,\nu}(\ell/(1-\mu))\) converges to \(\DM(\ell;\rho)= \det(\Id -K)\), where $K$
acts on $\mathrm{L}^2(0,\ell)$
with the limiting exponential kernel above.

Two values at $\ell=0$ serve as initial conditions in Section~\ref{sec:C-recon}. Since the Fredholm series begins as $1-\int_0^\ell K(x,x)\,\dd x+O(\ell^2)$,
\begin{equation}\label{eq:C-Mik-initial}
\DM(0;\rho)=1,
\qquad
\DM'(0;\rho)=-K(0,0)=-\frac{1-\rho^2}{2},
\end{equation}
where $'=\dd/\dd\ell$ and, the kernel being translation invariant, $K(x,x)=K(0,0)$. The truncation of a convolution operator has norm at most the supremum of its symbol, here $(1-\rho^2)/(1+k^2)\le1-\rho^2$. Hence $\opnorm{K}\le1-\rho^2<1$, which is Soshnikov's determinantal criterion $\opnorm{K}\le1$ \cite[Appendix~D]{DC} in strict form, and $\DM(\ell;\rho)>0$.

\subsection{The determinant from the limiting trajectory}
\label{sec:C-recon}

Section~\ref{sec:C-operator} identifies the limiting determinant $\DM$, but not its relation to the limiting trajectory $X_\rho$. This relation comes from the reconstruction formula \eqref{eq:intro-reconstruction}, which expresses the logarithmic derivative of the determinant through the position; we now pass to the limit in it. Since $D_{\mu,\nu}(L)=\mathcal D_\mu(L;\xi)$ with $\xi=\xi_\mu(\nu)$, the logarithmic derivative $\calH=(\log D_{\mu,\nu})'$, with here $'=\dd/\dd L$, is the function of Section~\ref{sec:connection}. The reconstruction
\eqref{eq:short-reconstruction} gives
\begin{equation}\label{eq:C-tau-ratio}
 \frac{\calH'}{2\calH}=\frac{t(t-1)}{q-t}
    =\frac{e_3-\wp(z-\omega_2;\tau)}{e_1-e_2}.
\end{equation}
The second equality follows by inserting \eqref{eq:coordinates} and
translating by $\omega_2$. Along the trajectory, the cosecant
expansion gives
\begin{equation}\label{eq:C-tau-image}
 \frac{e_3-\wp(z-\omega_2;\tau)}{e_1-e_2}
 =\csch^2Y\,\bigl(1+O(e^{-2T+2Y})\bigr),
\end{equation}
where the error is small for $Y\le\varepsilon T$ (Lemma~\ref{lem:C-phase}).
Indeed, the cosecant term for $n=0$ in $\wp$ is
$-\pi^2\csch^2Y$, the other position-dependent terms are
$O(e^{-4T+2Y})$, and the constant part cancels with that of $e_3$.
Here $e_3=-\pi^2/3+O(e^{-2T})$ and $e_1-e_2=\pi^2+O(e^{-2T})$.

Since $L=\ell/(1-\mu)$ by \eqref{eq:C-scale}, one has $\partial_\ell\log D_{\mu,\nu}=\calH/(1-\mu)$. We still denote by $\calH$ this $\ell$-logarithmic derivative, and by $\calH_\rho\ce\partial_\ell\log\DM$ that of the limiting determinant; the prime denotes differentiation with respect to $\ell$. Both $\calH$ and $\calH_\rho$ are strictly negative at positive lengths, since each is minus a resolvent kernel on the diagonal, as in \eqref{eq:Fredholm-log-concavity}. By \eqref{eq:C-tau-ratio}--\eqref{eq:C-tau-image}, $\calH'/(2\calH)$ tends to $1/X_\rho$, uniformly on compact subsets of $(0,\infty)$, since $(1-\mu)\sinh^2Y\to X_\rho$ and $Y=O(\log L)$ there.

The convergence of $\calH$ itself follows from that of the determinants. For $0<\ell_0<\ell_1<\ell$, writing $\calH(v)=\calH(\ell_1)\exp\int_{\ell_1}^v\calH'/\calH$ and integrating once more,
\begin{equation}\label{eq:C-slope-integral}
 \log D_{\mu,\nu}(\ell)-\log D_{\mu,\nu}(\ell_0)=\calH(\ell_1)\int_{\ell_0}^{\ell}\exp\Bigl(\int_{\ell_1}^{v}\frac{\calH'}{\calH}\Bigr)\dd v.
\end{equation}
The left-hand side converges by Section~\ref{sec:C-operator}, and the integral on the right converges to a positive limit; hence $\calH(\ell_1)$ converges, and so does $\calH$ on compact subsets, to $\calH_\rho$. In the limit,
\begin{equation}\label{eq:C-limiting-slope}
 \calH_\rho'=\frac{2\calH_\rho}{X_\rho},\qquad \calH_\rho(0)=-\frac{1-\rho^2}{2},
\end{equation}
the initial value following from the first derivative of the Fredholm
series at zero.

This linear equation is solved by a quadrature; the energy equation \eqref{eq:C-limitode} makes the quadrature explicit. Differentiating
$(X_\rho')^2=4(\rho^2X_\rho^2+2X_\rho+1)$ on the increasing branch
gives $X_\rho''=4(\rho^2X_\rho+1)$. Substitution in
\eqref{eq:C-limiting-slope} shows that
\begin{equation}\label{eq:C-slope-from-X}
 \calH_\rho=\frac{X_\rho'}{2X_\rho}-1-\frac{1}{X_\rho}.
\end{equation}
At zero the expression has the prescribed value since
$X_\rho(0)=4/(1-\rho^2)$. Integration and $\DM(0;\rho)=1$
give the quadrature \eqref{eq:C-Dquad}.

To evaluate the quadrature, the energy also gives
\begin{equation}\label{eq:C-pinney}
 (\sqrt{X_\rho})''=\rho^2\sqrt{X_\rho}
                       -\frac{1}{(\sqrt{X_\rho})^3}.
\end{equation}
Thus $\sqrt{X_\rho}\exp(-\int_0^\ell\dd v/X_\rho(v))$ solves
$f''=\rho^2f$. By \eqref{eq:C-Dquad}, $e^\ell\DM(\ell;\rho)$
solves the same equation, with value $1$ and derivative
$(1+\rho^2)/2$ at zero. This gives \eqref{eq:C-Dexplicit},
including the affine solution at $\rho=0$.

\subsection{The Borodin--Okounkov to Widom limit}

We now fix $\mu$ and let $\nu\uparrow1$, at all lengths $L\ge L_0$. This is the regime of the uniform estimate \eqref{eq:C-uniformD} below, from which Widom's formula \eqref{eq:C-Widom} follows. The two factors
$e^{B_{\mu,\nu}}$ and $1-C_{\mu,\nu}e^{-2(1-\nu)L}$ have
compensating singularities. To take their limit together, we
first obtain a uniform error for the regular Borodin--Okounkov
formula by comparing the two trajectories in the reconstruction
identity \eqref{eq:C-tau-ratio}.

\subsubsection{A uniform estimate for the regular determinant}
Comparing the elliptic trajectory with the autonomous one, shifted by the limiting offset, in the reconstruction identity gives, uniformly for $\nu<1$ sufficiently close to $1$ at fixed $\mu$,
\begin{equation}\label{eq:C-uniformD}
 \log D_{\mu,\nu}(L)
 = A_{\mu,\nu}L+B_{\mu,\nu}
   +\log\bigl(1-C_{\mu,\nu}e^{-2(1-\nu)L}\bigr)
   +O_\mu(e^{-3L/2}).
\end{equation}
The proof, which follows the two trajectories from infinity, is given in Appendix~\ref{app:C-uniform}.

\subsubsection{The limit on \texorpdfstring{$\nu=1$}{nu=1}}

The following corollary is a particular, fully explicit instance of Widom's general theorem for Wiener--Hopf symbols with a double zero at the origin \cite[Theorem~4]{Widom}, less widely used than its smooth counterpart.

Letting $\nu\uparrow1$ in \eqref{eq:C-uniformD}, uniformly in $L$, gives the following.
\begin{corollary}[Recovering Widom's double-zero asymptotics]
For $0<\mu<1$ fixed,
\begin{equation}\label{eq:C-Widom}
 \log D_{\mu,1}(L)=a_\mu L+\log(L+c_\mu)+b_\mu
                    +O_\mu(e^{-3L/2}),\qquad
 a_\mu=\frac{\mu^2-1}{2},
\end{equation}
where
\begin{align}
 c_\mu&=2\psi(1)-\psi\!\left(\frac{1+\mu}{2}\right)
                 -\psi\!\left(\frac{1-\mu}{2}\right),\\
 e^{b_\mu}
 &=2\lim_{\nu\uparrow1}(1-\nu)e^{B_{\mu,\nu}}=\frac{2\pi^2}{4^{\mu^2}}\,
   \frac{G^8(1/2)G(1-\mu)G(1+\mu)}
        {G^4(1-\mu/2)G^4(1+\mu/2)}.
 \label{eq:C-correctB}
\end{align}
In particular $\log D_{\mu,1}(L)=a_\mu L+\log L+b_\mu+O_\mu(L^{-1})$.
\end{corollary}

\begin{proof}
At fixed $\mu$, differentiation of \eqref{eq:C-gamma} gives
$C_{\mu,\nu}=1-2c_\mu(1-\nu)+O_\mu((1-\nu)^2)$. At fixed $L$,
\begin{equation}\label{eq:C-coalescence}
 \frac{1-C_{\mu,\nu}e^{-2(1-\nu)L}}{2(1-\nu)}
 \longrightarrow L+c_\mu.
\end{equation}
The Barnes limit follows from $G(v)\sim v$ and the duplication
formula \cite[\S5.17]{DLMF}. We group the two factors in
\eqref{eq:C-uniformD} before taking $\nu\uparrow1$. The uniform
error and continuity of the Fredholm determinant give
\eqref{eq:C-Widom}.
\end{proof}

At $\nu=1$, the limiting phase relative to $L$ is
$c_\mu-2/(1-\mu^2)$ by \eqref{eq:C-phase}. The primitive reduces to
\begin{equation}\label{eq:C-edgeT}
 \mathcal T_{\mu,1}(Y)=
 \frac{\sqrt{1+(1-\mu^2)\sinh^2Y}-1}{1-\mu^2}.
\end{equation}
Solving for $Y$ at large $L$ gives
\begin{equation}\label{eq:C-edgeY}
 e^{Y(T(L))}=2\sqrt{1-\mu^2}
 \left(L+c_\mu-\frac{1}{1-\mu^2}+O_\mu(L^{-1})\right).
\end{equation}
The pole of $\psi$ at zero gives $(1-\mu)c_\mu\to2$. In corner
units the shift in \eqref{eq:C-edgeY} thus tends to $3/2$,
in agreement with $\sqrt{1+2X_0}=2\ell+3$.

The affine factor in \eqref{eq:C-Widom} is the double-zero asymptotic of Widom \cite[Theorem 4]{Widom}, written in \cite[(D36)--(D39)]{DC}. In the Markovian limit, $(1-\mu)c_\mu\to2$ yields (twice) the shift $\ell+2$ of Mikaelyan's expression $e^{-\ell}(1+\ell/2)$.

At $\mu=1/2$, where $K_\mu$ is the sech kernel $K_{\mathrm{sech}}(x)=(2\pi)^{-1}\sech(x/2)$, the Barnes product in \eqref{eq:C-correctB} reduces, through the Glaisher--Kinkelin constant, to
\begin{equation}
 e^{b_{1/2}}=2\,\frac{e^{6\zeta'(-1)}}{2^{1/12}}\frac{\Gamma(3/4)}{\Gamma(1/4)}.
 \label{eq:C-sechcheck}
\end{equation}
This constant should not be confused with the constant amplitude of Fitzgerald, Tribe and Zaboronski \cite{FTZ}, evaluated through the limit of a Pfaffian determinant: the latter is the amplitude of the even determinant (the determinant of the even part of the sech kernel) alone, without logarithmic term \cite[(D39)]{DC}.

\begin{remark}[Numerical check]
A Nyström evaluation of the Fredholm determinant $D_{\mu,1}(L)$ by Gauss--Legendre quadrature \cite{Bornemann}, with the kernel
\[
 \xi K_\mu(x)\big|_{\nu=1}=\frac{1+\cos(\pi\mu)}{\pi\sin(\pi\mu)}\,\frac{\sinh(\mu x)}{\sinh x},
\]
confirms \eqref{eq:C-Widom} with the constants above. For $\mu\in\{0.2,0.5,0.8\}$ and $6\le L\le12$, the difference decays as $e^{-2L}$, with a nonzero coefficient; at $\mu=1/2$, it equals $3\cdot10^{-7}$ at $L=6$ and $2\cdot10^{-12}$ at $L=12$. The rate $e^{-3L/2}$ proved above is therefore not optimal. The observed rate is that of the next pole family $w=n+\frac{1+\nu}{2}$ of \eqref{eq:BO-Mellin-Barnes} at $\nu=1$; the poles attached to $\mu$ lie in the left half-plane and do not contribute. In particular, the exponent is independent of $\mu$, whereas the general bound $O(e^{-(1-\mu)L})$ of \cite[(D36)]{DC}, inherited from the exponential moments of the kernel, is not attained for this family.
\end{remark}

\subsection{The Robin spectrum}\label{sec:C-Robin}

The limiting exponential kernel is a Green kernel. Its determinant is therefore the spectral product of a Sturm--Liouville problem with Robin boundary conditions, whose factors are the values of the limiting symbol at the Robin frequencies. Through the Karhunen--Lo\`eve expansion, the same spectrum expresses the determinant as an exponential moment of a quadratic functional of the Ornstein--Uhlenbeck process.

For fixed $y\in(0,\ell)$, the function
$\tfrac12e^{-|x-y|}$ solves $(-\partial_x^2+1)f=0$ on either side
of $y$. It is continuous at $y$, and its derivative has jump $-1$
there. At the two ends it satisfies $f'(0)=f(0)$ and
$f'(\ell)=-f(\ell)$. It is therefore the kernel of the inverse of
$-\partial_x^2+1$ with these Robin conditions. On $\mathrm L^2(0,\ell)$, the Robin operator $-\partial_x^2$ is the self-adjoint operator associated with the closed quadratic form
\begin{equation}
 q(f)=\int_0^\ell |f'(x)|^2\,\dd x+|f(0)|^2+|f(\ell)|^2,\qquad f\in H^1(0,\ell);
\end{equation}
its boundary conditions are the natural ones, as integration by parts of $\langle-f'',f\rangle$ shows. Since $q$ is positive definite, all eigenvalues are positive.

For an eigenvalue $k^2$, $k>0$, the left boundary condition fixes
the eigenfunction up to scale to $\sin(kx+\arctan k)$. At the
right boundary, $k\ell+\arctan k$ equals $-\arctan k$ modulo
$\pi$. The frequencies therefore satisfy
\begin{equation}\label{eq:C-Robin-frequencies}
 k_n\ell+2\arctan k_n=n\pi,\qquad n=1,2,\ldots .
\end{equation}
The left-hand side increases strictly from zero to infinity, so
each positive integer gives exactly one frequency. It follows that
the eigenvalues of the limiting integral operator are
$(1-\rho^2)/(1+k_n^2)$, and
\begin{equation}\label{eq:C-Robin-product}
 \DM(\ell;\rho)=\prod_{n\ge1}\frac{k_n^2+\rho^2}{k_n^2+1}.
\end{equation}
Each factor is the limiting symbol $1-(1-\rho^2)/(1+k^2)$
at $k=k_n$. The product converges since $k_n\sim n\pi/\ell$.

To evaluate the product, we solve $f''=\rho^2 f$ with the left
Robin condition normalized by $f(0)=f'(0)=1$. The right boundary
residual is
\begin{equation}\label{eq:C-Robin-trace}
 f'(\ell)+f(\ell)
 =2\cosh(\rho\ell)+(1+\rho^2)\frac{\sinh(\rho\ell)}{\rho}.
\end{equation}
Its zeros occur exactly when $-\rho^2$ is a Robin eigenvalue.
Thus they are $\pm\ii k_n$, with multiplicity one, as also seen
from the strictly increasing phase in
\eqref{eq:C-Robin-frequencies}. The residual is even, entire of
exponential type, and nonzero at zero. Its Hadamard factorization
is a constant times $\prod_n(1+\rho^2/k_n^2)$, since pairing the
opposite zeros cancels the linear factors in the canonical
product and evenness removes the exponential of a linear term.
Dividing the residual by its value $2e^\ell$ at $\rho=1$ evaluates
\eqref{eq:C-Robin-product} and gives \eqref{eq:C-Dexplicit}.
At $\rho=0$, the residual is $\ell+2$. The same shift appears in
the small-frequency phase $k\ell+2\arctan k=k(\ell+2)+O(k^3)$.

The same spectrum gives a probabilistic representation. As expected from the elementary Sturm--Liouville solvability, the determinant is an exponential moment of a quadratic functional of a Markovian Gaussian process. Let $U$
be the stationary, unit-variance Ornstein--Uhlenbeck process with
covariance $e^{-|x-y|}$, that is, a standard Brownian motion observed at time $e^{2v}$ and rescaled by $e^{-v}$ (Lamperti's transformation). Its covariance operator on the interval
has eigenvalues $2/(1+k_n^2)$. As in the classical treatment of square-law detectors by Kac and Siegert \cite{KacSiegert}, and as for L\'evy's formula for the Brownian bridge \cite[Section~4.4]{BPY}, the Karhunen--Lo\`eve expansion
expresses $\int_0^\ell U_v^2\,\dd v$ as the sum of these
eigenvalues times independent squares of standard normal
variables; here the Robin spectrum and the Hadamard product play the roles of the Fourier frequencies and of Euler's product. Taking their exponential moments gives
\begin{equation}\label{eq:C-gaussian}
 \frac{1}{\sqrt{\DM(\ell;\rho)}}
 =\mathbb E\exp\!\left(\frac{1-\rho^2}{4}
                              \int_0^\ell U_v^2\,\dd v\right).
\end{equation}
This moment is finite also at $\rho=0$, since $k_1>0$ and
the covariance eigenvalues are summable. The same expansion underlies the proof of \cite[Theorem~2.1]{BrycDembo}, and the large-$\ell$ limit of \eqref{eq:C-gaussian}, $-\ell^{-1}\log\sqrt{\DM}\to(1-\rho)/2$, recovers their rate for the Ornstein--Uhlenbeck process \cite[Example~3.1]{BrycDembo}.

The limiting kernel $\frac{1-\rho^2}{2}e^{-|x-y|}$ is that of the determinantal point process studied by Macchi \cite{Macchi}. It is a stationary renewal process, with interval density $f(x)=\frac{1-\rho^2}{\rho}\,e^{-x}\sinh(\rho x)$, and, by Soshnikov \cite[Theorem~6]{Soshnikov}, the only translation-invariant determinantal point process on the line with independent spacings. The gap probability of a stationary renewal process with intensity $\frac{1-\rho^2}{2}$ is $\frac{1-\rho^2}{2}\int_\ell^\infty\int_s^\infty f(x)\,\dd x\,\dd s$; for this density, it coincides with \eqref{eq:C-Dexplicit}. This is the precise sense in which the corner is Markovian.

\section{Outlook}\label{sec:outlook}
For the two-parameter family of Wiener--Hopf determinants considered here, the elliptic Painlev\'e VI trajectory is explicit enough to carry information from $L=0$ to $L=\infty$ and back. The total action is a closed Gamma--Barnes expression (Theorem~A). For the two sech determinants, the quadratic identity of the symbols is preserved by truncation as Landen's isogeny, at the exact length $\log\cosh\frac L2$, and the compression factor is an elliptic integral (Theorem~B). In the Widom corner, the connection constants persist through the autonomous limit and fix the Markovian limiting trajectory (Theorem~C). In each case, the modular properties of the solution itself, and not only of its tau function, carry the argument.

A Fredholm determinant of the type studied here, with kernel exponent $\mu=1/3$, has recently appeared in the limit shape of uniformly random alternating sign matrices \cite{BuOb}. The identification rests on the elementary identity $\sinh3u=\sinh u\,(1+2\cosh2u)$, the Chebyshev relation of order three. Whether this relation extends to an elliptic isogeny of degree three, as the duplication underlying Section~\ref{sec:B} extends to the Landen isogeny, is an open question.

\appendix
\section{Elliptic conventions and identities}\label{app:elliptic}
We use the lattice $\Lambda_\tau=\mathbb Z+\tau\mathbb Z$ and the half-periods \eqref{eq:periods}, extended by $\omega_0=0$:
\[
 \omega_0=0,\qquad \omega_1=\tfrac12,\qquad \omega_2=\tfrac{1+\tau}2,\qquad \omega_3=\tfrac\tau2.
\] The identities below specialize the formulas in \cite[Appendix B]{ZZ}; the ordering $e_1>e_2>e_3$ on $\ii\mathbb R_+$ is retained throughout. Our functions satisfy $\vartheta_j(z;\tau)=\theta_j(\pi z\mid\tau)$ in DLMF notation; each spatial derivative of order $n$ therefore contributes a factor $\pi^n$. In this convention,
\begin{equation}\label{eq:theta-series}
\begin{aligned}
 \vartheta_1(z;\tau)&=-\ii\sum_{n\in\mathbb Z}(-1)^ne^{\ii\pi(n+1/2)^2\tau+2\ii\pi(n+1/2)z},&
 \vartheta_2(z;\tau)&=\sum_{n\in\mathbb Z}e^{\ii\pi(n+1/2)^2\tau+2\ii\pi(n+1/2)z},\\
 \vartheta_3(z;\tau)&=\sum_{n\in\mathbb Z}e^{\ii\pi n^2\tau+2\ii\pi nz},&
 \vartheta_4(z;\tau)&=\sum_{n\in\mathbb Z}(-1)^ne^{\ii\pi n^2\tau+2\ii\pi nz}.
\end{aligned}
\end{equation}
Each $\vartheta_j(\cdot;\tau)$ has a single zero in a period cell, at $\omega_{j-1}$.
The Weierstrass identities needed here are
\begin{equation}\label{eq:wp-identities}
\begin{gathered}
 \wp'(z;\tau)^2=4\prod_{j=1}^3\bigl(\wp(z;\tau)-e_j\bigr),\qquad
 e_1+e_2+e_3=0,\\
 \wp(z+\omega_j;\tau)=e_j+
 \frac{(e_j-e_k)(e_j-e_\ell)}{\wp(z;\tau)-e_j},\qquad\{j,k,\ell\}=\{1,2,3\}.
\end{gathered}
\end{equation}
Writing $\vartheta_j$ for $\vartheta_j(0;\tau)$,
\begin{equation}\label{eq:root-theta}
 e_1-e_2=\pi^2\vartheta_4^4,\qquad
 e_1-e_3=\pi^2\vartheta_3^4,\qquad
 e_2-e_3=\pi^2\vartheta_2^4.
\end{equation}
Dedekind's function is defined in \eqref{eq:eta-definition}. With derivatives in the period-one spatial variable, Jacobi's derivative identity is
\begin{equation}\label{eq:Jacobi-derivative-eta}
 \vartheta_1'(0;\tau)=2\pi\eta(\tau)^3
 =\pi\vartheta_2(0;\tau)\vartheta_3(0;\tau)\vartheta_4(0;\tau).
\end{equation}
See \cite[(20.4.2), (20.4.6)]{DLMF}.

The link between $\wp$ and the theta functions used in the proofs is given by the heat equation and the scalar normalization
\begin{equation}\label{eq:theta-heat}
\begin{gathered}
 2\ii\pi\partial_\tau\vartheta_j=\tfrac12\partial_z^2\vartheta_j,\\
 \tfrac12\wp(z+\omega_2;\tau)=-\tfrac12\partial_z^2\log\vartheta_3(z;\tau)
 +2\ii\pi\partial_\tau\log\eta(\tau).
\end{gathered}
\end{equation}

The change of origin used everywhere in this article is
\begin{equation}\label{eq:theta-shift-check}
 \vartheta_4(z-\tfrac12;\tau)=\vartheta_3(z;\tau),
\end{equation}
and correspondingly $\wp(z-\tfrac12+\omega_3)=\wp(z+\omega_2)$, since $\omega_3-\tfrac12\equiv\omega_2$ modulo $\Lambda_\tau$. Since $\Lambda_\tau$ has index two in $\Lambda_{\tau/2}$, the trace of $\wp(\cdot;\tau)$ over the two cosets is Landen's identity
\begin{equation}\label{eq:trace-Landen-appendix}
 \wp(z;\tau)+\wp(z+\omega_3;\tau)=\wp(z;\tau/2)+e_3(\tau).
\end{equation}
The scalar term must be retained for integrals over $\tau$; it disappears only upon differentiation with respect to $z$.
For our half-period convention, modular inversion gives
\begin{equation}\label{eq:S-half-period convention}
\begin{gathered}
 e_1(\tau)=\tau^{-2}e_3(-1/\tau),\quad
 e_2(\tau)=\tau^{-2}e_2(-1/\tau),\quad
 e_3(\tau)=\tau^{-2}e_1(-1/\tau),\\
 \vartheta_3(z;\tau)=(-\ii\tau)^{-1/2}e^{-\ii\pi z^2/\tau}
 \vartheta_3(z/\tau;-1/\tau),\qquad
 \eta(\tau)=(-\ii\tau)^{-1/2}\eta(-1/\tau).
\end{gathered}
\end{equation}
Branches of the square root are fixed continuously on $\ii\mathbb R_+$. Combining modular inversion with the half-period translation yields the equivalent form, which is used as $L\to0$ after converting $\tau$ to $L$ by \eqref{eq:intro-modulus-chain}:
\begin{equation}\label{eq:short-theta-appendix}
 \frac{\vartheta_3(z;\tau)}{\eta(\tau)}
 \sim2e^{-\ii\pi/(6\tau)-\ii\pi(z-1/2)^2/\tau}
 \cos\!\left(\frac{\pi(z-1/2)}\tau\right).
\end{equation}
The normalizations at the two ends, in the same coordinate, are
\begin{equation}\label{eq:endpoint-shift-audit}
\begin{split}
 z-\tfrac12&\sim\frac\tau\pi\sqrt{\xi K_\mu(0)L},\qquad \tau\to\ii0^+,\\
 z-\tfrac12&=\frac\nu2\tau+b_{\mu,\nu}+o(1),\qquad \tau\to\ii\infty,\\
 q-1&\sim-4e^{2\ii\pi z},\qquad \tau\to\ii\infty,\quad 0<\mu<\nu<1.
\end{split}
\end{equation}
The minus sign in the last line is $e^{2\ii\pi\omega_1}=-1$, the exponential of the added half-period $\omega_1=\tfrac12$. In particular,
\begin{equation}\label{eq:halfperiod-distance}
 z-\omega_2=\frac{\nu-1}{2}\tau+b_{\mu,\nu}+o(1)
\end{equation}
holds at fixed parameters in the range $0<\mu<\nu<1$. Section~\ref{sec:C} supplies the uniform estimate in the corner through the image expansion and the hyperbolic quadrature.

\section{Okamoto's transformation, Landen lift and branch matching}\label{app:B-lift}
This appendix proves Proposition~\ref{prop:B-Landen-lift}. We keep the notation of Section~\ref{sec:B-Okamoto}.

\subsection{Okamoto's transformation and the individual densities}
Fix $\varepsilon\in\{-1,+1\}$. The index refers to coupling $\varepsilon\xi$ and hence to $\mathcal D_\varepsilon$. Neumann expansion gives
\begin{equation}\label{eq:B-h-initial-data}
 \log\mathcal D_\varepsilon(L;\xi)
 =-\frac{\varepsilon\xi L}{2\pi}-\frac{\xi^2L^2}{8\pi^2}+O(L^3),\qquad
 h(t)=\frac{\varepsilon\xi}{4\pi}+\frac{\xi^2}{16\pi^2t}+O(t^{-2}).
\end{equation}
The two solutions satisfy the same equation and differ through these initial conditions for $h$. In each case $(p,q)$ below is the canonical pair of \eqref{eq:H}, even in $\mu$, with coefficients $[0,-\tfrac18,\tfrac18,0]$ and first Hamilton equation $2q(q-1)(q-t)p=t(t-1)q'(t)$. For each $\varepsilon$, the same map is applied to the solution attached to $\mathcal D_\varepsilon$:
\begin{align}
 p_\varepsilon&=p+\tfrac14\left(\frac1q+\frac1{q-1}\right),\label{eq:B-momentum-shift}\\
 q_\varepsilon&=q-\frac1{2p_\varepsilon}.\label{eq:B-Okamoto}
\end{align}
In terms of Okamoto's momentum $p_1$ of Section~\ref{sec:hamiltonian}, the shift \eqref{eq:B-momentum-shift} reads $p_\varepsilon=p_1+1/\bigl(2(q-1)\bigr)$; it fixes the signs of the exponents. The second relation is the reflection $q\mapsto q-1/(2p_\varepsilon)$.
By construction, the Hamiltonians evaluated on the corresponding equations of motion give the same $h(t)/\bigl(t(t-1)\bigr)$. We write $H(t)$ for the original evaluation and $H_\varepsilon(t)$ for the evaluation of $H_{\rm Ok}$ at $(p_\varepsilon(t),
q_\varepsilon(t))$, with coefficients $[1/8,0,0,3/8]$. Since the transformation does not depend on $t$, the two Hamiltonians coincide along corresponding solutions. The essential point is the exact difference of the action densities.
\begin{proposition}[Exact boundary term of Okamoto's transformation]\label{prop:B-Okamoto-boundary}
For both signs $\varepsilon=\pm1$, along corresponding solutions, with $\mu,\nu$ (equivalently $\mu,\xi$) held fixed,
\begin{equation}\label{eq:B-canonical-boundary}
\begin{aligned}
 &(pq'-H(t))\,\dd t-(p_\varepsilon q_\varepsilon'-H_\varepsilon(t))\,\dd t\\
 &\qquad=p\,\dd q-p_\varepsilon\,\dd q_\varepsilon
 =\dd\!\left(\tfrac12\log(q-q_\varepsilon)-\tfrac14\log(q(q-1))\right).
\end{aligned}
\end{equation}
all differentials being taken with respect to $t$. In particular, the transformation is canonical.
\end{proposition}
The explicit total derivative gives the boundary term needed in elliptic coordinates.
\begin{proof}
Indeed $p_\varepsilon\,\dd q_\varepsilon=p_\varepsilon\,\dd q+\tfrac12\dd\log p_\varepsilon$. Subtracting $p\,\dd q$ and using \eqref{eq:B-momentum-shift} gives the derivative in \eqref{eq:B-canonical-boundary}, since $q-q_\varepsilon=1/(2p_\varepsilon)$. The calculation is algebraic and contains no integration constant depending on the parameters.
\end{proof}

For the transformed Hamiltonian, the first Hamilton equation gives
\begin{equation}\label{eq:B-Hamilton-first}
 q_\varepsilon'=\frac{2q_\varepsilon(q_\varepsilon-1)(q_\varepsilon-t)}{t(t-1)}p_\varepsilon
 +\frac{q_\varepsilon(q_\varepsilon-1)}{2t(t-1)}.
\end{equation}
Eliminating its momentum gives
\begin{equation}\label{eq:B-eliminate-p}
 p_\varepsilon=\frac{t(t-1)q_\varepsilon'}{2q_\varepsilon(q_\varepsilon-1)(q_\varepsilon-t)}-\frac1{4(q_\varepsilon-t)},
\end{equation}
and hence the rational Fredholm density
\begin{equation}\label{eq:B-eliminate-momentum}
 \partial_t\log\mathcal D_\varepsilon
 =H_\varepsilon(t)
 =\frac{t(t-1)(q_\varepsilon')^2}{4q_\varepsilon(q_\varepsilon-1)(q_\varepsilon-t)}
 -\frac{q_\varepsilon(q_\varepsilon-1)}{16t(t-1)(q_\varepsilon-t)}.
\end{equation}
We uniformize $q_\varepsilon$ by $z_\varepsilon$ through \eqref{eq:coordinates}. By \eqref{eq:singularity-table}, the exponents $a=d=\tfrac12$ place the two forces at $\omega_1=\tfrac12$ and $\omega_2$. Landen's identity \eqref{eq:landen}, $\wp(w;\tau)+\wp(w+\omega_3;\tau)=\wp(w;\tfrac\tau2)+e_3(\tau)$, taken at $w=z+\omega_1$ and combined with $\omega_1+\omega_3=\omega_2$, gives
\begin{equation}\label{eq:B-Landen-shifted}
 \wp(z+\omega_1;\tau)+\wp(z+\omega_2;\tau)=\wp(z+\tfrac12;\tfrac\tau2)+e_3(\tau).
\end{equation}
The transformed Painlev\'e~VI solution $z_\varepsilon$ therefore satisfies
\begin{equation}\label{eq:B-Bonnet-elliptic}
 (2\ii\pi)^2\ddot z_\varepsilon
 =\tfrac18\bigl(\wp'(z_\varepsilon+\omega_1;\tau)+\wp'(z_\varepsilon+\omega_2;\tau)\bigr)
 =\tfrac18\wp'(z_\varepsilon+\tfrac12;\tfrac\tau2).
\end{equation}
Applying the chain rule along the solution $z=z_\varepsilon(\tau)$, with $\dot z=\dot z_\varepsilon(\tau)$ and $\partial_\tau q$ taken at fixed $z$, gives
\begin{equation}\label{eq:B-chain-rule}
 q_\varepsilon'(t)\,\dd t
 =\left.(\partial_zq\,\dot z+\partial_\tau q)\right|_{z=z_\varepsilon}\,\dd\tau.
\end{equation}
The uniformization depends explicitly on the modulus even at fixed position. Its partial derivatives satisfy, by \eqref{eq:ZZ-partial},
\begin{equation}\label{eq:B-convective-shift}
 2\ii\pi\,\partial_\tau q=\partial_zq\;\partial_z\log\vartheta_3.
\end{equation}
Substitution into the chain rule combines the velocity and the explicit modular dependence into $\dot z+(2\ii\pi)^{-1}\partial_z\log\vartheta_3$.
The remaining algebraic identities, at generic $z$ before evaluation at $z=z_\varepsilon$, are
\begin{align}
 (\partial_zq)^2&=-4(e_1-e_2)q(q-1)(q-t),\label{eq:B-potential-rational}\\
 (e_1-e_2)\frac{q(q-1)}{q-t}
 &=-\wp(z+\omega_1;\tau)-\wp(z+\omega_2;\tau)-e_3(\tau)\nonumber\\
 &=-\wp(z+\tfrac12;\tfrac\tau2)-2e_3(\tau),\label{eq:B-potential-scalar}
\end{align}
by \eqref{eq:B-Landen-shifted}. One constant $e_3$ comes from the rational potential and the other from Landen. Both are fixed algebraically before any integration in $\tau$.
Combining \eqref{eq:B-chain-rule}--\eqref{eq:B-potential-scalar} with the Jacobians \eqref{eq:Jacobians} in $H_\varepsilon(t)\,\dd t$ gives
\begin{equation}\label{eq:B-individual-density}
 \partial_\tau\log\mathcal D_\varepsilon
 =2\ii\pi\left.\left\{\frac12\left(\dot z+
 \frac{\partial_z\log\vartheta_3(z;\tau)}{2\ii\pi}\right)^2
 -\frac{\wp(z+\tfrac12;\tau/2)+2e_3(\tau)}{8(2\ii\pi)^2}\right\}\right|_{z=z_\varepsilon}.
\end{equation}

The canonical transformation also admits a direct elliptic description, which implements Manin's vertical coordinate, the momentum shifted by a logarithmic theta derivative; it is not needed here. The proof of the individual identities of Theorem~B below uses the rational transformation and the density \eqref{eq:B-individual-density}. As for the passage to elliptic coordinates in Section~\ref{sec:elliptic-action}, the boundary terms are carried by the generating functions, here the rational one \eqref{eq:B-canonical-boundary}.

\subsection{The two lifts and the density reduction}
\emph{Step (ii): the two lifts.} Let $\widetilde\tau=\tau(\log\cosh\frac L2)$ be the modulus attached to $\mathcal D_0(\log\cosh\frac L2;\xi^2)$, with lattice $\Lambda_{\widetilde\tau}$ and half-periods $\widetilde\omega_j$ defined as in \eqref{eq:periods}; by \eqref{eq:B-endpoint-map}, $\widetilde\tau=\tau/2$. Let $Z(\widetilde\tau;\xi^2)$ be the Manin solution encoded by $\mathcal D_0$ through \eqref{eq:intro-reconstruction} and selected by its small-length behaviour, as in \eqref{eq:B-Manin-data}. A dot on $Z$ denotes differentiation in its own argument $\widetilde\tau$; it satisfies \eqref{eq:B-W-ODE} and \eqref{eq:B-W-density}.
We now construct from $Z$ the two elliptic solutions associated with the determinants $\mathcal D_\pm$, that is, with the couplings $\pm\xi$ of $K_{\sech}$. Rescaling the time, $\widetilde\tau=\tau/2$, and shifting the position by $\pm\tau/4$ produce two solutions of the transformed equation \eqref{eq:B-Bonnet-elliptic}:
namely the lifts \eqref{eq:B-lifts}.
To verify this, the time change in \eqref{eq:B-W-ODE} gives
\begin{equation}\label{eq:B-lift-verification}
 (2\ii\pi)^2\frac{\dd^2}{\dd\tau^2}Z(\tau/2)
 =\frac18\wp'\!\left(Z(\tau/2)+\frac12+\frac\tau4;\frac\tau2\right).
\end{equation}
The affine terms $\pm\tau/4$ do not contribute to the second derivative. The first lift has precisely the argument $z_++\frac12$ in \eqref{eq:B-Bonnet-elliptic}; the second differs by the full period $\tau/2$ of the force. Thus both satisfy that equation, and
\begin{equation}\label{eq:B-affine-difference}
 z_+-z_-=\tau/2.
\end{equation}
This is a half-period of $\Lambda_\tau$ but a full period of $\Lambda_{\tau/2}$: the two positions $z_\pm$ form the fibre of the degree-two isogeny $\mathbb C/\Lambda_\tau\to\mathbb C/\Lambda_{\tau/2}$ over the single Manin position $Z(\tau/2)$.

\emph{Step (iii): relative motion.} We next add the two densities \eqref{eq:B-individual-density} and compare their sum with the Manin density. Set
\begin{equation}\label{eq:B-UV}
 u=\frac{z_++z_-}{2}=Z(\tau/2;\xi^2),\qquad
 v=\frac{z_+-z_-}{2}=\frac\tau4.
\end{equation}
The relative motion is uniform, $\dd v/\dd\tau=\frac14$. The elementary identity $\tfrac12\bigl((a+b)^2+(a-b)^2\bigr)=a^2+b^2$ gives
\begin{equation}\label{eq:B-sum-squares}
\begin{aligned}
 \frac12\sum_{\varepsilon=\pm1}
 \left(\frac{\dd z_\varepsilon}{\dd\tau}
 +\frac{\partial_z\log\vartheta_3(z_\varepsilon;\tau)}{2\ii\pi}\right)^2
 ={}&\left(\frac{\dd u}{\dd\tau}
 +\frac{\partial_u\log\bigl(\vartheta_3(u+v;\tau)\vartheta_3(u-v;\tau)\bigr)}{4\ii\pi}\right)^2\\
 &+\left(\frac{\dd v}{\dd\tau}
 +\frac{\partial_v\log\bigl(\vartheta_3(u+v;\tau)\vartheta_3(u-v;\tau)\bigr)}{4\ii\pi}\right)^2,
\end{aligned}
\end{equation}
the partial derivatives treating $u,v$ as independent before $v=\tau/4$ is substituted. To evaluate the second square, we use the addition formula in genus one \cite[(21.6.8)]{DLMF},
\begin{equation}\label{eq:B-theta-addition-UV}
 \vartheta_3(z_1;\tau)\vartheta_3(z_2;\tau)
 =\vartheta_3(z_1+z_2;2\tau)\vartheta_3(z_1-z_2;2\tau)
 +\vartheta_2(z_1+z_2;2\tau)\vartheta_2(z_1-z_2;2\tau),
\end{equation}
with $z_1=u+v$ and $z_2=u-v$. It yields
\begin{equation}\label{eq:B-relative-cancellation}
 \left(\frac14+
 \frac{\partial_v\log\bigl(\vartheta_3(u+v;\tau)\vartheta_3(u-v;\tau)\bigr)}{4\ii\pi}\right)^2_{v=\tau/4}
 =\frac{\wp(u+\tfrac12+\tfrac\tau4;\tfrac\tau2)+2e_3(\tau)}{4(2\ii\pi)^2}.
\end{equation}
The proof of \eqref{eq:B-relative-cancellation} is standard in the theory of elliptic functions: one compares poles and principal parts. Let $f(u)$ denote the expression in square brackets on the left-hand side, the derivative in $v$ being taken before the specialization $v=\tau/4$. It is even in $u$, periodic under $u\mapsto u+1$, and changes sign under $u\mapsto u+\tau/2$ by theta quasi-periodicity. Modulo $\Lambda_{\tau/2}$, its only pole is simple, at $P=\frac12+\frac\tau4$, with residue $1/(4\ii\pi)$. Evenness and antiperiodicity give $f(P-w)=-f(P+w)$, so that $f^2$ has no simple-pole term at $P$; $f^2$ and the Weierstrass term, which has the same double pole, therefore differ by a constant. At $u=\tau/4$, $f$ vanishes since $\partial_z\log\vartheta_3(\frac\tau2;\tau)=-\ii\pi$, while Landen's formula gives $\wp(\frac12;\frac\tau2)=-2e_3(\tau)$. Hence the constant is zero.

Since $\dd v/\dd\tau=\frac14$, \eqref{eq:B-relative-cancellation} evaluates the second square in \eqref{eq:B-sum-squares}. Also $z_+-z_-=\tau/2$ is a period of $\wp(\,\cdot\,;\tau/2)$, so the two potentials in \eqref{eq:B-individual-density} agree; their sum is the negative of \eqref{eq:B-relative-cancellation}. The kinetic square of the relative motion thus cancels the potential exactly, and only the first square remains.

\emph{Step (iv): duplication.} Specializing \eqref{eq:B-theta-addition-UV} at $v=\tau/4$, the arguments $z_1\pm z_2$ become $2u$ and $\tau/2$. The two theta constants of modulus $2\tau$ coincide,
\begin{equation}\label{eq:B-theta-constants-equal}
 \vartheta_3(\tfrac\tau2;2\tau)=\sum_{n\in\mathbb Z}e^{\ii\pi\tau(2n^2+n)}
 =\sum_{n\in\mathbb Z}e^{\ii\pi\tau(2n^2+3n+1)}=\vartheta_2(\tfrac\tau2;2\tau),
\end{equation}
since $n\mapsto-n-1$ maps the first exponent onto the second; their common value is $\frac12e^{-\ii\pi\tau/8}\vartheta_2(0;\frac\tau2)$. Together with $\vartheta_3(2u;2\tau)+\vartheta_2(2u;2\tau)=\vartheta_3(u;\frac\tau2)$ \cite[\S20.7(iii)]{DLMF}, this gives the product identity
\begin{equation}\label{eq:B-theta-product}
 \vartheta_3(u+\tfrac\tau4;\tau)\vartheta_3(u-\tfrac\tau4;\tau)
 =\tfrac12e^{-\ii\pi\tau/8}\vartheta_2(0;\tfrac\tau2)\vartheta_3(u;\tfrac\tau2).
\end{equation}
Differentiating \eqref{eq:B-theta-product} in $u$ reduces the first square in \eqref{eq:B-sum-squares} to
\begin{equation}\label{eq:B-common-square}
 \left(\frac{\dd u}{\dd\tau}
 +\frac{\partial_u\log\vartheta_3(u;\tau/2)}{4\ii\pi}\right)^2.
\end{equation}
Finally $u=Z(\widetilde\tau;\xi^2)$ with $\widetilde\tau=\tau/2$, so $\dd u/\dd\tau=\dot Z/2$. Restoring the measure $2\ii\pi\,\dd\tau$ gives
the Manin density \eqref{eq:B-density-reduction}
which is exactly the Manin density \eqref{eq:B-W-density}. This proves that the sum of the constructed densities is the Manin density. Their identification with the two individual Fredholm solutions, by matching the initial conditions $\pm\xi$, is established in Appendix~\ref{sec:B-branches}.

\subsection{Fredholm continuation and the local branch matching}\label{sec:B-branches}
We identify the elliptic solutions by reconstructing their rational coordinates near $L=0$ and comparing convergent Laurent series.
By Lemma~\ref{lem:B-positivity}, the two determinants are positive for real $|\xi|\le1$, and their logarithms continue analytically across $\xi=0$.

The change $\xi\mapsto-\xi$ exchanges the two Fredholm factors and sends $\nu(\xi)$ to $1-\nu(\xi)$. Consequently,
\begin{equation}\label{eq:B-signed-exponent}
 2\nu(\xi)-1=\frac2\pi\arcsin\xi,\quad\text{so that}\quad
 \cos\bigl(\pi(2\nu(\xi)-1)\bigr)=1-2\xi^2.
\end{equation}
The first quantity changes sign whereas the second is unchanged. The determinant $\mathcal D_0(L;\xi^2)$ therefore does not distinguish these two signs. To identify the two constructed elliptic solutions with $\mathcal D_+$ and $\mathcal D_-$ individually, we must compare their Fredholm initial conditions, as we now do.

\subsubsection{The connection problem and analytic local matching}\label{sec:B-matching}
The construction of Section~\ref{sec:B-isogeny} gives two candidate solutions of Painlev\'e~VI with coefficients $[\tfrac18,0,0,\tfrac38]$. Satisfying the same equation does not identify them with the solutions selected by $\mathcal D_+$ and $\mathcal D_-$: their local data, including the assignment of the two signs, must agree. We therefore reconstruct the Manin solution $Z$ near $L=0$ from $\mathcal D_0$, transport it by the isogeny to $z_\pm$, and compare the resulting convergent Laurent expansions of the rational positions with those reconstructed independently from the Fredholm series of $\mathcal D_\pm$. Local uniqueness in this analytic class then identifies each solution, and normalization at $L=0$ identifies each determinant. This is where modular inversion, announced in Section~\ref{sec:intro-results}, enters the proof of Theorem~B: it brings the elliptic functions near the cusp $L=0$ to a regime where a single term dominates, so that the rational-to-elliptic change of variables can be inverted explicitly. A related reconstruction of elliptic Painlev\'e~VI asymptotics appears in \cite[Appendix~B.3]{DGP}, following \cite{BDMGT}; here we must also track the logarithm of the Fredholm determinant, whose expansion supplies the rational initial data and fixes the assignment of the two elliptic solutions to the two Fredholm factors.

We use the natural length $\widetilde L$ of $\mathcal D_0$, so that $\widetilde\tau=\tau(\widetilde L)$ as in Step~(ii) of Section~\ref{sec:B-isogeny}. Only after constructing the local expansion do we substitute $\widetilde L=\log\cosh\frac L2$, which gives $\widetilde\tau=\tau(L)/2$. We substitute only at the end, so that the square root in $\widetilde L$ visibly becomes an analytic signed function of $L$.
After rescaling each finite-interval kernel to $[0,1]$, it is analytic in the complex length near zero. Its determinant equals one there, so its normalized logarithm is analytic as well. Rational reconstruction gives, for fixed $\xi\ne0$,
\begin{equation}\label{eq:B-qzero-short}
 q_0(t(\widetilde L))=\frac{\pi^2}{4\xi^2\widetilde L^2}\bigl(1+O(\widetilde L)\bigr).
\end{equation}
Here $q_0$ is the coordinate associated with $\mathcal D_0(\widetilde L;\xi^2)$. To invert its uniformization as $\widetilde L\to0$, we first recall the modular transformation of the elliptic functions.
The modular inversion $\widetilde\tau\mapsto-1/\widetilde\tau$, obtained by homogeneity and a change of period basis \cite[(23.10.17)]{DLMF}, gives
\begin{equation}\label{eq:B-modular-wp}
 \wp(z;\widetilde\tau)=\widetilde\tau^{-2}
 \wp\!\left(\frac z{\widetilde\tau};-\frac1{\widetilde\tau}\right).
\end{equation}
The change of period basis interchanges the half-period labels $1$ and $3$, while leaving $2$ unchanged:
\begin{equation}\label{eq:B-modular-half-periods}
 e_1(\widetilde\tau)=\widetilde\tau^{-2}e_3(-1/\widetilde\tau),\quad
 e_2(\widetilde\tau)=\widetilde\tau^{-2}e_2(-1/\widetilde\tau),\quad
 e_3(\widetilde\tau)=\widetilde\tau^{-2}e_1(-1/\widetilde\tau).
\end{equation}
Half-period addition first rewrites $q_0$ as $\bigl(\wp(Z-1/2;\widetilde\tau)-e_1(\widetilde\tau)\bigr)/\bigl(e_2(\widetilde\tau)-e_1(\widetilde\tau)\bigr)$. Inserting \eqref{eq:B-modular-wp} cancels the modular weights and yields
\begin{equation}\label{eq:B-modular-inverse}
 q_0(t(\widetilde L))=
 \frac{\wp\!\left(\frac{Z(\widetilde\tau)-1/2}{\widetilde\tau};-\frac1{\widetilde\tau}\right)-e_3(-1/\widetilde\tau)}
 {e_2(-1/\widetilde\tau)-e_3(-1/\widetilde\tau)}.
\end{equation}
At this dual cusp,
\begin{equation}\label{eq:B-dual-short}
 e^{-\ii\pi/\widetilde\tau}=\widetilde L/8+O(\widetilde L^3),\qquad
 e_2(-1/\widetilde\tau)-e_3(-1/\widetilde\tau)=2\pi^2\widetilde L+O(\widetilde L^3).
\end{equation}
The right-hand side of the equation for $\wp$ therefore diverges like $\pi^4/(2\xi^2\widetilde L)$. We invert locally near its pole at the origin, so that $(Z-1/2)/\widetilde\tau\to0$. This constructs a local inverse branch rather than presupposing an already normalized inverse-Weierstrass representative. The pole expansion $\wp(z)=z^{-2}+O(z^2)$ determines its square:
\begin{equation}\label{eq:B-root-square}
 \left(\frac{Z(\widetilde\tau)-1/2}{\widetilde\tau}\right)^2
 =\frac{2\xi^2\widetilde L}{\pi^4}\bigl(1+O(\widetilde L)\bigr).
\end{equation}
To justify a convergent series rather than a formal expansion, multiply \eqref{eq:B-modular-inverse} by this square and write the square as $\widetilde L$ times an unknown analytic function. The coefficient
\begin{equation}\label{eq:B-inverse-analytic-coefficient}
 \widetilde Lq_0(t(\widetilde L))
 \bigl(e_2(-1/\widetilde\tau)-e_3(-1/\widetilde\tau)\bigr)
 =\frac{\pi^4}{2\xi^2}+O(\widetilde L)
\end{equation}
has a nonzero limit. Evenness of $\wp$ makes its regular part analytic in that square; its dual nome is analytic in $\widetilde L$. The analytic implicit-function theorem therefore applies. The determinant fixes the square; the sign of its root remains to be assigned to the two Fredholm factors.
We choose the root with leading coefficient $\xi$; this is a convention, which the matching with the Fredholm reconstruction below assigns to $\mathcal D_+$. We then substitute $\widetilde L=\log\cosh\frac L2$. Since $\widetilde L=L^2/8+O(L^4)$, this gives
\begin{equation}\label{eq:B-signed-W-short}
\begin{aligned}
 \frac{Z(\tau(L)/2)-1/2}{\tau(L)/2}
 &=\frac{\xi}{\pi^2}\sqrt{2\log\cosh\frac L2}\,\bigl(1+O(L^2)\bigr)\\
 &=\frac{\xi L}{2\pi^2}+O(L^3).
\end{aligned}
\end{equation}
The square root is continued analytically by $\sqrt{2\log\cosh\frac L2}=\frac L2+O(L^3)$; neither $|L|$ nor $|\xi|$ is used. Thus this normalized displacement is analytic in $L$, and the convergent expansion may be differentiated term by term.
For the two constructed solutions, the same modular transformation gives
\begin{equation}\label{eq:B-Bonnet-modular}
 q_\varepsilon=
 \frac{\wp\!\left(\varepsilon/4+(Z-1/2)/\tau;-1/\tau\right)-e_3(-1/\tau)}
 {e_2(-1/\tau)-e_3(-1/\tau)},\qquad Z=Z(\tau/2),\quad \tau=\tau(L).
\end{equation}
Their arguments tend to $\varepsilon/4$, away from the poles. The numerator is consequently analytic in $L$, and the denominator has a simple zero. Hence $Lq_\varepsilon(L)$ is analytic at zero, not merely asymptotic to a constant. Expansion at small $L$, followed by the conversion through $t(L)=\frac12(1+\coth L)=\frac1{2L}+\frac12+\frac L6+O(L^3)$, yields
\begin{equation}\label{eq:B-constructed-short}
\begin{aligned}
 q_\varepsilon(t(L))&=\frac1L+\frac12-\frac{\varepsilon\xi}{2\pi}+O(L),\\
 q_\varepsilon(t)&=2t-\frac12-\frac{\varepsilon\xi}{2\pi}+O(t^{-1}).
\end{aligned}
\end{equation}
These are convergent Laurent series, also differentiable term by term. Since they converge, a solution in the class \eqref{eq:B-Laurent-class} is determined by its first free coefficient \eqref{eq:B-local-uniqueness}; matching this coefficient with the Fredholm data therefore identifies each constructed solution uniquely.
\begin{proof}[Proof of the constant term in \eqref{eq:B-constructed-short}]
At the dual cusp
\begin{equation}\label{eq:B-dual-wp-expansion}
 \wp(v;-1/\tau)-e_3(-1/\tau)
 =\frac{\pi^2}{\sin^2(\pi v)}+8\pi^2e^{-\ii\pi/\tau}+O(e^{-2\ii\pi/\tau}),
\end{equation}
while $e_2-e_3=16\pi^2e^{-\ii\pi/\tau}+O(e^{-3\ii\pi/\tau})$. Inserting $v=\varepsilon/4+\xi L/(4\pi^2)+O(L^3)$ and $e^{-\ii\pi/\tau}=L/8+O(L^3)$, we find the following. The numerator's displacement produces $-\varepsilon\xi/(2\pi)$ and its nome correction produces $\tfrac12$.
\end{proof}

\subsubsection{Matching and uniqueness}
We now compute the same Laurent data independently from the two Fredholm determinants. We compare these coefficients with those obtained directly from the Fredholm series, then prove uniqueness in the class of convergent Laurent series. The quadratic term of the kernel, $K_{\sech}(x)=(2\pi)^{-1}(1-x^2/8+O(x^4))$, gives, for the operator acting on $[0,L]$, as $L\to0$,
\begin{equation}\label{eq:B-trace-square-short}
 \Tr (K_L)^2=\frac{L^2}{4\pi^2}-\frac{L^4}{96\pi^2}+O(L^6),
\end{equation}
using $\int_0^L\int_0^L(x-y)^2\,\dd x\,\dd y=L^4/6$. The trace expansion therefore yields
\begin{equation}\label{eq:B-Fredholm-series}
\begin{split}
 \log \mathcal D_+(L;\xi)={}&-\frac{\xi L}{2\pi}-\frac{\xi^2L^2}{8\pi^2}
 -\frac{\xi^3L^3}{24\pi^3}\\
 &+\left(\frac{\xi^2}{192\pi^2}-\frac{\xi^4}{64\pi^4}\right)L^4+O(L^5).
\end{split}
\end{equation}
We reconstruct the rational solution associated with each determinant using again the bijective relation $t=t(L)$, at fixed parameters. Expressed in terms of $L$, the reconstruction formulas are
\begin{equation}\label{eq:B-local-reconstruction}
 h(t(L))=-\frac12\bigl(\log\mathcal D_\varepsilon(L;\xi)\bigr)',\qquad
 q(t(L))=t(L)+\frac{h(t(L))}{2\sinh^2L\,\dfrac{\dd}{\dd L}h(t(L))}.
\end{equation}
Applying Okamoto's transformation \eqref{eq:B-Okamoto} to this solution gives
\begin{equation}\label{eq:B-local-Okamoto}
 q_\varepsilon(t)=q(t)-\frac1{2p_\varepsilon(t)}.
\end{equation}
This gives the same constants in \eqref{eq:B-constructed-short}. These are convergent Laurent germs, since reconstruction is rational in analytic functions and their derivatives.
\begin{proof}[Verification for coupling $+\xi$]
Reconstruction before Okamoto's transformation gives
\begin{equation}\label{eq:B-original-q-thort}
 q(t(L))=\frac{\pi}{\xi L^2}+\frac12-\frac{\pi}{12\xi}+O(L),\qquad
 \frac1{2p_+(t(L))}=\frac{\pi}{\xi L^2}-\frac1L
 -\frac{\pi}{12\xi}+\frac{\xi}{2\pi}+O(L).
\end{equation}
The second-order poles cancel in $q_+=q-1/(2p_+)$, leaving the simple pole and constant in \eqref{eq:B-constructed-short}. Coupling $-\xi$ follows by changing the sign of $\xi$.
\end{proof}

The two constructions thus have convergent Laurent expansions with identical leading and constant terms. It remains to prove that these data determine each solution uniquely.
For PVI with coefficients $[1/8,0,0,3/8]$, a convergent Laurent solution of the form
\begin{equation}\label{eq:B-Laurent-class}
 q_\varepsilon(t)=2t-\frac12-\frac{\varepsilon\xi}{2\pi}+O(t^{-1})
\end{equation}
is uniquely determined by its constant term. Its existence follows from the Fredholm reconstruction and the elliptic construction above; the statement is consistent with the classification of Guzzetti \cite[Table~3, $(61.\infty)$, $N=1$]{GuzzettiTab}, where $\sqrt{2\alpha}+\sqrt{1-2\delta}=1$ and $\beta=\gamma=0$, but the following self-contained argument suffices. If two such solutions $q_\varepsilon,\widetilde q_\varepsilon$ differed, their convergent series would have a first nonzero difference
\begin{equation}\label{eq:B-first-difference}
 q_\varepsilon-\widetilde q_\varepsilon=c\,t^{-n}+O(t^{-n-1}),\qquad n\ge1,\quad c\ne0.
\end{equation}
Subtracting their rational PVI equations gives at the first possible order
\begin{equation}\label{eq:B-difference-equation}
 (q_\varepsilon-\widetilde q_\varepsilon)''
 =\frac1t(q_\varepsilon-\widetilde q_\varepsilon)'+O(t^{-n-3}).
\end{equation}
Indeed, write the equation as $q''=F(q,q',t)$ and linearize at $q=2t+c_0+O(t^{-1})$, $q'=2+O(t^{-2})$. Then $\partial F/\partial q'=1/t+O(t^{-2})$, while $\partial F/\partial q=O(t^{-3})$: at order $t^{-2}$, the quadratic derivative term, the linear derivative term and the two variations of the potential contribute $-3$, $+2$, $+4$ and $-3$, which cancel. Substitution of \eqref{eq:B-first-difference} therefore gives
\begin{equation}\label{eq:B-local-uniqueness}
 n(n+1)c=-nc,\qquad\text{hence}\qquad n(n+2)c=0.
\end{equation}
This is impossible for $n\ge1$ and $c\ne0$. The two convergent series, and thus the local solutions, coincide. This argument uses analyticity after subtraction of the pole, rather than only agreement of two asymptotic terms in a sector.
The constructed rational solutions are therefore exactly those associated with $\mathcal D_+$ and $\mathcal D_-$. Their Hamiltonian densities agree by \eqref{eq:B-eliminate-momentum}, and $\mathcal D_\varepsilon(0;\xi)=1$ fixes each scalar tau function. Integrating \eqref{eq:B-density-reduction} now supplies the elliptic proof of the product identity.
\begin{remark}
The next Laurent coefficient is $\bigl(-\tfrac12-\varepsilon\xi/(2\pi)\bigr)\bigl(\tfrac12-\varepsilon\xi/(2\pi)\bigr)/(2t)$. Agreement of a leading asymptotic constant without convergence would not suffice for the argument above. At $\xi=0$, rational reconstruction contains $0/0$; the determinant identity follows there by analytic continuation.
\end{remark}

The local identification extends along the positive length axis by analytic continuation. A full-period change $Z\mapsto Z+m+n\widetilde\tau$ adds $n$ to its velocity and subtracts $2\ii\pi n$ from $\partial_Z\log\vartheta_3$; these contributions cancel in the full kinetic term. Reflection reverses the combination inside the square, leaving its square invariant.
The local Fredholm matching fixes the choice of elliptic branch. Changing $\xi$ to $-\xi$ reverses this choice and exchanges the two constructed solutions:
\begin{equation}\label{eq:B-signed-lift-exchange}
 Z(\widetilde\tau;\xi^2)\longmapsto1-Z(\widetilde\tau;\xi^2),\qquad
 z_\varepsilon(\tau;\xi)\longmapsto1-z_{-\varepsilon}(\tau;\xi).
\end{equation}
These relations concern the local choices of branch, not a change of the coupling $\xi^2$ of $\mathcal D_0$. They continue analytically with the solutions; changes by full periods leave the kinetic term unchanged.

\section{Uniform estimates for Section~\ref{sec:C}}\label{app:C-uniform}
This appendix gives the proofs of Lemma~\ref{lem:C-phase} and of \eqref{eq:C-uniformD}. Both compare the elliptic trajectory with its autonomous limit, starting from infinity. As long as $Y\le\varepsilon T$, the image forces are exponentially small by Lemma~\ref{lem:C-hyperbolic}, so that the energy \eqref{eq:C-energy} is the autonomous one up to a small error. This bounds the derivative of the time offset, and integration from infinity transports the offset given by the connection data down to finite $T$. A continuity argument then shows that $Y$ stays below $\varepsilon T$ throughout the stated range. For \eqref{eq:C-uniformD}, the same comparison is inserted in the reconstruction identity \eqref{eq:C-tau-ratio}, which turns the control of positions into a control of $\log D$.

\subsection{Uniform control of the time offset}
\begin{proof}[Proof of Lemma~\ref{lem:C-phase}]
\emph{Step 1: the estimate under a slope condition.}
Suppose that $Y(v)\le\varepsilon v$ for all $v\ge T$. For $T$ sufficiently large, $v-Y(v)\ge(1-\varepsilon)v\ge1$, so that \eqref{eq:C-force} applies; together with $0<Y'<1$ from Proposition~\ref{prop:C-concavity}, it gives
\begin{equation}
 \left|2\int_T^\infty
   Y'(v)\,\mathcal E(v)\,\dd v\right|
 \le C_\varepsilon e^{-2(1-\varepsilon)T}.
\end{equation}
At the position $Y(T)$, the square of the autonomous
velocity satisfies, by \eqref{eq:C-split},
\begin{equation}
 2\bigl(E_\nu-V_0(Y(T))\bigr)
 \ge 4\csch^2\bigl(2Y(T)\bigr)
 \ge 16e^{-4Y(T)}
 \ge 16e^{-4\varepsilon T}.
\end{equation}
Dividing the energy identity \eqref{eq:C-energy} by this square, and using \eqref{eq:C-phase-drift}, gives
\begin{equation}
 \left|\bigl(1+\Omega_{\mu,\nu}'(T)\bigr)^2-1\right|
 \le C_\varepsilon e^{-(2-6\varepsilon)T}.
\end{equation}
For a positive ratio $a$, $|a-1|\le |a^2-1|$, which gives
\eqref{eq:C-Tbound}. Since $2-6\varepsilon>0$, integration
from infinity gives \eqref{eq:C-phase-transport}.

\emph{Step 2: the slope condition holds on the tails.}
At each fixed pair $0<\mu<\nu<1$ with $1-\nu<\varepsilon$,
the connection formula \eqref{eq:C-connection} gives
$Y(T)/T\to 1-\nu<\varepsilon$, so that
$Y(v)\le\varepsilon v$ for all sufficiently large $v$.
Suppose that the trajectory reaches the line $Y=\varepsilon T$ somewhere on the tail
under consideration. By continuity, there is a largest $T$ on that tail at which $Y(T)=\varepsilon T$, and $Y(v)\le\varepsilon v$ for every $v\ge T$. Step~1 applies at this $T$, and the
definition \eqref{eq:C-phase-definition} of the time offset gives
\begin{equation}\label{eq:C-contact-time}
 \mathcal T_{\mu,\nu}(\varepsilon T)
 =T+\Omega_{\mu,\nu}^{\infty}
   +O_\varepsilon\bigl(e^{-(2-6\varepsilon)T}\bigr).
\end{equation}
We show that this is impossible, first at fixed $\mu$, then in the corner.

At fixed $\mu$, choose $\max\{\mu,1-\varepsilon\}<\nu_0<1$.
The offset $\Omega_{\mu,\nu}^{\infty}$ stays bounded as
$\nu\uparrow1$ by \eqref{eq:C-phase}, so that
\eqref{eq:C-contact-time} gives
$\mathcal T_{\mu,\nu}(\varepsilon T)=T+O(1)$ uniformly for $\nu$
sufficiently close to $1$. On the other hand, the integrand
in \eqref{eq:C-T-algebraic} increases with $\nu$. For
$\nu\ge\nu_0$, we obtain
\begin{equation}
 \mathcal T_{\mu,\nu}(\varepsilon T)
 \ge \mathcal T_{\mu,\nu_0}(\varepsilon T)
 =\frac{\varepsilon}{1-\nu_0}\,T+O(1),
 \qquad T\to\infty,
\end{equation}
where $\varepsilon/(1-\nu_0)>1$. The two bounds are
incompatible for all sufficiently large $T$, uniformly as
$\nu\uparrow1$. This gives the common threshold $T_\varepsilon$.

In the corner scaling, keep $(1-\mu)T$ bounded away from zero
and $\rho$ bounded away from one. For $\mu$ sufficiently close to
$1$, $1-\nu=\rho(1-\mu)<\varepsilon$, so that the same argument
by contradiction applies. At the largest point of equality,
\eqref{eq:C-contact-time} and
$\Omega_{\mu,\nu}^{\infty}=O((1-\mu)^{-1})$, from
\eqref{eq:C-scaled-offset}, give
\begin{equation}
 \mathcal T_{\mu,\nu}(\varepsilon T)
 =T+O((1-\mu)^{-1})=O(T),
\end{equation}
the last bound using the positive lower bound on $(1-\mu)T$.
The autonomous quadrature gives a lower bound. Since
$1-\nu\le 1-\mu$ and $(1-\nu)^2+1-\mu^2\le 2(1-\mu)$,
the square root in \eqref{eq:C-T-algebraic} is at most
$1+(1-\mu)x$. Integrating the reciprocal bound up to
$x=\sinh^2(\varepsilon T)$ gives
\begin{equation}\label{eq:C-contact}
 \mathcal T_{\mu,\nu}(\varepsilon T)
 \ge
 \frac{\log\bigl(1+(1-\mu)\sinh^2(\varepsilon T)\bigr)}
      {2(1-\mu)}.
\end{equation}
The logarithm is bounded below by
$2\varepsilon T+\log(1-\mu)-O(1)$. As $\mu\uparrow1$,
$|\log(1-\mu)|=o(T)$ uniformly for $(1-\mu)T$ bounded away from
zero, so that the logarithm is at least $\varepsilon T$ for
$\mu$ sufficiently close to $1$. The autonomous travel time to $\varepsilon T$ is thus at
least $\varepsilon T/\bigl(2(1-\mu)\bigr)$, in contradiction with the
$O(T)$ bound above. Hence
$Y(T)<\varepsilon T$ throughout the stated range, and Step~1 applies there.
\end{proof}

\subsection{A uniform estimate for the regular determinant}
Let $Y_0$ now denote the autonomous trajectory shifted by the limiting offset, that is, with the phase $\Omega_{\mu,\nu}^{\infty}+\log4$ of \eqref{eq:C-phase} relative to $L$, viewed as a function of $L$. By \eqref{eq:C-T-algebraic},
\begin{equation}\label{eq:C-hyper-u}
 \bigl((\sinh^2Y_0)'\bigr)^2=4\bigl((1-\nu)^2\sinh^4Y_0+
                      ((1-\nu)^2+1-\mu^2)\sinh^2Y_0+1\bigr).
\end{equation}
Along this trajectory, the reconstruction equation $\calH'/\calH=2\csch^2Y_0$ is solved exactly by the logarithmic derivative of
\begin{equation}\label{eq:C-model}
 e^{A_{\mu,\nu}L+B_{\mu,\nu}}
       \bigl(1-C_{\mu,\nu}e^{-2(1-\nu)L}\bigr).
\end{equation}
Indeed, as in \eqref{eq:C-slope-from-X}, the energy equation gives the solution
\begin{equation}\label{eq:C-model-slope}
 \frac{(\sinh^2Y_0)'}{2\sinh^2Y_0}-\csch^2Y_0-\bigl(1-\nu-A_{\mu,\nu}\bigr),
\end{equation}
which tends to $A_{\mu,\nu}$. Its primitive, exponentiated and multiplied by $e^{(1-\nu-A_{\mu,\nu})L}$, is proportional to $\sinh Y_0\exp\bigl(-\int\csch^2Y_0\,\dd L\bigr)$, which solves
$f''=(1-\nu)^2f$ by the calculation in \eqref{eq:C-pinney}: it is a combination of $e^{\pm(1-\nu)L}$. The ratio of the two coefficients is read at
infinity. On the one hand, \eqref{eq:C-phase} and \eqref{eq:BC-intro}
give $\sinh^2Y_0\sim-A_{\mu,\nu}e^{2(1-\nu)L}/\bigl(2(1-\nu)^2 C_{\mu,\nu}\bigr)$; on the other hand, differentiation of \eqref{eq:C-hyper-u} gives a linear equation for
$\sinh^2Y_0$, whose constant term in its exponential expansion is
$-\bigl((1-\nu)^2+1-\mu^2\bigr)/\bigl(2(1-\nu)^2\bigr)$. Inserted in \eqref{eq:C-model-slope}, these two terms give the first correction
$2(1-\nu)C_{\mu,\nu}e^{-2(1-\nu)L}$, which is that of \eqref{eq:C-model}; the normalization at infinity is $B_{\mu,\nu}$.

We compare with the elliptic reconstruction in three steps. All constants below depend on $\mu$ only: the threshold $T_\varepsilon$ and the constants of Lemma~\ref{lem:C-phase} are independent of $\nu$.

\emph{(a) Positions.} Integrating \eqref{eq:C-Tbound}, with $\varepsilon=1/12$, from infinity, the two values of the quadrature differ by $O_\mu(e^{-3L/2})$ for large $L$, uniformly as $\nu\uparrow1$. Both values of $\sinh^2Y$ are at least one there, because the integrand in \eqref{eq:C-T-algebraic} is at most $1/2$, so that the travel time is at most $\sinh^2Y/2$. Where $\sinh^2Y\ge1$, the derivative of $\log\sinh^2Y$ with respect to the travel time is bounded uniformly by \eqref{eq:C-hyper-u}. Hence the two values of $\sinh^2Y$ have ratio $1+O_\mu(e^{-3L/2})$.

\emph{(b) Slopes.} By \eqref{eq:C-tau-image}, the coefficients $2\csch^2Y$ and $2\csch^2Y_0$ of the linear equations for $\log|\calH|$ differ by $O_\mu(e^{-3L/2})$. Both slopes tend to $A_{\mu,\nu}<0$ at infinity, by the regular asymptotics at fixed parameters, and have magnitude at most $|A_{\mu,\nu}|$, since the coefficients are positive. Integrating the difference of the equations from infinity gives a ratio of slopes $1+O_\mu(e^{-3L/2})$, hence a difference $O_\mu(e^{-3L/2})$, since $|A_{\mu,\nu}|$ is bounded.

\emph{(c) Determinants.} Integrating the difference of the slopes from infinity gives the difference of $\log D_{\mu,\nu}$ and of the logarithm of \eqref{eq:C-model}. Both have the same constant $B_{\mu,\nu}$ at infinity, which cancels in the difference, although it diverges as $\nu\uparrow1$. This proves \eqref{eq:C-uniformD}.

\end{document}